\documentclass[journal]{IEEEtran}

\usepackage{amsmath,amssymb,amsthm,mathtools,bm}
\usepackage[T1]{fontenc}
\usepackage{graphicx}
\usepackage{booktabs}
\usepackage[section]{placeins}
\usepackage{tikz}
\usetikzlibrary{arrows.meta,positioning,shapes.geometric,fit,calc}
\usepackage{url}
\usepackage[colorlinks=true,allcolors=blue]{hyperref}
\usepackage{cite}

\newcommand{\NUMeone}{2,974}
\newcommand{\NUMeoneident}{4.9\times 10^{-14}}
\newcommand{\NUMeoneryser}{1.7\times 10^{-11}}
\newcommand{\NUMeoneenergy}{-3.1494 \pm 0.0089}
\newcommand{\NUMeonehk}{-3.1536}

\newcommand{\NUMetwogap}{1.5\times 10^{-14}}

\newcommand{\NUMcone}{1.08417}
\newcommand{\NUMctwo}{3.46951}
\newcommand{\NUMmatchedratio}{1.1354}
\newcommand{\NUMefourROWS}{Gaussian & $25$ & $1.0166$ & $0$ \\
Gaussian & $50$ & $0.9924$ & $0$ \\
Gaussian & $100$ & $0.9840$ & $0$ \\
Gaussian & $200$ & $0.9865$ & $0$ \\
Gaussian & $400$ & $0.9689$ & $11.55\%$ \\
uniform & $100$ & $1.0063$ & $0$ \\
uniform & $200$ & $0.9986$ & $0$ \\
uniform & $400$ & $0.9911$ & $0$ \\
uniform & $800$ & $0.9826$ & $0.11\%$ \\}
\newcommand{\NUMslope}{1.976}

\newcommand{\NUMefivedev}{1.8\times 10^{-9}}

\newcommand{\NUMeeightROWS}{$5$ & $0.05$ & $0.0425$ & $4.7450$ & $0.00091$ & $0.00590\pm0.00076$ & $6.51$ \\
$5$ & $0.2$ & $0.1625$ & $4.6250$ & $0.00413$ & $0.03105\pm0.00172$ & $7.52$ \\
$5$ & $0.5$ & $0.4053$ & $4.3822$ & $0.01190$ & $0.07120\pm0.00254$ & $5.98$ \\
$5$ & $1$ & $0.8223$ & $3.9652$ & $0.02758$ & $0.13865\pm0.00348$ & $5.03$ \\
$5$ & $2$ & $1.8253$ & $2.9622$ & $0.07365$ & $0.30460\pm0.00449$ & $4.14$ \\
$5$ & $5$ & $4.7875$ & $0.0000$ & $0.26997$ & $0.79835\pm0.00321$ & $2.96$ \\
$6$ & $0.05$ & $0.0540$ & $6.5252$ & $0.00094$ & $0.00758\pm0.00079$ & $8.07$ \\
$6$ & $0.2$ & $0.2134$ & $6.3658$ & $0.00443$ & $0.03325\pm0.00162$ & $7.50$ \\
$6$ & $0.5$ & $0.5035$ & $6.0757$ & $0.01193$ & $0.07562\pm0.00238$ & $6.34$ \\
$6$ & $1$ & $1.0067$ & $5.5725$ & $0.02703$ & $0.14738\pm0.00319$ & $5.45$ \\
$6$ & $2$ & $2.1753$ & $4.4039$ & $0.06911$ & $0.29883\pm0.00420$ & $4.32$ \\
$6$ & $5$ & $5.6838$ & $0.8954$ & $0.24362$ & $0.68688\pm0.00363$ & $2.82$ \\}
\newcommand{\NUMeeightrows}{12}
\newcommand{\NUMeeightconf}{4,000}
\newcommand{\NUMeeightratiomin}{2.8}
\newcommand{\NUMeeightratiomax}{8.1}
\newcommand{\NUMeeightbayesmapz}{0.6}

\newcommand{\NUMregimeworstbias}{12\%}
\newcommand{\NUMtenn}{7}
\newcommand{\NUMtenconf}{1,500}
\newcommand{\NUMtenkmin}{0.05}
\newcommand{\NUMtenkmax}{6.30}

\newcommand{\NUMtenkzero}{2.07}
\newcommand{\NUMtenpoisoff}{0.272}
\newcommand{\NUMtenlastpos}{1.73}
\newcommand{\NUMtenerrpos}{0.262}
\newcommand{\NUMtenfirstneg}{2.39}
\newcommand{\NUMtenerrneg}{0.360}
\newcommand{\NUMtenIlo}{3.732}
\newcommand{\NUMtenIhi}{0.015}

\newcommand{\NUMordratlo}{1.06}
\newcommand{\NUMordrathi}{1.23}

\newcommand{\NUMratioone}{0.9608}

\newcommand{\NUMratiotwo}{1.1044}

\newcommand{\NUMratiothree}{1.1938}

\newcommand{\NUMtrkn}{200}
\newcommand{\NUMtrkframes}{2,000}
\newcommand{\NUMtrkgate}{5.5}
\newcommand{\NUMtrkgateratio}{2.7\times 10^{-7}}
\newcommand{\NUMtrketalo}{0.625}
\newcommand{\NUMtrketahi}{10}
\newcommand{\NUMtrkratlo}{0.97}
\newcommand{\NUMtrkrathi}{1.04}
\newcommand{\NUMtrkbestmult}{4}
\newcommand{\NUMtrkbesterr}{0.78\%}
\newcommand{\NUMtrknextmult}{8}
\newcommand{\NUMtrknexterr}{1.56\%}
\newcommand{\NUMtrkbestmap}{45\%}

\newcommand{\NUMtrkbestL}{8}
\newcommand{\NUMtrkhimap}{4\%}
\newcommand{\NUMtrkhierr}{3.0\%}
\newcommand{\NUMtrkhiH}{6.81}

\newcommand{\NUMtrkhipredH}{6.94}
\newcommand{\NUMtrkrstarmax}{0.8}
\newcommand{\NUMtrkcapped}{5}

\newcommand{\NUMtrkslope}{0.991}

\makeatletter
\if@twocolumn
  \newcommand{\figw}{\columnwidth}
  \newcommand{\TCbr}{\\&\quad}
  
  \newcommand{\TCsep}{\\}
\else
  \newcommand{\figw}{252pt}
  \newcommand{\TCbr}{}
  
  \newcommand{\TCsep}{\qquad}
\fi
\makeatother

\theoremstyle{plain}
\newtheorem{theorem}{Theorem}
\newtheorem{maintheorem}{Theorem}

\newtheorem{proposition}{Proposition}
\newtheorem{lemma}{Lemma}
\newtheorem{corollary}{Corollary}
\theoremstyle{definition}
\newtheorem{definition}{Definition}
\newtheorem{assumption}{Assumption}
\newtheorem{example}{Example}
\theoremstyle{remark}
\newtheorem{remark}{Remark}
\newtheorem{openproblem}{Open Problem}

\newcommand{\Nf}{\mathbf{N}_{\mathrm f}}
\newcommand{\Sym}{\mathfrak{S}}
\newcommand{\per}{\operatorname{per}}
\newcommand{\Ex}{\mathbb{E}}
\newcommand{\Prb}{\mathbb{P}}
\newcommand{\Var}{\operatorname{Var}}
\newcommand{\Reals}{\mathbb{R}}

\newcommand{\Torus}{\mathbb{T}}
\newcommand{\dd}{\mathrm{d}}
\newcommand{\Match}{\mathcal{M}}
\newcommand{\KL}{D}
\newcommand{\Chole}{C_{\mathrm{hole}}}
\newcommand{\Jpair}{J_{\mathrm{pair}}}
\newcommand{\Icfg}{I_{\mathrm{cfg}}}
\newcommand{\Hcorr}{H_{\mathrm{corr}}}
\newcommand{\Ccorr}{C_{\mathrm{corr}}}
\newcommand{\icfg}{i_{\mathrm{cfg}}}
\newcommand{\Ssea}{S_{\mathrm{sea}}}

\newcommand{\1}{\mathbf{1}}
\newcommand{\hb}{h_{2}}

\begin{document}

\title{The Geometry of Correspondence Entropy in Poisson Displacement Channels}

\author{Jae~Oh~Woo%
\thanks{The author is with Amazon Web Services, USA
(e-mail: \texttt{jaeoh.woo@aya.yale.edu}).
The views expressed are those of the author and do not necessarily reflect
those of Amazon Web Services.}%
\thanks{This work has been submitted to the IEEE for possible publication.
Copyright may be transferred without notice, after which this version may no
longer be accessible.}%
\thanks{Replication code for all numerical results in
Section~\ref{sec:numerics} is available from the author on request.}}

\markboth{Submitted manuscript}%
{Woo: The Geometry of Correspondence Entropy in Poisson Displacement Channels}

\maketitle

\begin{abstract}
Let $X$ be a Poisson point process and $Y$ an independently displaced copy. An
observer sees both point patterns but does not know which point of $X$ produced
each point of $Y$. We call the uncertainty about this hidden matching $M$ the
correspondence entropy, $H(M\mid X,Y)$. We prove that correspondence entropy
grows linearly with the observation volume at every positive intensity. At low
intensity $\lambda$, its rate is $a_2(k)\lambda^2+O(\lambda^3)$ for compactly
supported and Gaussian displacement densities $k$. The coefficient detects
geometry that noise entropy misses: two uniform displacement laws with the same
differential entropy can have leading coefficients in the ratio $3/4$. We also
show that the mutual information $I(X;Y)$ between the two observed patterns
exceeds the classical paired entropy expression by exactly $H(M\mid X,Y)$. The
paired expression uses the joint entropy of the matched point pairs and can
therefore be negative even when the observed patterns are dependent. The
posterior on matchings is a Gibbs law normalized by the permanent of
$K_{ij}=k(y_j-x_i)$, and $I(X;Y)=\lambda V(1-\log\lambda)+\Ex\log\per(K)$.
The rate also limits recovery. For compactly supported and Gaussian displacement
kernels, every estimator has a positive asymptotic lower bound on its expected
fraction of misassigned points at each fixed positive intensity. For subcritical
finite-range kernels, the normalized log-size of the smallest list carrying
posterior mass $1-\epsilon$ converges in probability to the correspondence entropy
rate.
\end{abstract}


\section{Introduction}
\label{sec:intro}
\IEEEPARstart{I}{nformation} theory for point patterns must distinguish two kinds
of structure that are easily conflated: dependence between the observed
\emph{sets} of points, and dependence carried by the \emph{identities} of
individual points. The distinction is invisible for finite-dimensional random
vectors, whose coordinates are labelled by construction. It is essential for
point processes, whose realizations are intrinsically unordered.

A sharp instance arises when a homogeneous Poisson process is independently
displaced. Let $X$ be Poisson of intensity $\lambda$ on a $d$-dimensional torus
of volume $V$, displace each point by an independent copy of $Z$ with density
$k$, and let $Y$ be the result. A correspondence-retaining entropy computation
\cite{baccelli2016entropy} produces the signed rate
\begin{equation}
\label{eq:signed-rate}
  \frac{\Jpair}{V} \;=\; \lambda\bigl[\,1-\log\lambda-h(k)\,\bigr],
\end{equation}
which is \emph{negative} for large intensity or diffuse displacement. Since
Kullback--Leibler mutual information is nonnegative, \eqref{eq:signed-rate} is
not the mutual information of the two unlabelled patterns.

We want to be precise about what this does and does not say about
\cite{baccelli2016entropy}. The point-process entropy there is defined through
Janossy densities and is well posed, including its explicit $-\Ex\log N!$ term.
What is at issue is the joint object in the displacement section: its joint
density is that of $n$ \emph{paired} points $(x_i,y_i)$, so it retains the
pointwise correspondence, whereas the joint law of two unordered configurations
must be invariant under permuting the $y$'s separately and therefore sums over
correspondences. The entropy functional is well defined, but the joint
construction retains the latent pointwise correspondence; consequently the
resulting entropy difference is not, in general, the Kullback--Leibler mutual
information of the two unordered configurations. Equation~(5) of \cite{baccelli2016entropy} gives the Janossy
density of the matched point pairs. Theorem~VI.1 of \cite{baccelli2016entropy}
therefore computes the paired entropy-difference rate; recovering the mutual
information rate of the two observed configurations requires adding the
correspondence entropy rate.

\begin{figure}[!t]
\centering
\includegraphics[width=\figw]{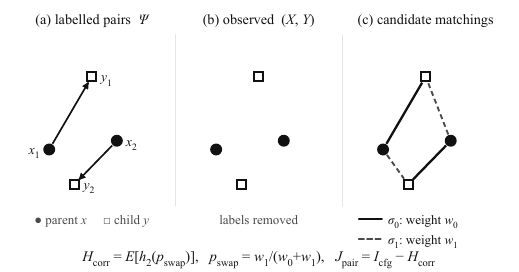}
\caption{Two parents, the smallest instance of \eqref{eq:decomp-intro}.
(a)~The paired process $\Psi$ records which child came from which parent.
(b)~The unlabelled observation $(X,Y)$ keeps the two sets and drops the
pairing. (c)~Given $(X,Y)$ both matchings are possible, with posterior
probabilities proportional to their likelihoods $w_0,w_1$. The entropy of that
posterior is the correspondence entropy $\Hcorr$, and it is exactly the gap
between the signed paired functional and the mutual information. A negative
$\Jpair$ is not a negative mutual information.}
\label{fig:decomp}
\end{figure}

\subsection{What this paper proves}
Making the correspondence explicit as a latent matching $M$ gives the exact
decomposition
\begin{equation}
\label{eq:decomp-intro}
\begin{split}
  \underbrace{\Jpair}_{\text{signed paired}}
  \;=\;
  &\underbrace{\Icfg}_{\substack{\text{configuration}\\ \text{information}}}
  \;-\;
  \underbrace{\Hcorr}_{\substack{\text{unresolved}\\ \text{correspondence}}}, \TCbr
  \Hcorr := H(M\mid X,Y),
\end{split}
\end{equation}
so negativity marks a correspondence-dominated regime rather than a violated
inequality (Theorem~\ref{thm:decomp}). We call $\Hcorr := H(M\mid X,Y)$ the
\emph{correspondence entropy}. It measures the uncertainty about which input point
generated each output point, given both observed point patterns. In one dimension
it is the ordering entropy of Rose and Mian \cite{rose2016inscribed2}, the
entropy of the hidden permutation given the emission and arrival times of
identical particles in a timing channel. Here the points are spatial, the
correspondence entropy grows linearly in the volume at a rate $a(\lambda,k)$, the
\emph{correspondence entropy rate}, and that rate has a computable low-density
coefficient that depends on the shape of the displacement law.
Fig.~\ref{fig:decomp} shows the smallest case. The identity is an instance of a
general chain rule: if a labelled observation generates the same $\sigma$-field
as its symmetry quotient together with a latent discrete correspondence, the
information lost is exactly the conditional correspondence information
(Proposition~\ref{thm:quotient}). We claim no novelty for that chain rule.

The paper answers three questions in turn. Which information does
\eqref{eq:signed-rate} leave out? The correspondence entropy, by
\eqref{eq:decomp-intro}. How does it grow with the volume, and how large is it?
Why can it differ between two channels with the same noise entropy? The last two
are answered by the main theorem.

\begin{maintheorem}[Correspondence entropy rate and its low-density expansion]
\label{thm:main}
Let the displacement law $k$ have compact support (Assumption~\ref{as:finite-range})
or be Gaussian.
\begin{enumerate}
\item[(i)] \emph{Existence.} For every $\lambda>0$ the correspondence entropy rate
  $a(\lambda,k)=\lim_{V\to\infty}\Hcorr/V$ exists and is positive. For
  compact-support kernels below an explicit subcritical threshold it is given by
  a local Palm formula over the connected components of the feasibility graph,
  and the convergence is exponentially fast.
\item[(ii)] \emph{First nontrivial term.} As $\lambda\downarrow0$,
  $a(\lambda,k)=a_2(k)\lambda^2+O(\lambda^3)$, where
  $a_2(k)=\tfrac12\int\Ex\,\hb\bigl(p_{\mathrm{swap}}(r,Z_1,Z_2)\bigr)\,\dd r$
  is the binary entropy of swapping the children of two parents at separation $r$,
  integrated over $r$.
\item[(iii)] \emph{Shape, not noise entropy.} There are compact-support kernels
  $k_1,k_2$ with $h(k_1)=h(k_2)$, hence with the same crowding number and the same
  $\Jpair/V$ at every $\lambda$, and with $a_2(k_2)/a_2(k_1)=3/4$. For all
  sufficiently small $\lambda>0$ the two channels therefore have different
  correspondence entropy rates.
\end{enumerate}
\end{maintheorem}

\begin{figure}[!b]
\centering
\includegraphics[width=\figw]{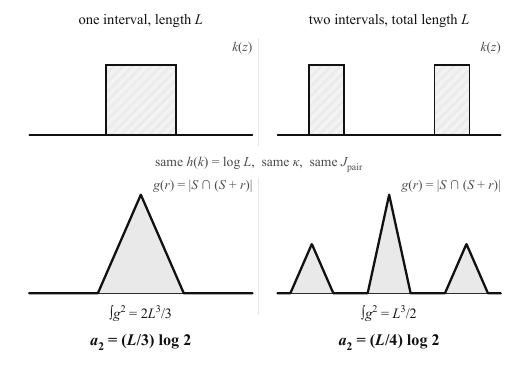}
\caption{Corollary~\ref{cor:kappa-insufficient}. Two uniform displacement laws
with supports of the same length $L$, so the same noise entropy
$h(k)=\log L$, the same crowding number $\kappa$ and the same $\Jpair$.
\emph{Upper:} the densities. \emph{Lower:} the covariogram $g_S$ of the
support, which by \eqref{eq:a2-flat} gives $a_2=(\log2/2L^2)\int g^2$. Splitting
the support moves part of $g$ into two side lobes of half height, which lowers
$\int g^2$ and hence the correspondence entropy by a factor $3/4$.}
\label{fig:shape}
\end{figure}

Part (i) is Theorems~\ref{thm:rate-all} and \ref{thm:rate}, part (ii) is
Theorems~\ref{thm:a2} and \ref{thm:a2-gauss}, and part (iii) is
Corollary~\ref{cor:kappa-insufficient} (Fig.~\ref{fig:shape}). Geometry enters
at each step. The component structure of the feasibility graph gives the local
formula. The local geometry of two parents gives $a_2$. The shape of the support,
through its covariogram, separates channels that the noise entropy cannot.

\emph{An exactly solvable channel.} The unlabelled joint density of $(X,Y)$ is
$e^{-\lambda V}\lambda^{n}\per(K)$ with $K_{ij}=k(y_j-x_i)$
(Proposition~\ref{prop:joint-density}), so the posterior on correspondences is a
Gibbs law normalized by a matrix permanent (Theorem~\ref{thm:posterior}) and
\begin{equation}
\label{eq:logperm-intro}
  \Icfg \;=\; \lambda V (1-\log\lambda) \;+\; \Ex\bigl[\log \per (K)\bigr]
\end{equation}
(Theorem~\ref{thm:logperm}, proved twice). A configuration-level mutual
information is thus a quenched log-partition function of a random assignment
problem, and reading \eqref{eq:logperm-intro} as an inequality bounds
$\Ex\log\per(K)$ below (Corollary~\ref{cor:perm-bound}).

\emph{The supporting structure.} For compact-support kernels the posterior
factorizes over the connected components of the bipartite feasibility graph
(Lemma~\ref{lem:factorize}), which yields an exact Mecke-type formula for $\Hcorr$
(Theorem~\ref{thm:mecke}) and the local form of part~(i).

\emph{The rate limits recovery.} Correspondence recovery is governed by
$\Hcorr$: a Hamming-distortion converse (Theorem~\ref{thm:distortion}) and its
grand-canonical form (Theorem~\ref{cor:distortion-rate}) turn the rate into a
floor on the identity error of every estimator; for compact-support kernels the
floor does not decay with the volume, at any density
(Theorem~\ref{thm:local-floor}), and the same holds for the Gaussian
(Corollary~\ref{cor:gauss-floor}). The fixed-$n$ and Poisson rates coincide
(Proposition~\ref{prop:ensembles}). Further, the minimum list of
correspondence hypotheses that retains posterior mass $1-\epsilon$ has size
$e^{aV(1+o(1))}$, because the information density
$-\log q(M\mid X,Y)/V$ concentrates at $a$ (Lemma~\ref{lem:smb},
Theorem~\ref{thm:listsize}), and the same component expansion that gives $a_2$
gives the exact leading behaviour of the optimal estimator's error count,
$\Ex[R]/\Ex[N]=b_2(k)\lambda+O(\lambda^2)$, with $b_2$ an explicit integral
evaluated in closed form for the Gaussian
(Theorem~\ref{thm:b2}, Corollary~\ref{cor:b2-gauss}). This quantity does not
depend on the volume, and the ratio $a_2/b_2$ explains why the correspondence
entropy tracks the achievable error so closely (Remark~\ref{rem:a2b2}). Errors per expected point and
expected normalized distortion differ by at most $(\lambda V)^{-1/2}$
(Remark~\ref{rem:per-point}), and the Gaussian evaluation of $b_2$ is a
prediction rather than an instance of Theorem~\ref{thm:b2}, whose proof needs
compact support (Remark~\ref{rem:b2-gauss-scope}).

Theorem~\ref{thm:listsize} turns part~(iii) into a statement about trackers: the
two channels need exponentially different numbers of correspondence hypotheses.

\subsection{Relation to prior work}
Baccelli and Woo \cite{baccelli2016entropy} developed entropy and
mutual-information rates for point processes, including the displacement
formula whose structure is \eqref{eq:signed-rate}; their communication
interpretation already asks a receiver to determine a permutation, so the
correspondence variable was implicit from the start. Our contribution is to make
it an explicit information variable and to compute both sides. The closest
precedent for the variable itself is the ordering entropy of identical-particle
timing channels \cite{rose2016inscribed2}, the conditional entropy of the
emission-to-arrival permutation given both time sequences; it is the
one-dimensional, single-link counterpart of $\Hcorr$. What is new here is the
spatial Poisson setting, the existence of the correspondence entropy rate at
every density, its exact low-density coefficient, and the dependence of that
coefficient on kernel shape at fixed noise entropy.
Koliander, Schuhmacher and Hlawatsch \cite{koliander2018ratedistortion}
developed information measures for finite point processes in a
rate-distortion setting, including their analysis at fixed cardinality through
ordered representations and permutations; the cardinality chain rule
\eqref{eq:chain-N} and the passage between ordered and unordered densities in
Lemma~\ref{lem:refmeas} are of that type. What is specific to the present paper
is the displacement channel: the permanent form of the posterior, the
correspondence entropy rate, and the low-density coefficient that separates
kernels of equal crowding number.
Leskel\"a \cite{leskela2024divergences} gives the general measure-theoretic
treatment of Poisson divergences that we use without modification. Permanents have long been recognized as the normalizers of joint association
probabilities in tracking \cite{uhlmann2004permanent, barshalom2009pdaf,
reid1979mht}, and the random-finite-set formalism \cite{mahler2007statistical,
vo2008bayesian} supplies the factorial configuration measures. Chertkov et al.\
\cite{chertkov2010inference} expressed the likelihood of two-frame
particle-tracking data as the permanent of the transition-weight matrix. Here
its expected logarithm gives the configuration mutual information up to an
explicit Poisson term. Permanents themselves are not new here; their exact role in
the unlabelled mutual information and in the entropy rate is. The information-theoretic study of recovery under unknown permutations has
developed in parallel: unlabelled sensing \cite{unnikrishnan2018unlabeled},
noisy permutation channels \cite{makur2020permutation}, graph matching
\cite{cullina2016improved}, and geometric planted matching supplies sharp
minimax rates in fixed dimension \cite{schwengber2026geometric,
kunisky2022strong} and an all-or-nothing threshold in high dimension
\cite{wee2026highdim};
Proposition~\ref{thm:quotient} places these in a common frame and our converses are
of the same type. The asymmetry monotone is standard in quantum information
\cite{gour2008resource, gour2009measuring, marvian2014extending}. Posterior laws
of the form \eqref{eq:gibbs-posterior} resemble Gibbs measures on spatial
permutations \cite{betz2009spatial, armendariz2019gibbs}, but those are defined
on a single configuration whereas ours is conditioned on two, so their
thermodynamic-limit theorems do not transfer.

\subsection{Organization and notation}
Section~\ref{sec:quotient} states the general identity. Section~\ref{sec:prelim} fixes configuration spaces and reference
measures; Section~\ref{sec:decomp} proves the decomposition;
Section~\ref{sec:poisson} treats the Poisson channel and the permanent
representation; Section~\ref{sec:vacuum} fixes the feasible-matching reference
law and the asymmetry monotone used to read it. Section~\ref{sec:rate} contains the finite-range bounds, the entropy rate
and its expansion; Section~\ref{sec:recovery} the recovery limits;
Section~\ref{sec:numerics} the numerical verification; and
Section~\ref{sec:conc} concludes with the open problems. 

All logarithms are natural and all information quantities are in nats.
$\Sym_n$ is the symmetric group on $n$ letters and, for
$K\in\Reals_+^{n\times n}$,
$\per(K)=\sum_{\sigma\in\Sym_n}\prod_i K_{i,\sigma(i)}$. We write
$\hb(p)=-p\log p-(1-p)\log(1-p)$.

\section{The General Symmetry-Quotient Framework}
\label{sec:quotient}

Before specializing to point processes we state the general principle, because
the phenomenon is not specific to them: it occurs whenever a
correspondence-preserving representation is replaced by a
correspondence-forgetting one. The result is a chain rule and is not deep. We
state it first because it says exactly what is being measured in the rest of
the paper: Proposition~\ref{thm:quotient} is the abstract form of the decomposition
of Section~\ref{sec:decomp}. A reader interested only in point processes can
read Definition~\ref{def:quotient-rep} and Proposition~\ref{thm:quotient} and go on
to Section~\ref{sec:prelim}.

\subsection{Information lost under a quotient}
Let $G$ be a finite group acting measurably on a space $\mathcal U$ of
\emph{labeled observations} and let $Q:\mathcal U\to\mathcal U/G$ be the
quotient map. Write $\Upsilon$ for a random labeled observation and
$U:=Q(\Upsilon)$ for the \emph{quotient observation}, which is what an observer
blind to the labeling sees.

\begin{definition}[Quotient representation]
\label{def:quotient-rep}
A pair $(U,M)$ is a \emph{quotient representation} of $\Upsilon$ if
$U=Q(\Upsilon)$, $M$ takes values in a countable set, and
\begin{equation}
\label{eq:sigma-eq}
  \sigma(\Upsilon) \;=\; \sigma(U,M) \quad\text{up to null sets,}
\end{equation}
i.e.\ $\Upsilon$ is a.s.\ a measurable function of $(U,M)$ \emph{and} $M$ is
a.s.\ a measurable function of $\Upsilon$. We call $M$ the \emph{alignment}
variable.
\end{definition}

\begin{proposition}[Information lost under quotienting]
\label{thm:quotient}
Let $(U,M)$ be a quotient representation of $\Upsilon$. Then for \emph{every}
random variable $T$ on the same probability space,
\begin{equation}
\label{eq:quotient-chain}
  I(T;\Upsilon) \;=\; I(T;U) \;+\; I(T;M\mid U) ,
\end{equation}
and if $I(T;\Upsilon)<\infty$ then
\begin{equation}
\label{eq:quotient-gap}
  I(T;\Upsilon) - I(T;U) \;=\; I(T;M\mid U) \;\ge\; 0,
\end{equation}
with equality iff $T$ and $M$ are conditionally independent given $U$.
\end{proposition}

\begin{IEEEproof}
By \eqref{eq:sigma-eq} and the invariance of mutual information under the
$\sigma$-fields generated by its arguments \cite[Ch.~2]{cover2006elements},
\cite{leskela2024divergences}, $I(T;\Upsilon)=I(T;U,M)$. The chain rule
$I(T;U,M)=I(T;U)+I(T;M\mid U)$, valid in $[0,\infty]$, gives
\eqref{eq:quotient-chain}; both summands being nonnegative, finiteness of the
left side permits the subtraction in \eqref{eq:quotient-gap}.
\end{IEEEproof}

The content is that unlabeled observation destroys exactly the information the
task carries about the latent alignment, and nothing else. Two immediate
consequences:

\begin{corollary}[Alignment budget]
\label{cor:budget}
$I(T;M\mid U) \le H(M\mid U) \le \log|G|$ for every $T$. The total advantage
that access to labels can confer, over all tasks at once, is therefore capped by
the conditional alignment entropy. If $T\perp M\mid U$, for instance if $T$ is a
function of $U$, then labels are free to discard.
\end{corollary}

\begin{remark}[Both inclusions in \eqref{eq:sigma-eq} are needed]
\label{rem:both-inclusions}
Requiring only that $\Upsilon$ be a function of $(U,M)$ is strictly weaker, and
Proposition~\ref{thm:quotient} is then false: take $\Upsilon$ and $U$ constant and
$M$ an independent fair coin, so that $\Upsilon$ is a (constant) function of
$(U,M)$, and take $T=M$; then $I(T;\Upsilon)=0$ while
$I(T;U)+I(T;M\mid U)=\log 2$. The failure is that $M$ carries information absent
from $\Upsilon$, which \eqref{eq:sigma-eq} forbids. In the displacement channel
the matching is read off from $\Psi$ together with the fixed enumerations, so
\eqref{eq:sigma-eq} holds; this is the content of Remark~\ref{rem:invariance}.
When $\mathcal U$ is standard Borel and the action is free, a measurable section
$s:\mathcal U/G\to\mathcal U$ exists and one may take $M$ to be the unique group
element with $\Upsilon=M\cdot s(U)$, which is recoverable from $\Upsilon$;
standard Borelness is not decorative, since measurable sections need not exist in
general.
\end{remark}

\subsection{Other instances}
\label{sec:quotient-instances}
Proposition~\ref{thm:quotient} applies verbatim to the following, and
Corollary~\ref{cor:budget} bounds in each case what labels could buy.
\emph{Unlabeled point patterns} ($G=\Sym_n$ permuting coordinates) is the case
of this paper, with $\Upsilon=\Psi$, $U=(X,Y)$ and $M$ the latent matching;
Theorem~\ref{thm:decomp} is its entropic form. \emph{Graph matching and
de-anonymization} ($G=\Sym_n$ acting on adjacency matrices by simultaneous row
and column permutation, quotient the isomorphism class) recovers the vertex
correspondence as $M$ \cite{cullina2016improved}, and is the setting where
automorphisms, which shrink the alignment space, matter most. In \emph{shuffled and unlabeled measurement} models
\cite{unnikrishnan2018unlabeled, makur2020permutation}, the observer retains the
multiset $U$. The additional task information available from the hidden
correspondence is $I(T;M\mid U)$. For the displacement channel,
$H(M\mid X,Y)$ quantifies the uncertainty about the matching that remains after
both point patterns are observed. Finally, nothing in
Proposition~\ref{thm:quotient} needs $G$ finite except the discreteness of $M$; for
compact $G$, as in registration up to rotation or phase-invariant estimation,
\eqref{eq:quotient-chain} survives with a continuous alignment variable, but
Corollary~\ref{cor:budget} fails and the alignment entropy must be replaced by a
differential quantity with its own reference-measure bookkeeping
(Section~\ref{sec:ext}).

\section{Preliminaries}
\label{sec:prelim}

\subsection{Configuration spaces and reference measures}
Let $S$ be a Polish space equipped with a $\sigma$-finite diffuse reference
measure $\nu$. In this paper $S$ is either the flat torus
$\Torus_V^d = (\Reals/L\Reals)^d$ with $V=L^d$ and $\nu$ Lebesgue measure, or a
bounded Borel window $W\subset\Reals^d$. Let $\Nf(S)$ denote the space of
finite simple point configurations on $S$, i.e.\ finite subsets of $S$, endowed
with the $\sigma$-field generated by the counting maps
$X\mapsto |X\cap A|$, $A$ Borel \cite{daley2003introduction,
last2018lectures}.

Every finite configuration lies in exactly one \emph{cardinality stratum}
$\Nf^{(n)}(S)=\{X : |X|=n\}$. The stratum $\Nf^{(n)}(S)$ is the image of
$S^n_{\ne} = \{(x_1,\dots,x_n) : x_i \ne x_j\}$ under the symmetrization map
$\pi_n(x_1,\dots,x_n)=\{x_1,\dots,x_n\}$; it is the quotient $S^n_{\ne}/\Sym_n$.

\begin{definition}[Configuration reference measure]
\label{def:refmeas}
The reference measure $\mu_S$ on $\Nf(S)$ is defined by
\begin{equation}
\label{eq:refmeas}
\begin{split}
  \int_{\Nf(S)} f \,\dd\mu_S
  \;=\; \sum_{n\ge 0} \frac{1}{n!}
  \int_{S^n} & f\bigl(\{x_1,\dots,x_n\}\bigr) \TCbr
  \times \nu(\dd x_1)\cdots\nu(\dd x_n).
\end{split}
\end{equation}
\end{definition}

The factor $1/n!$ is not cosmetic. It removes the artificial ordering entropy
$\log n!$ that would otherwise contaminate every entropy on $\Nf(S)$, and it
makes densities invariant under relabeling of coordinates. It is the standard
choice in the random-finite-set literature \cite{mahler2007statistical,
vo2008bayesian} and it is the measure with respect to which the unit-intensity
Poisson process has density $e^{-\nu(S)}$. Throughout, all densities,
entropies and divergences are taken with respect to $\mu_S$ (or a product of
such measures), and we state the dominating measure explicitly whenever a new
quantity is introduced.

\begin{lemma}[Poisson density and entropy]
\label{lem:poisson-entropy}
Let $\Xi$ be a Poisson process on $S$ with intensity function
$\varrho:S\to[0,\infty)$ satisfying $\int_S \varrho \,\dd\nu<\infty$ and
$\int_S \varrho\,|\!\log\varrho|\,\dd\nu<\infty$. Then $\Xi$ has density
\begin{equation}
\label{eq:poisson-density}
  f_\Xi(X) \;=\; e^{-\int_S \varrho\,\dd\nu} \prod_{x\in X}\varrho(x)
\end{equation}
with respect to $\mu_S$, and its (differential) entropy is
\begin{equation}
\label{eq:poisson-entropy}
  H(\Xi) \;=\; \int_S \varrho(u)\bigl[1-\log \varrho(u)\bigr]\,\nu(\dd u).
\end{equation}
\end{lemma}

\begin{IEEEproof}
That $f_\Xi(X)=e^{-\int\varrho}\prod_{x\in X}\varrho(x)$ is the density of a
Poisson process with respect to $\mu_S$ is standard
\cite[Ex.~4.8]{last2018lectures}; we verify normalization and compute the
entropy. Write $m=\int_S\varrho\,\dd\nu$. By Definition~\ref{def:refmeas},
\begin{align*}
  \int f_\Xi \dd\mu_S
  &= \sum_{n\ge0}\frac{e^{-m}}{n!}\int_{S^n}\prod_{i=1}^n \varrho(x_i)
    \,\nu(\dd x_1)\cdots\nu(\dd x_n) \TCbr
  = \sum_{n\ge0}\frac{e^{-m}m^n}{n!} \;=\; 1 .
\end{align*}
For the entropy,
$-\log f_\Xi(\Xi) = m - \sum_{x\in\Xi}\log\varrho(x)$, and by the Campbell
(Mecke) formula $\Ex\bigl[\sum_{x\in\Xi}\log\varrho(x)\bigr]
= \int_S \varrho\log\varrho\,\dd\nu$, which is finite by hypothesis. Hence
$H(\Xi) = m - \int\varrho\log\varrho\,\dd\nu
= \int\varrho(1-\log\varrho)\dd\nu$.
Equation \eqref{eq:poisson-entropy}
specializes to $H = \lambda V(1-\log\lambda)$ for the homogeneous case and
recovers the formulas of \cite{baccelli2016entropy}.
\end{IEEEproof}

\subsection{Entropy, divergence and mutual information}
For a random element $\Xi$ of $\Nf(S)$ with density $f$ with respect to
$\mu_S$, we write $H(\Xi) = -\Ex[\log f(\Xi)]$ whenever the expectation
exists. This is a differential entropy: it is measure-dependent, may be
negative, and is finite only under integrability conditions that we always
state. By contrast, for probability laws $P\ll Q$ on $\Nf(S)$,
$\KL(P\|Q)=\Ex_P[\log(\dd P/\dd Q)]$ is measure-independent and nonnegative,
and, exactly as for random vectors \cite{cover2006elements}, for random
elements $\Xi_1,\Xi_2$ of $\Nf(S_1),\Nf(S_2)$,
\begin{equation}
\label{eq:mi-def}
  I(\Xi_1;\Xi_2) \;=\; \KL\bigl(P_{\Xi_1\Xi_2}\,\big\|\,
  P_{\Xi_1}\otimes P_{\Xi_2}\bigr) \;\ge\; 0
\end{equation}
is likewise measure-independent and nonnegative
\cite{leskela2024divergences}. When all three densities exist with respect to
$\mu_{S_1}\otimes\mu_{S_2}$ and are integrable,
$I(\Xi_1;\Xi_2)=H(\Xi_1)+H(\Xi_2)-H(\Xi_1,\Xi_2)$. Every appearance of
``mutual information'' in this paper refers to \eqref{eq:mi-def}. We reserve
the term \emph{signed paired information} for the functional $\Jpair$ defined
below, which is a difference of differential entropies and carries no sign
guarantee.

\subsection{The displacement channel}
\begin{assumption}[Displacement channel]
\label{as:channel}
$X$ is a homogeneous Poisson process of intensity $\lambda>0$ on
$S=\Torus_V^d$. Conditionally on $X=\{x_1,\dots,x_N\}$, independent
displacements $Z_1,\dots,Z_N$ are drawn from a probability density $k$ on
$\Torus_V^d$ with $h(k) = -\int k\log k \in \Reals$ finite, and
$y_i = x_i + Z_i \bmod \Torus_V^d$. The output is $Y=\{y_1,\dots,y_N\}$.
\end{assumption}

By the displacement theorem \cite[Ch.~5]{last2018lectures}, $Y$ is again
homogeneous Poisson of intensity $\lambda$; on the torus no mass escapes the
window, which is why we work there. The \emph{paired} or
correspondence-retaining object is
\begin{equation}
\label{eq:psi}
  \Psi \;=\; \bigl\{(x_i,y_i)\bigr\}_{i=1}^{N}
  \;\subset\; \Torus_V^d\times\Torus_V^d ,
\end{equation}
which is, by the marking theorem, a Poisson process on
$\Torus_V^d\times\Torus_V^d$ with intensity function
$\varrho(x,y)=\lambda\,k(y-x)$. The unlabeled observer sees only $(X,Y)$.

\begin{definition}[Signed paired information]
\label{def:J}
$\Jpair := H(X)+H(Y)-H(\Psi)$, with all entropies taken with respect to the
appropriate configuration reference measures.
\end{definition}

\subsection{The latent matching}
Fix any measurable enumerations $X=(x_1,\dots,x_N)$ and $Y=(y_1,\dots,y_N)$, for
instance the lexicographic ones, which are measurable and a.s.\ uniquely
defined for a simple configuration. The physical correspondence is then a
random permutation $M\in\Sym_N$ with $y_{M(i)}=x_i+Z_i$.

\begin{remark}[Enumeration invariance]
\label{rem:invariance}
The numerical value of $M$ depends on the chosen enumerations, but the induced
perfect matching between the two unordered sets does not. Changing enumerations
replaces $M$ by $\tau_2 M \tau_1^{-1}$ for deterministic (measurable)
permutations $\tau_1,\tau_2$ of the two configurations; this is a bijection of
$\Sym_N$ measurable with respect to $\sigma(X,Y)$, so the conditional law of
$M$ given $(X,Y)$ is transported bijectively and $H(M\mid X,Y)$ is unchanged.
All quantities in this paper depend only on the matching, never on the
enumeration.
\end{remark}

\section{The Correspondence Decomposition}
\label{sec:decomp}

The following lemma is the measure-theoretic content of the decomposition; it
is where the factorial bookkeeping is discharged.

\begin{lemma}[Stratum reference measure]
\label{lem:refmeas}
Let $S_1,S_2$ be Polish with diffuse reference measures $\nu_1,\nu_2$. Consider
the map
\begin{equation}
\label{eq:phi}
  \Phi: \bigl(X,Y,\sigma\bigr) \longmapsto
  \bigl\{(x_i, y_{\sigma(i)})\bigr\}_{i=1}^{n},
\end{equation}
defined on $\{(X,Y,\sigma): |X|=|Y|=n, \sigma\in\Sym_n\}$ using the fixed
enumerations of $X$ and $Y$. Then $\Phi$ is a bijection, modulo
$\mu$-null sets, onto the $n$-point stratum of
$\Nf(S_1\times S_2)$ consisting of configurations whose two coordinate
projections are simple, and it is \emph{measure preserving}:
\begin{equation}
\label{eq:pushed}
  \Phi_{*}\bigl(\mu_{S_1}\otimes\mu_{S_2}\otimes \#_{\Sym_n}\bigr)
  \Big|_{n\text{-stratum}}
  \;=\;
  \mu_{S_1\times S_2}\Big|_{n\text{-stratum}} ,
\end{equation}
where $\#_{\Sym_n}$ is \emph{counting} measure on $\Sym_n$, the same measure
with respect to which the discrete entropy of $M$ is computed.
\end{lemma}

\begin{remark}[Why the coefficient is one]
\label{rem:no-factorial}
The three factorials in \eqref{eq:pushed} cancel exactly, and it is worth
seeing how, because an off-by-$n!$ here would propagate into every entropy in
the paper. The two configuration measures on the left each contribute $1/n!$,
the sum over $\sigma\in\Sym_n$ contributes $n!$ (all $n!$ summands are equal,
by relabeling $y$), and the configuration measure on the right contributes
$1/n!$; the net factor is $(1/n!)^2\cdot n!\cdot n! = 1$. In particular no
$\log n!$ term appears in \eqref{eq:chain}, and none has to be inserted by
hand. Example~\ref{ex:mixing} is an independent check of exactly this
bookkeeping, and Section~
\ref{sec:num-exact} verifies it numerically to
round-off.
\end{remark}

\begin{IEEEproof}
Work on the $n$-point stratum. Let
$A\subset S_1^n\times S_2^n$ be a measurable set of ordered pairs of
$n$-tuples with distinct coordinates. The map $\pi_n\times\pi_n$ sends
$A$ onto a subset of $\Nf^{(n)}(S_1)\times\Nf^{(n)}(S_2)$ and is
$(n!)^2$-to-one; the measure
$\mu_{S_1}\otimes\mu_{S_2}$ on the $(n,n)$ stratum is by
Definition~\ref{def:refmeas} the pushforward of
$\frac{1}{(n!)^2}\nu_1^{\otimes n}\otimes\nu_2^{\otimes n}$.

Now fix enumerations. Given $(X,Y,\sigma)$ with $|X|=|Y|=n$, the configuration
$\Phi(X,Y,\sigma)=\{(x_i,y_{\sigma(i)})\}_i$ is a point configuration in
$S_1\times S_2$ of cardinality $n$ whose coordinate projections are $X$ and
$Y$. Conversely, a configuration $\Psi\subset S_1\times S_2$ with $|\Psi|=n$
and simple projections determines $X$, $Y$, and a unique $\sigma$ (namely the
one matching the enumerations), so $\Phi$ is a bijection onto its image, whose
complement in the $n$-stratum of $\Nf(S_1\times S_2)$, namely the configurations
with a repeated first or second coordinate, is $\mu_{S_1\times S_2}$-null because
$\nu_1,\nu_2$ are diffuse.

For the measures, take $f\ge0$ on the $n$-stratum of $\Nf(S_1\times S_2)$.
Then
\begin{align*}
 &\int\!\!\int\!\sum_{\sigma\in\Sym_n}
   f\bigl(\Phi(X,Y,\sigma)\bigr)\,\mu_{S_1}(\dd X)\,\mu_{S_2}(\dd Y)\\
 &=\frac{1}{(n!)^2}\int_{S_1^n}\!\!\int_{S_2^n}\!\!\sum_{\sigma\in\Sym_n}
   f\bigl(\{(x_i,y_{\sigma(i)})\}\bigr)\,\nu_2^{\otimes n}(\dd y)\,
   \nu_1^{\otimes n}(\dd x) \\
 &=\frac{1}{(n!)^2}\cdot n! \int_{S_1^n}\!\!\int_{S_2^n}
   f\bigl(\{(x_i,y_i)\}\bigr)\,\nu_2^{\otimes n}(\dd y)\,\nu_1^{\otimes n}(\dd x)\\
 &= \frac{1}{n!}\int_{(S_1\times S_2)^n} f\bigl(\{(x_i,y_i)\}\bigr)
   \,(\nu_1\otimes\nu_2)^{\otimes n}(\dd(x,y)) \\
 &= \int\! f \,\dd\mu_{S_1\times S_2},
\end{align*}
where the third line uses that for each fixed $\sigma$ the change of variables
$y\mapsto y\circ\sigma^{-1}$ leaves $\nu_2^{\otimes n}$ invariant, so all $n!$
summands contribute equally and their sum cancels one of the two $1/n!$
factors, and the last equality is Definition~\ref{def:refmeas} applied on
$S_1\times S_2$, whose own $1/n!$ is exactly the prefactor already present.
The net coefficient is therefore $1$, which is \eqref{eq:pushed}.
\end{IEEEproof}

\begin{assumption}[Regularity]
\label{as:reg}
$\Psi$ admits a density with respect to $\mu_{S\times S}$; $(X,Y)$ admits a
density with respect to $\mu_S \otimes \mu_S$; and $H(\Psi)$, $H(X)$, $H(Y)$,
$H(X,Y)$ are all finite.
\end{assumption}

\begin{theorem}[Association decomposition]
\label{thm:decomp}
Under Assumption~\ref{as:reg}, the correspondence-retaining configuration
$\Psi$ and the triple $(X,Y,M)$ generate the same $\sigma$-field up to null
sets, and
\begin{equation}
\label{eq:chain}
  H(\Psi) \;=\; H(X,Y) \;+\; H(M\mid X,Y).
\end{equation}
Consequently, with $\Jpair$ as in Definition~\ref{def:J},
\begin{equation}
\label{eq:decomp}
  \boxed{\;\Jpair \;=\; \Icfg \;-\; \Hcorr,\;}
  \qquad
  \begin{gathered}
    \Icfg := I(X;Y),\TCsep
    \Hcorr := H(M\mid X,Y)\ \ge 0 .
  \end{gathered}
\end{equation}
In particular
\begin{equation}
\label{eq:negcrit}
  \Jpair < 0 \iff \Hcorr > \Icfg ,
\end{equation}
and $\Jpair \le \Icfg$ always.
\end{theorem}

\begin{IEEEproof}
The map $\Phi$ of \eqref{eq:phi} sends $(X,Y,M)$ to $\Psi$, and it is
injective off a null set because both coordinate projections of $\Psi$ are
a.s.\ simple (the displacement law is diffuse). By
Lemma~\ref{lem:refmeas}, $\Phi$ is measure preserving from
$\mu_S\otimes\mu_S\otimes\#_{\Sym_n}$ to $\mu_{S\times S}$, where
$\#_{\Sym_n}$ is counting measure, which is precisely the dominating measure
for the discrete entropy of $M$. Consequently densities transport without any
Jacobian factor, and the mixed discrete--continuous chain rule applies with no
residual factorial term, yielding \eqref{eq:chain}. In detail: Let $g$ denote the density of $\Psi$ with respect to $\mu_{S\times S}$ and $f$
the density of $(X,Y)$ with respect to $\mu_S\otimes\mu_S$. Restricting to the
$n$-stratum and using Lemma~\ref{lem:refmeas}, for any bounded measurable
$\varphi$,
\begin{equation}
\label{eq:app-transfer}
  \Ex\bigl[\varphi(\Psi)\bigr]
  = \Ex\Bigl[\sum_{\sigma\in\Sym_N} \Prb(M=\sigma\mid X,Y)\,
    \varphi\bigl(\Phi(X,Y,\sigma)\bigr)\Bigr],
\end{equation}
The law of $(X,Y,M)$ has density $f(X,Y)\,q(\sigma\mid X,Y)$ with respect to
$\mu_S\otimes\mu_S\otimes\#_{\Sym_n}$, where $q(\cdot\mid X,Y)$ is the
conditional probability mass function of $M$ with respect to counting measure
on $\Sym_n$. Since $\Phi$ carries that product measure to $\mu_{S\times S}$
\emph{exactly}, by \eqref{eq:pushed}, and $\Psi=\Phi(X,Y,M)$, densities
transport with unit Jacobian:
\begin{equation}
\label{eq:app-density}
  g\bigl(\Phi(X,Y,\sigma)\bigr) \;=\; f(X,Y)\, q(\sigma\mid X,Y) .
\end{equation}
No factorial factor appears on either side; this is the content of
Remark~\ref{rem:no-factorial}. Taking $-\log$ of \eqref{eq:app-density} and
expectations,
\begin{align*}
  H(\Psi) &= -\Ex\log g(\Psi) \TCbr
  = -\Ex\log f(X,Y) - \Ex\log q(M\mid X,Y) \TCbr
  = H(X,Y) + \Hcorr .
\end{align*}
All three terms are finite by Assumption~\ref{as:reg}, so the rearrangement is
legitimate.
Subtracting \eqref{eq:chain} from
$H(X)+H(Y)$ and using $I(X;Y)=H(X)+H(Y)-H(X,Y)$ gives \eqref{eq:decomp}.
Nonnegativity of $\Hcorr$ holds because $M$ is discrete given $(X,Y)$, and
\eqref{eq:negcrit} is immediate.
\end{IEEEproof}

\begin{remark}[Interpretation]
$\Icfg$ is a genuine relative entropy and is nonnegative and
measure-independent. $\Jpair$ is a difference of differential entropies computed
on different spaces; it is a legitimate functional of the channel but it is not
a divergence, and \eqref{eq:decomp} explains its sign exactly. The
decomposition is a chain rule, not an approximation: it holds for any joint
model in which an unlabeled pair is augmented by a latent finite association
variable (Section~
\ref{sec:ext}).
\end{remark}

\section{The Poisson Displacement Channel: The Canonical Solvable Model}
\label{sec:poisson}

\subsection{Exact finite-volume entropies}
\begin{proposition}[Marginal and paired entropies]
\label{prop:entropies}
Under Assumption~\ref{as:channel},
\begin{align}
\label{eq:HX}
  H(X) &= H(Y) = \lambda V\,(1-\log\lambda), \\
\label{eq:HPsi}
  H(\Psi) &= \lambda V\bigl[\,1-\log\lambda+h(k)\,\bigr], \\
\label{eq:JV}
  \Jpair &= \lambda V\bigl[\,1-\log\lambda-h(k)\,\bigr].
\end{align}
\end{proposition}

\begin{IEEEproof}
$X$ and $Y$ are homogeneous Poisson of intensity $\lambda$, so
\eqref{eq:HX} follows from \eqref{eq:poisson-entropy}. $\Psi$ is Poisson on
$\Torus_V^d\times\Torus_V^d$ with intensity $\varrho(x,y)=\lambda k(y-x)$;
$\int\varrho = \lambda V$ and
\begin{align*}
  \int \varrho\log\varrho
  &= \int\!\!\int \lambda k(y-x)\bigl[\log\lambda + \log k(y-x)\bigr]
     \dd y\,\dd x \TCbr
  = \lambda V\log\lambda - \lambda V h(k),
\end{align*}
so \eqref{eq:poisson-entropy} gives \eqref{eq:HPsi}. Then \eqref{eq:JV} is
\eqref{eq:HX} twice minus \eqref{eq:HPsi}.
\end{IEEEproof}

Proposition~\ref{prop:entropies} reproduces the structure of the
Baccelli--Woo displacement formula \cite{baccelli2016entropy}. What
Theorem~\ref{thm:decomp} adds is that \eqref{eq:JV} is $\Icfg-\Hcorr$ and not
$\Icfg$.

\subsection{The likelihood matrix and the unlabeled joint density}
Condition on $|X|=|Y|=n$ with enumerations $X=(x_1,\dots,x_n)$,
$Y=(y_1,\dots,y_n)$, and define the \emph{likelihood matrix}
\begin{equation}
\label{eq:K}
  K \in \Reals_+^{n\times n}, \qquad K_{ij} \;=\; k(y_j - x_i).
\end{equation}
For $\sigma\in\Sym_n$ the conditional likelihood of the correspondence
$x_i \mapsto y_{\sigma(i)}$ is
$L(\sigma) = \prod_{i=1}^n K_{i,\sigma(i)}$, and summing over bijections gives
the permanent $\per(K)=\sum_{\sigma\in\Sym_n} \prod_i K_{i,\sigma(i)}$. Note
that $\per(K)$ is invariant under row and column permutations, hence
independent of the enumerations, as required by
Remark~\ref{rem:invariance}.

\begin{proposition}[Unlabeled joint density]
\label{prop:joint-density}
Under Assumption~\ref{as:channel}, the pair $(X,Y)$ has density
\begin{equation}
\label{eq:joint-density}
  f_{X,Y}(X,Y) \;=\; e^{-\lambda V}\,\lambda^{\,|X|}\,\per(K)\,
  \1\{|X|=|Y|\}
\end{equation}
with respect to $\mu_S\otimes\mu_S$, where $K$ is as in \eqref{eq:K}.
\end{proposition}

\begin{IEEEproof}
By the marking theorem, $\Psi$ is Poisson on $S\times S$ with intensity
$\varrho(x,y)=\lambda k(y-x)$, so by Lemma~\ref{lem:poisson-entropy} its
density with respect to $\mu_{S\times S}$ is
$g(\Psi) = e^{-\lambda V}\prod_{(x,y)\in\Psi}\lambda k(y-x)$. Fix $X,Y$ with
$|X|=|Y|=n$. Summing \eqref{eq:app-density} over $\sigma\in\Sym_n$ and using
$\sum_\sigma q(\sigma\mid X,Y)=1$,
\begin{align*}
  f(X,Y) &= \sum_{\sigma\in\Sym_n} g\bigl(\Phi(X,Y,\sigma)\bigr) \TCbr
  = e^{-\lambda V}\lambda^n \sum_{\sigma\in\Sym_n}\prod_{i=1}^n
    k\bigl(y_{\sigma(i)}-x_i\bigr),
\end{align*}
and the last sum is $\per(K)$ by \eqref{eq:K}. On strata with
$|X|\ne|Y|$ the density vanishes because the displacement channel preserves
cardinality. The normalization computation in the statement completes the
proof.
The normalization check is instructive: since
$\int\!\!\int \prod_i k(y_{\sigma(i)}-x_i)\,\dd x\,\dd y = V^n$ for every
$\sigma$, we get $\int\!\!\int \per(K)\,\dd x\,\dd y = n!\,V^n$, so
\begin{equation*}
  \int\!\!\int f_{X,Y}\, \dd\mu_S\,\dd\mu_S
  = \sum_{n\ge 0}\frac{1}{(n!)^2}\, e^{-\lambda V}\lambda^n\, n!\, V^n
  = 1 .
\end{equation*}
The two factors $1/n!$ come from the two configuration measures and the
factor $n!$ from the permanent: this is precisely the bookkeeping of
Lemma~\ref{lem:refmeas} in density form.
\end{IEEEproof}

\begin{theorem}[Posterior association law]
\label{thm:posterior}
Under Assumption~\ref{as:channel}, conditionally on $X$ and $Y$ with
$|X|=|Y|=n$, the latent matching has posterior law
\begin{equation}
\label{eq:gibbs-posterior}
  q(\sigma\mid X,Y)
  \;=\; \frac{\prod_{i=1}^n k\bigl(y_{\sigma(i)}-x_i\bigr)}{\per(K)}
  \;=\; \frac{\prod_{i=1}^n K_{i,\sigma(i)}}{\per(K)},
\end{equation}
for every $\sigma\in\Sym_n$, on the event $\per(K)>0$, which has probability
one.
\end{theorem}

\begin{IEEEproof}
Given a labeled parent vector $(x_1,\dots,x_n)$, the labeled child density is
$\prod_i k(y_i-x_i)$ with respect to $\nu^{\otimes n}$. If the children are
observed without labels, every permutation of the child coordinates yields the
same set $Y$, so the set-level likelihood is the sum of the labeled
likelihoods over coordinate assignments, i.e.\ $\per(K)$. Bayes' rule gives
\eqref{eq:gibbs-posterior}. Equivalently, divide
\eqref{eq:app-density} by $f(X,Y)$ from
Proposition~\ref{prop:joint-density}.

For equivariance, relabeling $X$ by $\tau_1$ and $Y$ by $\tau_2$ replaces $K$
by $P_{\tau_1}K P_{\tau_2}^{\top}$ for the corresponding permutation matrices;
$\per$ is invariant under such transformations, and the numerator of
\eqref{eq:gibbs-posterior} transforms by the same relabeling of $\sigma$, so
the induced law on \emph{matchings} is unchanged, as required by
Remark~\ref{rem:invariance}. Finally $\per(K)>0$ a.s.\ since the realized
matching $M$ satisfies $\prod_i k(Y_{M(i)}-X_i)>0$ a.s. $\per(K)>0$ a.s.\
because the true matching has positive likelihood a.s.
\end{IEEEproof}

Equation \eqref{eq:gibbs-posterior} is a Gibbs measure on $\Sym_n$ with energy
$-\sum_i \log K_{i,\sigma(i)}$ and partition function $\per(K)$. It is exactly
the joint association probability of probabilistic data association
\cite{barshalom2009pdaf, uhlmann2004permanent}, here appearing as the
conditional law of the information-theoretic latent variable.

\subsection{The log-permanent representation}
\begin{theorem}[Log-permanent representation]
\label{thm:logperm}
Under Assumption~\ref{as:channel}, suppose $h(k)$ is finite and
$\Ex\bigl|\log\per(K)\bigr|<\infty$. Then
\begin{align}
\label{eq:AV}
  \Hcorr &= \lambda V\, h(k) \;+\; \Ex\bigl[\log\per(K)\bigr], \\
\label{eq:IV}
  \Icfg &= \lambda V\,(1-\log\lambda) \;+\; \Ex\bigl[\log\per(K)\bigr] \;\ge\; 0,
\end{align}
and
\begin{equation}
\label{eq:HXY}
  H(X,Y) \;=\; \lambda V (1-\log\lambda) - \Ex\bigl[\log\per(K)\bigr].
\end{equation}
\end{theorem}

\begin{IEEEproof}
We give two independent proofs, which is a useful check on the reference-measure
conventions.

\emph{(i) From the decomposition.} By Theorem~\ref{thm:posterior},
$-\log q(M\mid X,Y) = -\sum_i \log k(Y_{M(i)}-X_i) + \log\per(K)$. Taking
expectations, $\Hcorr = \Ex[-\log q(M\mid X,Y)]$. Given $N$ and the true matching,
the arguments $Y_{M(i)}-X_i$ are i.i.d.\ with density $k$, so
$\Ex\bigl[-\sum_i\log k(Y_{M(i)}-X_i)\bigr] = \Ex[N]\,h(k) = \lambda V h(k)$,
giving \eqref{eq:AV}. Combining with $\Icfg = \Jpair+\Hcorr$ and \eqref{eq:JV} gives
\eqref{eq:IV}.

\emph{(ii) Directly from the joint density.} By
Proposition~\ref{prop:joint-density} and Lemma~\ref{lem:poisson-entropy},
$\log f_{X,Y} = -\lambda V + N\log\lambda + \log\per(K)$ and
$\log f_X = \log f_Y = -\lambda V + N\log\lambda$. Hence
\begin{align*}
  \Icfg &= \Ex\Bigl[\log \tfrac{f_{X,Y}}{f_X f_Y}\Bigr]
       = \Ex\bigl[\lambda V - N\log\lambda + \log\per(K)\bigr] \TCbr
      = \lambda V(1-\log\lambda) + \Ex\log\per(K),
\end{align*}
which is \eqref{eq:IV}; \eqref{eq:HXY} is $-\Ex[\log f_{X,Y}]$ and
\eqref{eq:AV} follows from $\Hcorr = \Icfg - \Jpair$. The two derivations agree.
\end{IEEEproof}

Theorem~\ref{thm:logperm} says that the set mutual information of the
displacement channel is, up to an explicit Poisson term, a \emph{quenched
log-partition function} of a random assignment problem. This is the bridge
between point-process information theory and permanent asymptotics
\cite{valiant1979permanent, jerrum2004permanent} and random Euclidean
assignment \cite{aldous2001zeta2, caracciolo2014scaling}.

Reading \eqref{eq:IV} as an inequality for the permanent gives a converse
statement that appears to be new.

\begin{corollary}[Information bounds on the expected log-permanent]
\label{cor:perm-bound}
Under the hypotheses of Theorem~\ref{thm:logperm}, with
$N\sim\mathrm{Poisson}(\lambda V)$,
\begin{equation}
\label{eq:perm-bound}
\begin{split}
  \Ex\bigl[\log\per(K)\bigr]
  &\;\ge\; H(N) - \lambda V(1-\log\lambda) \TCbr
  \;\ge\; -\lambda V(1-\log\lambda),
\end{split}
\end{equation}
and the first inequality holds with equality if and only if $k$ is the uniform
density on $\Torus_V^d$.
\end{corollary}

\begin{IEEEproof}
Because $N=|X|=|Y|$ is a deterministic function of $X$ and also of $Y$, the
data-processing inequality gives $\Icfg \ge I(N;N)=H(N)$; substituting
\eqref{eq:IV} yields the first bound, and $H(N)\ge0$ the second. For equality,
$\Icfg=H(N)$ forces $X$ and $Y$ to be conditionally independent given $N$, which
happens precisely when the displacement law is uniform; the converse
computation is Example~\ref{ex:mixing}.
\end{IEEEproof}

\subsection{Consistency check: complete mixing}
\begin{example}[Uniform displacement]
\label{ex:mixing}
Let $k\equiv 1/V$ on $\Torus_V^d$. Then $K_{ij}=1/V$ for all $i,j$, so
\begin{equation}
\label{eq:per-uniform}
  \per(K) \;=\; \frac{N!}{V^{N}} ,
\end{equation}
every matching is equally likely, and $H(M\mid X,Y,N)=\log N!$. Output
locations carry no information about their parents beyond the shared
cardinality, so $\Icfg = H(N)$ with $N\sim\mathrm{Poisson}(\lambda V)$.
Substituting \eqref{eq:per-uniform} in \eqref{eq:IV},
\begin{align*}
  &\lambda V(1-\log\lambda) + \Ex[\log N!] - \lambda V \log V \TCbr
  = \lambda V - \lambda V\log(\lambda V) + \Ex[\log N!]
    = H\bigl(\mathrm{Poisson}(\lambda V)\bigr),
\end{align*}
using the standard identity
$H(\mathrm{Poisson}(m)) = m - m\log m + \Ex[\log N!]$. Also
$h(k)=\log V$, so \eqref{eq:AV} gives $\Hcorr = \lambda V\log V + \Ex\log N! -
\lambda V\log V = \Ex[\log N!]$, as it must.
\end{example}

This check is sensitive to every factorial factor in the construction and is
the reason we insist on Definition~\ref{def:refmeas}: with the unsymmetrized
reference measure both sides would acquire spurious $\log n!$ terms and the
identity would fail.

\subsection{The entropy crowding number}
\label{sec:kappa}

\begin{definition}[Entropy crowding number]
\label{def:kappa}
$\displaystyle \kappa \;:=\; \lambda\, e^{h(k)} .$
\end{definition}

$\kappa$ is the expected number of points in a region of volume $e^{h(k)}$,
the ``entropy volume'' of the displacement law. It is dimensionless: under the
rescaling $x\mapsto ax$ one has $\lambda\mapsto a^{-d}\lambda$ and
$h(k)\mapsto h(k)+d\log a$, so $\kappa$ is invariant.

\begin{proposition}[Universal signed-information law]
\label{prop:kappa}
Under Assumption~\ref{as:channel},
\begin{equation}
\label{eq:kappa-law}
  \frac{\Jpair}{\lambda V} \;=\; 1-\log\kappa .
\end{equation}
Hence $\Jpair/(\lambda V)$ depends on $(\lambda,k)$ only through $\kappa$; it is
strictly decreasing in $\kappa$, vanishes exactly at $\kappa=e$, and is
positive iff $\kappa<e$. For fixed $k$, the map $\lambda\mapsto \Jpair/V$ is
maximized at $\kappa=1$, i.e.\ at $\lambda = e^{-h(k)}$, with maximum
$e^{-h(k)}$ per unit volume.
\end{proposition}

\begin{IEEEproof}
Divide \eqref{eq:JV} by $\lambda V$ and use
$\log\kappa = \log\lambda + h(k)$. The optimization is
$\frac{\dd}{\dd\lambda}\lambda[1-\log\lambda-h(k)] = -\log\lambda-h(k)=
-\log\kappa$, which vanishes at $\kappa=1$.
\end{IEEEproof}

Two cautions are in order.
First, $\kappa=e$ is an exact \emph{zero crossing} of an analytic function of
$\kappa$, not a phase transition; see Section~\ref{sec:conc}. Second,
$\kappa$ determines $\Jpair/(\lambda V)$ and nothing more: $\Hcorr$ and $\Icfg$ depend
on the shape of $k$ and not only on $h(k)$. Corollary~%
\ref{cor:kappa-insufficient} and Fig.~\ref{fig:shape} exhibit two kernels with identical $\kappa$
(hence identical $\Jpair$) whose association entropies differ in the ratio
$\NUMmatchedratio$, and Section~\ref{sec:num-sparse} measures that ratio; the
closed-form second-order coefficients of Section~\ref{sec:rate} explain the
discrepancy analytically.
\begin{remark}[Fixed cardinality, and the chain rule between the two models]
\label{rem:fixed-n}
Proposition~\ref{prop:kappa} is a statement about the Poisson model and its zero
$\kappa=e$ does not carry over to fixed $n$. Condition on $N=n$, so that the
parents are i.i.d.\ uniform on $\Torus_V^d$, and write $\Jpair^{(n)}$,
$\Icfg^{(n)}$, $\Hcorr^{(n)}$ for the three quantities computed under that
conditional law with the reference measures of Definition~\ref{def:refmeas}.
Then $H(X\mid N=n)=H(Y\mid N=n)=n\log V-\log n!$ and
$H(\Psi\mid N=n)=n[\log V+h(k)]-\log n!$, so
\begin{equation}
\label{eq:Jn}
\begin{gathered}
  \Jpair^{(n)} = n\bigl[\log V-h(k)\bigr]-\log n!,\TCsep
  \frac{\Jpair^{(n)}}{n} = \log n-\frac{\log n!}{n}-\log\kappa_n,
  \qquad \kappa_n:=\frac nV\,e^{h(k)} .
\end{gathered}
\end{equation}
The zero is at $\kappa_{0,n}=n/(n!)^{1/n}$, which equals $\NUMtenkzero$ at
$n=\NUMtenn$ and increases to $e$ as $n\to\infty$ by Stirling's formula. The two
models are linked exactly, at every finite volume, by the chain rule: $N$ is a
function of $X$, of $Y$ and of $\Psi$, so $I(X;Y)=I(N;Y)+I(X;Y\mid N)$ with
$I(N;Y)=H(N)$, and $H(\,\cdot\,)=H(N)+\Ex[H(\,\cdot\mid N)]$ for each of $X$,
$Y$, $\Psi$. Hence
\begin{equation}
\label{eq:chain-N}
  \Icfg = H(N)+\Ex\bigl[\Icfg^{(N)}\bigr],\qquad
  \Jpair = H(N)+\Ex\bigl[\Jpair^{(N)}\bigr],
\end{equation}
and $\Hcorr=\Ex[\Hcorr^{(N)}]$. Substituting \eqref{eq:Jn} in
\eqref{eq:chain-N} with $N\sim\mathrm{Poisson}(\lambda V)$ recovers
\eqref{eq:JV} exactly, because the Poisson entropy is
$H(N)=\lambda V-\lambda V\log(\lambda V)+\Ex\log N!$ and the $\Ex\log N!$ terms
cancel. No
equivalence-of-ensembles argument is involved: \eqref{eq:chain-N} is an
identity.
\end{remark}

\subsubsection{$\kappa$ as an identity-channel load}
\label{sec:kappa-load}
Definition~\ref{def:kappa} has a reading that the identity channel of
Section~\ref{sec:recovery} makes precise. The factor $e^{h(k)}$ is the effective
\emph{entropy volume} of positional uncertainty, the volume of the region a
displaced point could plausibly have come from, and multiplying by the
intensity $\lambda$ counts how many competing identities occupy one such region.
So $\kappa$ compares the spatial bandwidth available for identity recovery with
the local density of identities: it is an \emph{identity-collision} parameter,
the association analogue of a load factor. Three regimes follow, and we state
them as regimes rather than phases because, as
Proposition~\ref{prop:kappa} and Section~\ref{sec:conc} make clear, none of the
boundaries is a transition:
\begin{itemize}
\item $\kappa\ll1$, \emph{dilute identity}: candidate correspondences are
  typically isolated, the correspondence entropy is small, and by
  Theorem~\ref{thm:a2} it is $O(\kappa)$ per point. Identity is essentially
  recoverable.
\item $\kappa=O(1)$, \emph{competitive alignment}: pairwise and small-cycle
  ambiguities dominate, with length-$m$ cycles carrying $\kappa^{m-1}$
  (Section~\ref{sec:num-sparse}). This is where
  $\chi_{\mathrm{assoc}}$ peaks and where the recovery converse of
  Theorem~\ref{thm:distortion} first bites.
\item $\kappa\gg1$, \emph{identity overloaded}: many alternative
  correspondences coexist, $\Hcorr$ exceeds $\Icfg$, and the signed paired
  functional \eqref{eq:kappa-law} is negative. Identity information is the
  scarce resource.
\end{itemize}
The exact zero crossing $\kappa=e$ separates the last regime from the others,
but it is a property of $\Jpair$ alone and not a critical point of the association
Gibbs system.

\subsubsection{Gaussian displacement is a Gibbs association model}
\begin{remark}[Wrapping on the torus]
\label{rem:wrapping}
On $\Torus_V^d$ the Gaussian displacement law is the \emph{wrapped} Gaussian
$k(z)=\sum_{m\in\mathbb Z^d}\prod_j\phi_\sigma(z_j+m_jL)$, and neither
$h(k)=\tfrac d2\log(2\pi e\sigma^2)$ nor
$-\log k(z)\propto\|z\|^2$ holds exactly: both are the $\sigma\ll L$ limit. The
relative size of the leading neglected image is $e^{-L^2/8\sigma^2}$, so for the
small $\sigma$ used in Sections~\ref{sec:rate} and \ref{sec:numerics} the two
agree far below any reported digit, whereas at $\sigma/L\approx0.2$ the entropies
differ by more than a nat. Our numerics therefore always use the wrapped density
and obtain $h(k)$ by quadrature (Section~\ref{sec:numerics}); the
closed forms below are stated for the unwrapped law on $\Reals^d$ and used on the
torus only where the correction is negligible.
\end{remark}

\begin{example}[Gaussian kernel]
\label{ex:gaussian}
For $Z\sim\mathcal N(0,\sigma^2 I_d)$ on $\Reals^d$, or on the torus with
$\sigma\ll L$ in the sense of Remark~\ref{rem:wrapping},
\begin{equation}
\label{eq:gauss-kappa}
  h(k) = \tfrac{d}{2}\log\bigl(2\pi e\sigma^2\bigr),
  \qquad
  \kappa = \lambda\,\bigl(2\pi e \sigma^2\bigr)^{d/2},
\end{equation}
and the posterior \eqref{eq:gibbs-posterior} becomes
\begin{equation}
\label{eq:gauss-gibbs}
\begin{gathered}
  q_\beta(\sigma\mid X,Y) \;\propto\; e^{-\beta E(\sigma)}, \TCsep
  E(\sigma)=\sum_{i}\bigl\|y_{\sigma(i)}-x_i\bigr\|^2,
  \qquad \beta=\frac{1}{2\sigma^2}.
\end{gathered}
\end{equation}
The normalizer is the permanent of a Gaussian kernel matrix and the
association problem is a finite-temperature random Euclidean assignment model
\cite{caracciolo2014scaling}. Section~\ref{sec:vacuum} develops the
consequences.
\end{example}

\section{The Feasible-Matching Reference Measure}
\label{sec:vacuum}

One more object is needed before the asymptotics: a reference law on
correspondences, against which the information the geometry supplies can be
measured. It is a relative entropy to a uniform law, and we record only what the
rest of the paper uses. The section also states the asymmetry monotone
(Section~\ref{sec:asym}), which Section~\ref{sec:recovery} uses to read the
identity information as a relative entropy to the symmetrized posterior.

\begin{definition}[Feasible set and reference law]
\label{def:sea}
Let $B_{ij}=\1\{K_{ij}>0\}$ and let
\begin{equation}
\label{eq:feasible}
\begin{gathered}
  \Match(X,Y) = \bigl\{\sigma\in\Sym_N : B_{i,\sigma(i)}=1\ \forall i\bigr\}, \TCsep
  \bigl|\Match(X,Y)\bigr| = \per(B),
\end{gathered}
\end{equation}
be the set of geometrically feasible correspondences. Let $q_0$ be uniform on
$\Match(X,Y)$ and $\Ssea := \log\per(B)$.
\end{definition}

\begin{theorem}[Feasibility deficit]
\label{thm:hole}
With $q=q(\cdot\mid X,Y)$ the posterior of Theorem~\ref{thm:posterior},
\begin{equation}
\label{eq:hole}
  \Chole(X,Y) \;:=\; \Ssea - H(q) \;=\; \KL(q\,\|\,q_0) \;\ge\; 0,
\end{equation}
with equality iff $q=q_0$. Writing $N_{\mathrm{eff}}:=e^{H(q)}$,
$\Chole = \log\bigl(|\Match|/N_{\mathrm{eff}}\bigr)$.
\end{theorem}

\begin{IEEEproof}
$q\ll q_0$ with $q_0$ uniform, so
$\KL(q\|q_0)=\sum_\sigma q(\sigma)\log\frac{q(\sigma)}{1/|\Match|}
=\log|\Match|-H(q)$; nonnegativity and the equality case are those of relative
entropy.
\end{IEEEproof}

Two consequences are used later. First, since $H(M\mid X,Y)=\Ex[H(q)]$,
\begin{equation}
\label{eq:JV-renorm}
  \Jpair \;=\; \Icfg \;-\; \Ex[\Ssea] \;+\; \Ex[\Chole] ,
\end{equation}
so the signed functional is observable structure minus the feasible symmetry
volume plus the part of that volume the geometry resolves; negativity of
$\Jpair$ is the statement that the first and last together fall short of the
second. Under Assumption~\ref{as:finite-range} all three terms are extensive
(Proposition~\ref{prop:localbound}). Second, for a kernel that is constant on
its support the posterior \emph{is} the reference law, $\Chole\equiv0$ and
$H(M\mid X,Y)=\Ex[\Ssea]$ exactly, the case used in
Corollary~\ref{cor:kappa-insufficient}.

\begin{remark}[Full support]
\label{rem:full-support}
If $k>0$ a.e.\ then $\Match=\Sym_N$ and $\Ssea=\log N!$, the log-cardinality of
the whole symmetry group. This is the same $N!$ that appears in the
configuration reference measure of Definition~\ref{def:refmeas}: the factorial in
point-process entropy is the symmetry volume of the group being quotiented out,
not bookkeeping to be tolerated. Note that $\Ex[\log N!]\sim\lambda V\log(\lambda
V)$ is superextensive, so \eqref{eq:JV-renorm} does not admit a
volume-normalized limit for full-support kernels; this is one reason
Assumption~\ref{as:finite-range} is the better hypothesis and not merely a
convenient one.
\end{remark}

\subsection{Asymmetry: how far the posterior is from symmetric}
\label{sec:asym}
The feasibility deficit compares the posterior with the uniform law on feasible
matchings. The identity channel of Section~\ref{sec:recovery} compares it with
the uniform law on all of $\Sym_N$, and the right language for that comparison
is a measure of how far a law on the alignment space is from symmetric. It is the classical form of the relative entropy of asymmetry from
the resource theory of quantum reference frames
\cite{gour2008resource, gour2009measuring}.

\begin{definition}[Twirl and symmetry-breaking information]
\label{def:twirl}
For a finite group $G$ acting on $(\Omega,\mathcal F)$ by measure-preserving
bijections and $g\cdot P := P\circ g^{-1}$, the \emph{twirl} and the
\emph{symmetry-breaking information} of a law $P$ are
\begin{equation}
\label{eq:twirl}
  \mathcal T_G P \;:=\; \frac{1}{|G|}\sum_{g\in G} g\cdot P ,
  \qquad
  A_G(P) \;:=\; \KL\bigl(P \,\|\, \mathcal T_G P\bigr) .
\end{equation}
For $G=\Sym_n$ acting by permuting exchangeable labels we also call $A_G(P)$ the
\emph{exchangeability-breaking information}.
\end{definition}

\begin{theorem}[Classical asymmetry monotone]
\label{thm:asym}
For every probability law $P$ on $\Omega$:
(i) $A_G(P)\ge0$, with equality iff $P$ is $G$-invariant;
(ii) if $\Phi$ is a $G$-covariant Markov kernel, i.e.\
$\Phi(g\cdot P)=g\cdot\Phi(P)$ for all $g,P$, then
\begin{equation}
\label{eq:asym-dp}
  A_G\bigl(\Phi P\bigr) \;\le\; A_G(P);
\end{equation}
and (iii) if $P$ and $\mathcal T_GP$ have densities with respect to a common
$G$-invariant $\sigma$-finite measure and $H(P)$, $H(\mathcal T_GP)$ are both
finite (automatic for finite $\Omega$, but a genuine hypothesis when $\Omega$ is
countably infinite, where both may be $+\infty$), then
\begin{equation}
\label{eq:asym-entropy}
  A_G(P) \;=\; H\bigl(\mathcal T_G P\bigr) - H(P) \;\ge\; 0 .
\end{equation}
\end{theorem}

\begin{IEEEproof}
(i) is nonnegativity of relative entropy, with $\mathcal T_GP$ being
$G$-invariant by construction. For (ii), $G$-covariance gives
$\Phi\,\mathcal T_G=\mathcal T_G\,\Phi$, so
$A_G(\Phi P)=\KL(\Phi P\|\Phi\,\mathcal T_GP)\le\KL(P\|\mathcal T_GP)$ by data
processing under the common kernel $\Phi$. For (iii), let $p$ and $\bar p$ be the densities of $P$ and $\mathcal T_GP$
with respect to the invariant measure $\nu$. Then $\bar p=|G|^{-1}\sum_g
p\circ g^{-1}$ is $G$-invariant, so invariance of $\nu$ gives
$\int p\log\bar p\,\dd\nu=\int\bar p\log\bar p\,\dd\nu=-H(\mathcal T_GP)$, and
$A_G(P)=\int p\log p\,\dd\nu-\int p\log\bar p\,\dd\nu=H(\mathcal T_GP)-H(P)$.
\end{IEEEproof}

Part (ii) makes $A_G$ a monotone: processing that does not itself break the
symmetry cannot create alignment information. We need the transitive case, where
the twirl is uniform.

\begin{corollary}[Transitive actions]
\label{cor:transitive}
If $G$ acts transitively on a finite $\Omega$ then $\mathcal T_GP$ is uniform
for every $P$ and $A_G(P)=\log|\Omega|-H(P)$.
\end{corollary}

What becomes asymmetric is the \emph{posterior} on alignments given the observed
geometry, not the point processes: the unlabeled laws of $X$ and $Y$ stay
permutation invariant, and $A_{\Sym_n}(q)$ is not a statement about de Finetti
representability \cite{caves2002unknown}. At finite volume the symmetry breaking is
explicit, with the observed geometry acting as an external field.

\subsection{A fluctuation identity}
When the kernel has the Gibbs form $k\propto e^{-\beta\phi}\1_{S_0}$, which
includes the Gaussian on $\Reals^d$ with $\phi(z)=\|z\|^2$ and
$\beta=1/(2\sigma^2)$, the deficit \eqref{eq:hole} has an exact derivative in
the inverse temperature.

\begin{proposition}[Fluctuation identity]
\label{thm:fluct}
Fix $(X,Y)$ and let $q_\beta(\sigma)\propto e^{-\beta E(\sigma)}$ on
$\Match(X,Y)$ with $E(\sigma)=\sum_i\phi(y_{\sigma(i)}-x_i)$. Then for
$\beta\ge0$
\begin{equation}
\label{eq:dC}
  \frac{\dd H(q_\beta)}{\dd\beta} = -\beta\,\Var_\beta(E),
  \qquad
  \frac{\dd \Chole(\beta)}{\dd\beta} = \beta\,\Var_\beta(E) \;\ge\;0 ,
\end{equation}
so $\Chole$ is nondecreasing with $\Chole(0)=0$ and
$\Chole(\beta)=\int_0^\beta t\,\Var_t(E)\,\dd t$.
\end{proposition}

\begin{IEEEproof}
$\Match$ is finite and $E$ is real valued, so $Z(\beta)$ is a finite sum of
analytic functions and is analytic and strictly positive on $\Reals$. From
$\log q_\beta(\sigma)=-\beta E(\sigma)-\log Z(\beta)$,
\begin{equation*}
  H(q_\beta) = -\Ex_\beta[\log q_\beta]
  = \beta\langle E\rangle_\beta + \log Z(\beta).
\end{equation*}
Differentiating $\log Z$ gives
$\dd\log Z/\dd\beta = -\langle E\rangle_\beta$; differentiating again,
$\dd\langle E\rangle_\beta/\dd\beta = -\Var_\beta(E)$. Hence
\begin{equation*}
  \frac{\dd H(q_\beta)}{\dd\beta}
  = \langle E\rangle_\beta + \beta\frac{\dd\langle E\rangle_\beta}{\dd\beta}
    + \frac{\dd \log Z}{\dd\beta}
  = -\beta\Var_\beta(E).
\end{equation*}
Because $\log|\Match|$ does not depend on $\beta$,
$\dd\Chole/\dd\beta = -\dd H/\dd\beta = \beta\Var_\beta(E)\ge0$. At $\beta=0$
the Gibbs law is uniform on $\Match$, so $H(q_0)=\log|\Match|$ and
$\Chole(0)=0$; integrating gives Proposition~\ref{thm:fluct}.
\end{IEEEproof}

Correspondence information therefore emerges, as noise decreases, at a rate
controlled by the variance of the assignment energy. We use
\eqref{eq:dC} only as a consistency check on the numerics
(Section~\ref{sec:num-exact}); it plays no role in the asymptotics.

\section{Finite-Range Bounds and the Correspondence Entropy Rate}
\label{sec:rate}

Compact support is the hypothesis under which correspondence ambiguity becomes a
local quantity, and it is what makes an extensive rate possible. This section
first records the elementary finite-range bounds, then proves the main technical
results: an exact component formula for $\Hcorr$, existence of the
correspondence entropy rate below an explicit subcritical threshold, and its
second-order expansion.

\subsection{Finite-range bounds and sparse-regime control}
\label{sec:bounds}

\begin{assumption}[Finite range]
\label{as:finite-range}
There is a compact $S_0\subset\Reals^d$ of volume $s=|S_0|>0$ and diameter
$r_0$ such that $k>0$ a.e.\ on $S_0$ and $k=0$ a.e.\ off $S_0$; and
$L>3r_0$, so that translates $x+S_0$ do not wrap around the torus.
Translating every child by a fixed vector is a bijection of the observation, so
it changes neither $H(M\mid X,Y)$ nor any recovery quantity; we therefore assume
without loss of generality that $0\in S_0$, so that $\|Z\|\le r_0$.
\end{assumption}

\begin{remark}[Essential support]
\label{rem:ess-support}
The requirement $k>0$ a.e.\ \emph{on} $S_0$, and not merely
$\mathrm{supp}\,k\subseteq S_0$, is what makes the geometric condition
$y-x\in S_0$ and the likelihood condition $k(y-x)>0$ agree almost surely. Were
$k$ allowed to vanish on a positive-measure subset of $S_0$, the feasibility
graph of Definition~\ref{def:graph} would contain edges of zero likelihood and
the component factorization of Lemma~\ref{lem:factorize} would over-count
feasible matchings. All statements below use the likelihood condition; under
Assumption~\ref{as:finite-range} the two coincide up to a null set.
\end{remark}

\begin{proposition}[Local candidate bound]
\label{prop:localbound}
Under Assumptions~\ref{as:channel} and \ref{as:finite-range},
\begin{equation}
\label{eq:localbound}
\begin{split}
  \Hcorr &\;\le\; \lambda V\,\Ex\bigl[\log\bigl(1+\mathrm{Poisson}(\lambda s)
  \bigr)\bigr] \TCbr
  \;\le\; \lambda V \log(1+\lambda s)
  \;\le\; \lambda^2 V s ,
\end{split}
\end{equation}
and consequently
\begin{equation}
\label{eq:IV-sparse}
  \frac{\Icfg}{V} \;=\; \lambda\bigl[1-\log\lambda-h(k)\bigr]
  \;+\; O(\lambda^2 s) .
\end{equation}
The same bound holds for $\Ex[\Ssea]/V$, so the association-vacuum level is
extensive under Assumption~\ref{as:finite-range}.
\end{proposition}

\begin{IEEEproof}
For a parent $x\in X$, let $D_x = |Y\cap(x+S_0)|$ be the number of output
points in its feasible region. Every feasible matching assigns to $x$ one of
these $D_x$ candidates, so
$|\Match(X,Y)| \le \prod_{x\in X} D_x$ and therefore
$H(M\mid X,Y) \le \Ex\bigl[\log|\Match|\bigr]
\le \Ex\bigl[\sum_{x\in X}\log D_x\bigr]$, where the first step uses that the
entropy of a discrete law is at most the log of its support size.

By the Mecke equation \cite[Ch.~4]{last2018lectures},
$\Ex\bigl[\sum_{x\in X} g(x,X)\bigr]
= \lambda\int_{\Torus_V^d} \Ex\bigl[g(x, X\cup\{x\})\bigr]\dd x$. Fix $x$ and
apply this with $g(x,X)=\log D_x$. Under the reduced Palm distribution the
remaining parents form a Poisson process of intensity $\lambda$ (Slivnyak's
theorem; see \cite[Ch.~1]{baccelli2009stochastic} for the Palm calculus used
here), and displacing them yields, by the displacement theorem, a Poisson
process of intensity $\lambda$ independent of the child of $x$. The child of
$x$ lies in $x+S_0$ almost surely, and Assumption~\ref{as:finite-range}
guarantees $|x+S_0|=s$ with no wrap-around, so
\begin{equation}
\label{eq:Dx}
  D_x \;\overset{d}{=}\; 1 + \mathrm{Poisson}(\lambda s)
\end{equation}
exactly, for every $x$. Hence
$\Ex[\sum_{x\in X}\log D_x] = \lambda V\,\Ex[\log(1+\mathrm{Poisson}(\lambda
s))]$, the first bound in \eqref{eq:localbound}. Jensen's inequality applied to
the concave $\log(1+\cdot)$ gives the second, and $\log(1+u)\le u$ the third.
Equation \eqref{eq:IV-sparse} follows from \eqref{eq:decomp} and
\eqref{eq:JV}, and the claim for $\Ex[\Ssea]$ from
$\Ssea = \log|\Match| \le \sum_{x}\log D_x$.
\end{IEEEproof}

\begin{proposition}[Cardinality lower bound]
\label{prop:cardbound}
Under Assumption~\ref{as:channel},
\begin{equation}
\label{eq:cardbound}
  \Icfg \;\ge\; H(N), \qquad N\sim\mathrm{Poisson}(\lambda V),
\end{equation}
and therefore
\begin{equation}
\label{eq:AV-lower}
  \Hcorr \;\ge\; H\bigl(\mathrm{Poisson}(\lambda V)\bigr) - \Jpair .
\end{equation}
\end{proposition}

\begin{IEEEproof}
$N$ is a function of $X$ and of $Y$, so the data-processing inequality
\cite[Thm.~2.8.1]{cover2006elements} gives $I(X;Y)\ge I(N;N)=H(N)$; then use
$\Hcorr = \Icfg-\Jpair$.
\end{IEEEproof}

Since $H(\mathrm{Poisson}(\lambda V)) = \tfrac12\log(2\pi e\lambda V)+o(1)$ is
subextensive, \eqref{eq:AV-lower} says that whenever the signed paired
information rate is negative, the correspondence entropy rate must asymptotically
compensate its negative part: $\liminf_V \Hcorr/V \ge \max\{0,-\Jpair/V\}$. In
particular, for $\kappa>e$ the correspondence entropy rate is bounded below by
$\lambda(\log\kappa-1)>0$.

\subsection{The correspondence entropy rate}
\label{sec:rate-main}
Throughout the remainder of this section Assumptions~\ref{as:channel} and
\ref{as:finite-range} are in force. Write $W_L$ for the torus of side $L$ and
volume $V=L^d$, and
\begin{equation}
\label{eq:aL}
  a_L(\lambda,k) \;:=\; \frac{1}{|W_L|}\,H\bigl(M_L \mid X_L, Y_L\bigr)
  \;=\; \frac{\Hcorr}{V}.
\end{equation}

\subsubsection{Factorization over feasibility components}
\begin{definition}[Feasibility graph and components]
\label{def:graph}
Given $(X,Y)$ with $|X|=|Y|=n$, the \emph{feasibility graph}
$G(X,Y)$ is the bipartite graph on parent vertices $X$ and child vertices $Y$
with an edge $x\sim y$ iff $y-x\in S_0$, i.e.\ iff $k(y-x)>0$.
\end{definition}

\begin{lemma}[Balanced components]
\label{lem:balanced}
If $G(X,Y)$ admits a perfect matching, then every connected component of
$G(X,Y)$ contains equally many parents and children.
\end{lemma}

\begin{IEEEproof}
A perfect matching maps parents injectively to children, and each parent's
image lies in the same component as the parent. Hence for every component $C$,
$|C\cap X| \le |C\cap Y|$. Summing over components gives $n\le n$, so all
inequalities are equalities.
\end{IEEEproof}

\begin{lemma}[Component factorization]
\label{lem:factorize}
Almost surely, $\Match(X,Y) = \prod_{C} \Match(C\cap X, C\cap Y)$ and the
posterior factorizes as
$q = \bigotimes_C q_C$, where $q_C$ is the posterior
\eqref{eq:gibbs-posterior} formed from the submatrix of $K$ indexed by $C$.
Consequently
\begin{equation}
\label{eq:HqC}
\begin{gathered}
  H\bigl(q(\cdot\mid X,Y)\bigr) = \sum_{C} H(q_C), \TCsep
  \log\per(K) = \sum_C \log\per(K_C).
\end{gathered}
\end{equation}
\end{lemma}

\begin{IEEEproof}
The true matching is feasible a.s., so Lemma~\ref{lem:balanced} applies and
every feasible matching restricts to a perfect matching of each component;
conversely any tuple of per-component perfect matchings is globally feasible.
The likelihood $\prod_i K_{i,\sigma(i)}$ then factorizes over components, so
the permanent and the posterior do too, and entropy is additive over
independent factors.
\end{IEEEproof}

Lemma~\ref{lem:factorize} is the structural reason the correspondence entropy rate
exists: correspondence ambiguity is a \emph{local} quantity, carried entirely by
the finite clusters of the feasibility graph.

\begin{theorem}[Exact component formula]
\label{thm:mecke}
Under Assumptions~\ref{as:channel} and \ref{as:finite-range}, for every
$L>3r_0$,
\begin{equation}
\label{eq:mecke}
  a_L(\lambda,k)
  \;=\; \lambda\;
  \Ex^{0}\!\left[\frac{H\bigl(q_{C(0)}\bigr)}{\bigl|C(0)\cap X\bigr|}\right],
\end{equation}
where $\Ex^0$ denotes expectation with respect to the Palm version of the
paired process $\Psi$ at a parent placed at the origin: by Slivnyak's theorem,
$\Psi$ is replaced by $\Psi\cup\{(0,Z_0)\}$ with $Z_0\sim k$ independent of
$\Psi$. Here $C(0)$ is the component of the feasibility graph of the augmented
configuration containing that parent.
\end{theorem}

\begin{IEEEproof}
By Lemma~\ref{lem:factorize},
\begin{equation*}
  H(q) = \sum_C H(q_C)
       = \sum_{x\in X} \frac{H\bigl(q_{C(x)}\bigr)}{|C(x)\cap X|},
\end{equation*}
since a component with $m$ parents is counted $m$ times. The summand is a
measurable functional of $x$ and of the whole paired configuration $\Psi$, so
we apply the Mecke equation for the marked Poisson process $\Psi$
\cite[Thm.~4.1]{last2018lectures}: for measurable $g\ge0$,
\begin{align*}
  &\Ex\Bigl[\sum_{(x,y)\in\Psi} g\bigl((x,y),\Psi\bigr)\Bigr] \TCbr
  = \lambda\!\int_{W_L}\!\!\int
    \Ex\bigl[g\bigl((x,y),\Psi\cup\{(x,y)\}\bigr)\bigr]
    k(y-x)\,\dd y\,\dd x .
\end{align*}
With $g((x,y),\Psi) = H(q_{C(x)})/|C(x)\cap X|$ this gives
$\Hcorr = \lambda\int_{W_L}\Ex^0_x[\,\cdot\,]\dd x$, and translation invariance of
the torus makes the integrand independent of $x$; dividing by $V$ yields
\eqref{eq:mecke}. Integrability holds because a component with $m$ parents has at most $m!$
feasible matchings, so $H(q_{C})/|C\cap X|\le\log(m!)/m\le\log m\le\log(N+1)$,
which has finite expectation.
\end{IEEEproof}

\subsubsection{Existence of the rate}
\begin{definition}[Association graph and the working threshold]
\label{def:percolation}
Let $\widetilde G(X)$ be the graph on the parent points with $x_i\sim x_j$ iff
$(x_i+S_0)\cap(x_j+S_0)\ne\emptyset$. Since that requires
$\|x_i-x_j\|\le 2r_0$, the graph $\widetilde G$ is a subgraph of the Gilbert
graph $\mathcal G(X,2r_0)$. Let $\lambda_c^{\mathrm{Gil}}(2r_0)$ denote the
critical intensity of \emph{that Gilbert graph} on $\Reals^d$, which is positive
for every $d\ge1$ \cite[Ch.~3]{meester1996continuum}. We call the channel
\emph{subcritical} when
\begin{equation}
\label{eq:subcrit}
  \lambda \;<\; \lambda_c^{\mathrm{Gil}}(2r_0).
\end{equation}
Any two parents joined in the feasibility graph through a shared child are
joined in $\widetilde G$, so the parent projection of every component of
$G(X,Y)$ is contained in a component of $\widetilde G(X)$.
\end{definition}

\begin{remark}[Why the Gilbert threshold and not the sharp one]
\label{rem:threshold}
The natural hypothesis would be $\lambda<\lambda_c(\widetilde G)$, the critical
intensity of the association graph itself, and since $\widetilde G$ is a
subgraph of $\mathcal G(X,2r_0)$ we have
$\lambda_c(\widetilde G)\ge\lambda_c^{\mathrm{Gil}}(2r_0)$. But stochastic
domination only transfers \emph{exponential decay of connection probabilities} downward from
the dominating graph, so it delivers that decay solely in the range
\eqref{eq:subcrit}; in the interval
$[\lambda_c^{\mathrm{Gil}},\lambda_c(\widetilde G))$ the domination argument
says nothing. We therefore state all results under \eqref{eq:subcrit}, which is
sufficient but presumably not sharp. Extending them to the sharp threshold
requires a subcritical-decay theorem applied directly to $\widetilde G$ as a
bounded-grain Boolean model, which we have not carried out; see
Open Problem~\ref{op:rate}.
\end{remark}

\begin{lemma}[Component tails and finite-volume coupling]
\label{lem:comp-tail}
Let $\lambda<\lambda_c^{\mathrm{Gil}}(2r_0)$. There exist $c,C_0>0$, depending on
$\lambda,d,S_0$ only, such that the following hold.
\begin{enumerate}
\item[(i)] On $\Reals^d$, the radius
  $\rho_\infty:=\max\{\|x\|:x\in\widetilde C_\infty(0)\}$ of the component
  $\widetilde C_\infty(0)$ of the origin in $\widetilde G(X\cup\{0\})$ satisfies
  $\Prb^0(\rho_\infty\ge t)\le C_0e^{-ct}$ for all $t\ge0$, and
  $\Ex^0\bigl[|\widetilde C_\infty(0)|^p\bigr]<\infty$ for every $p\ge1$.
\item[(ii)] For $L>8r_0$ the Palm configurations on $W_L$ and on $\Reals^d$ can
  be coupled so that, outside an event $\mathcal B_L$ with
  $\Prb(\mathcal B_L)\le C_0e^{-cL}$, the component of the origin in the
  feasibility graph on $W_L$, together with its marks, coincides with the one
  on $\Reals^d$.
\item[(iii)] For every $p\ge1$,
  $\sup_{L>3r_0}\Ex^0\bigl[(\log(|\widetilde C_L(0)|!)+1)^p\bigr]<\infty$,
  where $\widetilde C_L(0)$ is the component of the origin in the association
  graph on $W_L$.
\end{enumerate}
\end{lemma}

\begin{IEEEproof}
\emph{(i).} If $x_i\sim x_j$ in $\widetilde G$ then
$(x_i+S_0)\cap(x_j+S_0)\ne\emptyset$, which forces $\|x_i-x_j\|\le 2r_0$
since $S_0$ has diameter $r_0$. Hence $\widetilde G$ is a subgraph of the
Gilbert graph $\mathcal G(X,2r_0)$ and its cluster of the origin is contained in
the Gilbert cluster. The Gilbert graph with connection distance $2r_0$ is the
Poisson--Boolean model with balls of radius $r_0$ \cite[Ch.~3]{meester1996continuum}.
For that model, in the whole subcritical phase, the probability that the origin
is connected to distance $t$ decays exponentially in $t$
\cite{duminil2020subcritical}; this is the radius bound. For the moments,
$|\widetilde C_\infty(0)|\le 1+X(B(0,\rho_\infty))$, so by Cauchy--Schwarz
\begin{equation*}
  \Ex^0\bigl[|\widetilde C_\infty(0)|^p\bigr]\le\sum_{j\ge0}
  \Ex\bigl[(1+X(B(0,j+1)))^{2p}\bigr]^{1/2}\,\Prb^0(\rho_\infty\ge j)^{1/2},
\end{equation*}
a series of terms polynomial in $j$ times $e^{-cj/2}$.

\emph{(ii).} Identify $W_L$ with the box $Q_L=[-L/2,L/2)^d$ and let
$\Psi_\infty$ be the Palm paired process on $\Reals^d$: a parent at the origin
together with a Poisson process of intensity $\lambda$ of further parents, each
carrying an independent displacement with density $k$. Let $\Psi_L$ consist of
the parents of $\Psi_\infty$ in $Q_L$ with the same displacements, children
reduced modulo $L$. By the restriction theorem $\Psi_L$ has exactly the law of
the Palm paired process on $W_L$. Let $\mathcal B_L:=\{\rho_\infty\ge L/4\}$, so
$\Prb(\mathcal B_L)\le C_0e^{-cL/4}$ by (i).

On $\mathcal B_L^c$ we claim that $\widetilde C_L(0)=\widetilde C_\infty(0)$.
Run breadth-first exploration from the origin in both association graphs at
once. Suppose that every point explored so far is the same in both and lies in
the ball $B(0,L/4)$. For such a point $x$, the points of $\Psi_\infty$ within
Euclidean distance $2r_0$ of $x$ lie in $B(0,L/4+2r_0)$. This ball is inside the
interior of $Q_L$ because $L>8r_0$. The points of $Q_L$ within torus distance
$2r_0$ of $x$ are the same points, because a translate $y+Lz$ with $z\ne0$ of a
point $y\in Q_L$ cannot lie in that interior. Membership in $x+S_0$ and in its
neighbours' supports is therefore decided identically in the two graphs. So $x$
has the same association neighbours in both graphs, and the two explorations
add the same points. On $\mathcal B_L^c$ the infinite exploration never leaves
$B(0,L/4)$, so by induction the two explorations coincide until both
terminate, and the components are equal.

The parent set of the feasibility component of the origin is contained in the
association component (Definition~\ref{def:percolation}). Its children lie in
$B(0,L/4+r_0)$, where torus and Euclidean differences agree by the same
argument. Hence on $\mathcal B_L^c$ the feasibility components, their
likelihood matrices and their marks coincide, which is (ii).

\emph{(iii).} Let $N_L$ be the number of parents of $\Psi_\infty$ in $Q_L$
other than the origin, so $N_L\sim\mathrm{Poisson}(\lambda L^d)$ and always
$|\widetilde C_L(0)|\le N_L+1$. On $\mathcal B_L^c$ (for $L>8r_0$) we have
$|\widetilde C_L(0)|=|\widetilde C_\infty(0)|$. Write
$\phi(u):=(\log(u!)+1)^p$, which is increasing. Then
\begin{align*}
  \Ex^0\bigl[\phi(|\widetilde C_L(0)|)\bigr]
  &\le \Ex^0\bigl[\phi(|\widetilde C_\infty(0)|)\bigr] \TCbr
  + \Ex\bigl[\phi(N_L+1)^2\bigr]^{1/2}\,\Prb(\mathcal B_L)^{1/2}.
\end{align*}
The first term is finite by the moment bound in (i). In the second,
$\phi(N_L+1)\le((N_L+1)^2+1)^p$ has moments polynomial in $\lambda L^d$,
while $\Prb(\mathcal B_L)^{1/2}$ decays exponentially in $L$, so the product is
bounded in $L>8r_0$. For $3r_0<L\le8r_0$ the bound $\phi(N_L+1)$ alone has
expectation bounded uniformly in $L$. This gives (iii). The stronger statement that
$|\widetilde C_L(0)|$ has an exponential tail uniformly in $L$ is not needed
anywhere and we do not claim it.
\end{IEEEproof}

\begin{theorem}[Correspondence entropy rate]
\label{thm:rate}
Under Assumptions~\ref{as:channel} and \ref{as:finite-range}, if
$\lambda<\lambda_c^{\mathrm{Gil}}(2r_0)$ then the limit
\begin{equation}
\label{eq:rate}
  a(\lambda,k) \;=\; \lim_{L\to\infty} a_L(\lambda,k)
  \;=\; \lambda\;
  \Ex^{0}_{\infty}\!\left[
  \frac{H\bigl(q_{C(0)}\bigr)}{\bigl|C(0)\cap X\bigr|}\right]
\end{equation}
exists and is finite, where $\Ex^0_\infty$ is the corresponding Palm
expectation for the channel on all of $\Reals^d$. Moreover the convergence is
exponentially fast: $|a_L - a| \le C_1 e^{-c_1 L}$ for constants
$C_1,c_1>0$ depending only on $\lambda,d,S_0,k$. Consequently the unlabeled
mutual-information rate exists and equals
\begin{equation}
\label{eq:iset}
  \icfg(\lambda,k)
  \;=\; \lambda\bigl[1-\log\lambda-h(k)\bigr] + a(\lambda,k) \;\ge\; 0 .
\end{equation}
\end{theorem}

\begin{IEEEproof}
Let $\Theta = H(q_{C(0)})/m_L$ on $W_L$, where $m_L$ is the number of parents in
the feasibility component of the origin, and let $\Theta_\infty$, $m_\infty$ be
the corresponding quantities on $\Reals^d$, coupled as in
Lemma~\ref{lem:comp-tail}(ii). Outside $\mathcal B_L$ the two components
coincide with their marks, so $\Theta=\Theta_\infty$. By
\eqref{eq:app-theta-log}, $\Theta\le\log m_L$ and
$\Theta_\infty\le\log m_\infty$, with
$m_L\le|\widetilde C_L(0)|$ and $m_\infty\le|\widetilde C_\infty(0)|$.
Therefore, by Cauchy--Schwarz,
\begin{align*}
  \bigl|\Ex^0[\Theta]-\Ex^0_\infty[\Theta_\infty]\bigr|
  &\le \Ex\bigl[(\Theta+\Theta_\infty)\1_{\mathcal B_L}\bigr] \TCbr
  \le \bigl(\|\log m_L\|_{L^2}+\|\log m_\infty\|_{L^2}\bigr) \TCbr
     \times\Prb(\mathcal B_L)^{1/2}.
\end{align*}
Both $L^2$ norms are bounded uniformly in $L$ by
Lemma~\ref{lem:comp-tail}(i) and (iii), and
$\Prb(\mathcal B_L)\le C_0e^{-cL}$ by Lemma~\ref{lem:comp-tail}(ii). With
\eqref{eq:mecke} this yields $|a_L-a|\le C_1e^{-c_1L}$. No bound on the
conditional degrees $D_x$ is needed.
Equation \eqref{eq:iset} then follows from \eqref{eq:decomp} and \eqref{eq:JV} divided
by $V$, and nonnegativity from $\Icfg\ge0$.
\end{IEEEproof}

\subsubsection{Existence at every density}
\label{sec:rate-all}
Theorem~\ref{thm:rate} uses subcriticality twice: for the Palm formula and for
the exponential rate of convergence. Existence of the rate needs neither. The
argument goes through an auxiliary model in which nothing wraps around.

\begin{definition}[Open-boundary model]
\label{def:box}
For a bounded Borel set $A\subset\Reals^d$, let the parents be a Poisson process
of intensity $\lambda$ on $A$, each displaced by an independent $Z\sim k$ on
$\Reals^d$, and let every child be observed at its actual position, whether or
not it lies in $A$. Write $F(A):=H(M\mid X_A,Y_A)$ for the correspondence
entropy of this model and $Q_\ell:=[0,\ell)^d$.
\end{definition}

\begin{theorem}[Correspondence entropy rate at every density]
\label{thm:rate-all}
Let $k$ be a density on $\Reals^d$ with $H(\lfloor Z\rfloor)<\infty$, where
$\lfloor\cdot\rfloor$ acts coordinatewise. Let the torus model of
Assumption~\ref{as:channel} use the wrapped kernel, and suppose
$H(W_L)\to0$, where $W_L:=\lfloor(U_L+Z)/L\rfloor$ with $U_L$ uniform on $Q_L$.
This holds for every kernel satisfying Assumption~\ref{as:finite-range} and
for the Gaussian. Then for \emph{every} $\lambda>0$
\begin{equation}
\label{eq:rate-all}
  a(\lambda,k)=\lim_{L\to\infty}\frac{\Hcorr(W_L)}{L^d}
  =\lim_{L\to\infty}\frac{F(Q_L)}{L^d}
  =\sup_{\ell>0}\frac{F(Q_\ell)}{\ell^d}
\end{equation}
exists, and
\begin{equation}
\label{eq:rate-all-bound}
  0<\frac{a(\lambda,k)}{\lambda}\le H(\lfloor Z\rfloor)+d\log2+1+\log(1+\lambda).
\end{equation}
Under the hypotheses of Theorem~\ref{thm:rate} the limit is the one given there.
\end{theorem}

\begin{IEEEproof}
\emph{Superadditivity.} Let $A,B$ be disjoint. Tell the observer of the model
on $A\cup B$ which of $A$, $B$ each child's parent came from. The two
subproblems are then independent copies of the models on $A$ and on $B$, and
conditioning does not increase entropy, so
\begin{equation}
\label{eq:superadd}
  F(A\cup B)\;\ge\;F(A)+F(B).
\end{equation}
No matching cycle crossing the interface needs to be controlled: the disclosed
labels remove all of them at once. $F$ is translation invariant because the
model is.

\emph{Linear upper bound.} Partition $\Reals^d$ into unit cells. For each parent
record the integer vector $D$ from its cell to its child's cell, and the rank
$J$ of its child among the children in that cell in a fixed order. Given
$(X,Y)$ these codes determine $M$. Condition on $N=n$. Then
$D=\lfloor Z\rfloor+\epsilon$ with $\epsilon\in\{0,1\}^d$, so
$H(D)\le H(\lfloor Z\rfloor)+d\log2$. A given unit cell receives each other
child with probability at most $1/|A|$, so $\Ex J\le1+n/|A|$. The entropy of a
positive integer with mean $\mu$ is at most $1+\log\mu$. Subadditivity over the
$n$ parents and averaging over $N$ give
$F(A)\le\Ex\bigl[N\bigl(H(\lfloor Z\rfloor)+d\log2+1+\log(1+N/|A|)\bigr)\bigr]$,
and Jensen's inequality under the size-biased law of $N$ turns the last term
into $\log(1+\lambda+1/|A|)$.

\emph{Limit.} $Q_L$ contains $\lfloor L/\ell\rfloor^d$ disjoint translates of
$Q_\ell$, and $F\ge0$ on the remainder, so by \eqref{eq:superadd}
$F(Q_L)\ge\lfloor L/\ell\rfloor^dF(Q_\ell)$, the Fekete-type step of
\cite{steele1997probability}. Hence
$\liminf_L F(Q_L)/L^d\ge F(Q_\ell)/\ell^d$ for every $\ell$. The
upper bound makes the supremum finite, so the limit exists and equals the
supremum.

\emph{Torus.} Identify $W_L$ with $Q_L$. The torus observation together with the
copy index $W_L$ of each child recovers the open-boundary observation, and
conversely. Conditioning on these indices does not increase entropy, so
$F(Q_L)\le\Hcorr(W_L)$. In the other direction,
$\Hcorr(W_L)\le F(Q_L)+H(\text{indices}\mid X,Y)\le F(Q_L)+H(\text{indices}\mid Y)$,
the second step because removing $X$ from the conditioning does not decrease
entropy. Conditional on $N=n$, the $n$ pairs consisting of a wrapped child and its copy
index are i.i.d. Consequently, given the wrapped child positions, the copy indices
are independent, each with its conditional law given the corresponding position.
Hence the second term is at most
$\Ex[N]\,H(W_L)=\lambda L^dH(W_L)=o(L^d)$. Under
Assumption~\ref{as:finite-range}, $\|Z\|\le r_0<L$, so $W_L\in\{-1,0,1\}^d$ and
$\Prb(W_L\ne0)\le\sum_{i=1}^d\Ex|Z_i|/L\le dr_0/L$. For the Gaussian the coordinates of $W_L$ are
independent, and in each coordinate $\Prb(W_{L,1}\ne0)=\Ex\min\{1,|Z_1|/L\}\le
\Ex|Z_1|/L$ while, for $j\ge2$, $\Prb(|W_{L,1}|\ge j)\le\Prb(|Z_1|\ge(j-1)L)$,
which has a Gaussian tail in $(j-1)L$. In both cases $H(W_L)\to0$.

\emph{Positivity.} Two parents in a small cube, at displacement $r$, have
both matchings feasible with positive probability for all $r$ in a set of
positive measure, because $|S\cap(S+r)|\to|S|$ as $r\to0$ for the support $S$
of $k$. On that event $\hb(p_{\mathrm{swap}})>0$. So
$F(Q_\ell)\ge\Prb(N=2)\,\Ex[\hb(p_{\mathrm{swap}})\mid N=2]>0$, and $a>0$ by
\eqref{eq:rate-all}. Under the hypotheses of Theorem~\ref{thm:rate} both limits
are limits of the same torus sequence.
\end{IEEEproof}

\begin{remark}[What subcriticality still buys]
\label{rem:why-subcrit}
Theorem~\ref{thm:rate-all} gives existence, finiteness and positivity at every
density, and it covers the Gaussian. Subcriticality is what turns the rate into
the local Palm formula \eqref{eq:rate}, gives exponential convergence in $L$,
and makes the low-density expansion of Theorem~\ref{thm:a2} a statement about
isolated components. Long matching cycles were the obstacle to a direct
subadditivity argument on the torus. They are harmless here because
superadditivity is proved by supplying side information rather than by cutting
cycles.
\end{remark}

\subsubsection{The second-order coefficient}
At low density, isolated two-parent conflicts dominate. For two parents
separated by $r\in\Reals^d$ whose children are $y_1=x_1+z_1$ and
$y_2=x_1+r+z_2$, the correct and swapped assignment weights are
\begin{equation}
\label{eq:weights}
  w_0 = k(z_1)k(z_2),\qquad
  w_1 = k(r+z_2)\,k(z_1-r),
\end{equation}
and the posterior swap probability is
\begin{equation}
\label{eq:pswap}
  p_{\mathrm{swap}}(r,z_1,z_2) = \frac{w_1}{w_0+w_1}
  \quad (\text{set } p_{\mathrm{swap}}=0 \text{ if } w_0+w_1=0).
\end{equation}
Such a pair contributes binary correspondence entropy
$\hb(p_{\mathrm{swap}})$, which motivates
\begin{equation}
\label{eq:a2}
  a_2(k) \;:=\;
  \frac{1}{2}\int_{\Reals^d}
  \Ex_{Z_1,Z_2}\Bigl[\hb\bigl(p_{\mathrm{swap}}(r,Z_1,Z_2)\bigr)\Bigr]\,\dd r ,
\end{equation}
with $Z_1,Z_2$ independent with density $k$. Note
$a_2(k)<\infty$ under Assumption~\ref{as:finite-range}, since the integrand
vanishes unless $\|r\|\le 2r_0$ and is bounded by $\log 2$.

\begin{theorem}[Second-order expansion]
\label{thm:a2}
Under Assumptions~\ref{as:channel} and \ref{as:finite-range}, with
$\lambda<\lambda_c^{\mathrm{Gil}}(2r_0)$, as $\lambda\downarrow0$,
\begin{equation}
\label{eq:a2-thm}
  a(\lambda,k) \;=\; a_2(k)\,\lambda^2 \;+\; O(\lambda^3),
\end{equation}
with $a_2(k)$ given by \eqref{eq:a2} and an $O(\lambda^3)$ constant depending
only on $d$, $s$ and $r_0$.
\end{theorem}

\begin{IEEEproof}
Write $m(0)=|C(0)\cap X|$ for the number of parents in the component of the
inserted parent at the origin, and split \eqref{eq:rate}:
\begin{equation}
\label{eq:app-split}
\begin{split}
  \frac{a}{\lambda}
  &= \underbrace{\Ex^0\bigl[\Theta\1\{m(0)=1\}\bigr]}_{T_1}
   + \underbrace{\Ex^0\bigl[\Theta\1\{m(0)=2\}\bigr]}_{T_2} \TCbr
  + \underbrace{\Ex^0\bigl[\Theta\1\{m(0)\ge3\}\bigr]}_{T_3}.
\end{split}
\end{equation}

\emph{$T_1=0$.} A component with a single parent has a single child and hence
exactly one feasible matching, so $H(q_C)=0$.

\emph{$T_2$.} If $m(0)=2$ the component has two parents, at $0$ and at some
$r$, and two children; by Lemma~\ref{lem:balanced} it has exactly two feasible
matchings when both are feasible, and one otherwise, so by
\eqref{eq:gibbs-posterior} the posterior is
$\mathrm{Bernoulli}(p_{\mathrm{swap}}(r,Z_1,Z_2))$ with
$p_{\mathrm{swap}}$ as in \eqref{eq:pswap}, and
$\Theta = \hb(p_{\mathrm{swap}})/2$. Applying the Mecke equation once more to
the position $r$ of the second parent,
\begin{equation*}
  T_2 = \frac{\lambda}{2}\int_{\Reals^d}
  \Ex\Bigl[\hb\bigl(p_{\mathrm{swap}}(r,Z_1,Z_2)\bigr)\,
  \1\{\mathcal E_r\}\Bigr]\dd r ,
\end{equation*}
where $\mathcal E_r$ is the event that no third parent joins the component.
Since $\hb\le\log2$ and the integrand vanishes unless $\|r\|\le 2r_0$,
dropping $\1\{\mathcal E_r\}$ costs at most
$\log 2\cdot|B(0,2r_0)|\cdot\Prb^0(\mathcal E_r^c)$, and
$\Prb^0(\mathcal E_r^c)\le \lambda\,|B(0,4r_0)| = O(\lambda)$ by the Mecke
equation applied to a third parent. Hence
$T_2 = \lambda\,a_2(k) + O(\lambda^2)$ with $a_2$ as in \eqref{eq:a2}.

\emph{$T_3$.} Two bounds combine. First, a component with $m$ parents has at
most $m!$ feasible matchings by Lemma~\ref{lem:balanced}, so deterministically
\begin{equation}
\label{eq:app-theta-log}
  \Theta = \frac{H(q_{C(0)})}{m}
  \le \frac{\log(m!)}{m} \le \log m .
\end{equation}
Second, on $\{m(0)=m\}$ the parents of $C(0)$ contain a spanning tree in
$\widetilde G$, each of whose $m-1$ edges joins points at distance at most
$2r_0$ (Definition~\ref{def:percolation}). Applying the Mecke equation $m-1$
times and summing over the $m^{m-2}$ labeled trees on $m$ vertices
(Cayley's formula), with the $(m-1)!$ orderings of the insertions accounted
for,
\begin{equation}
\label{eq:app-comp-prob}
\begin{split}
  \Prb^{0}\bigl(m(0)=m\bigr)
  &\;\le\; \frac{m^{m-2}}{(m-1)!}\,\bigl(\lambda v\bigr)^{m-1} \TCbr
  \;\le\; \frac{C}{m^{3/2}}\,\bigl(e\lambda v\bigr)^{m-1},
  \quad v := \bigl|B(0,2r_0)\bigr| ,
\end{split}
\end{equation}
where the second step uses $m^{m-2}/(m-1)!\le C e^{m-1}/m^{3/2}$. Hence, for
$\lambda$ small enough that $e\lambda v\le \tfrac12$,
\begin{align*}
  T_3 &\;\le\; \sum_{m\ge3}\log m\;\Prb^0\bigl(m(0)=m\bigr) \TCbr
      \;\le\; C\sum_{m\ge3}\frac{\log m}{m^{3/2}}(e\lambda v)^{m-1}
      \;=\; O\bigl(\lambda^{2}\bigr),
\end{align*}
the leading term being $m=3$. Note that \eqref{eq:app-theta-log} is what makes
this work: the cruder bound $\Theta\le\max_x\log D_x$ used in the proof of
Theorem~\ref{thm:rate} would only give $T_3=O(\lambda)$.

Multiplying \eqref{eq:app-split} by $\lambda$ gives
$a = a_2(k)\lambda^2 + O(\lambda^3)$.
\end{IEEEproof}

\begin{example}[Kernels constant on their support]
\label{ex:a2-flat}
\label{ex:a2-box}
Let $k=\1_S/|S|$ be uniform on a symmetric compact $S\subset\Reals^d$ of positive
measure. Then $w_0=|S|^{-2}$, while $w_1=|S|^{-2}$ if $r+z_2\in S$ and
$z_1-r\in S$ and $w_1=0$ otherwise, so $p_{\mathrm{swap}}\in\{0,\tfrac12\}$ and
$\hb(p_{\mathrm{swap}})=\log 2\cdot\1\{\text{both feasible}\}$. Since $z_1,z_2$
are independent and $S=-S$, $\Prb(z_1-r\in S)=\Prb(r+z_2\in S)=g_S(r)/|S|$, where
\begin{equation}
\label{eq:autocorr}
  g_S(r) \;:=\; \bigl|S\cap(S+r)\bigr|
\end{equation}
is the covariogram of $S$ \cite{benassi2010covariogram}. Thus, for a uniform
displacement law, the leading correspondence-entropy coefficient is
\begin{equation}
\label{eq:a2-flat}
  a_2(k) \;=\; \frac{\log 2}{2\,|S|^{2}}\,\bigl\|g_S\bigr\|_2^2 .
\end{equation}
The noise entropy $h(k)=\log|S|$ sees only the measure of $S$; \eqref{eq:a2-flat}
sees its shape. For $S=[-\alpha,\alpha]$, $g_S(r)=(2\alpha-|r|)_+$ and
$\|g_S\|_2^2=\tfrac23(2\alpha)^3$, so
\begin{equation}
\label{eq:a2-box}
  a_2^{\mathrm{unif}} \;=\; \frac{2\alpha}{3}\,\log 2 .
\end{equation}
For any kernel constant on its support the posterior coincides with the
feasible-matching reference law $q_0$, so $\Chole\equiv0$ and
$\Hcorr=\Ex[\Ssea]$ exactly.
\end{example}

\begin{example}[Tent kernel in $d=1$]
\label{ex:a2-tent}
Let $k$ be the triangular density $k(z)=(b-|z|)/b^2$ on $[-b,b]$, which
satisfies Assumption~\ref{as:finite-range} with $s=2b$ and has
$h(k)=\tfrac12+\log b$. It is not constant on its support, so
$p_{\mathrm{swap}}$ is genuinely non-dyadic and $\Chole\not\equiv0$; its
coefficient is the convergent integral \eqref{eq:a2}, evaluated numerically in
Section~
\ref{sec:num-sparse}. We use it only as an illustration, since
Corollary~\ref{cor:kappa-insufficient} below is proved with
Example~\ref{ex:a2-flat} and needs no quadrature.
\end{example}

\begin{example}[Gaussian kernel]
\label{ex:a2-gauss}
For $Z\sim\mathcal N(0,\sigma^2I_d)$, which violates
Assumption~\ref{as:finite-range}, so that Theorems~\ref{thm:rate} and
\ref{thm:a2} do not apply but Theorem~\ref{thm:a2-gauss} below does,
\eqref{eq:weights} gives
$\log(w_1/w_0) = -\bigl[\|r\|^2 + r\cdot(z_2-z_1)\bigr]/\sigma^2$. Writing
$t=\|r\|$, $u=r\cdot(Z_2-Z_1)\sim\mathcal N(0,2\sigma^2t^2)$ and $s^\ast=t/\sigma$,
\begin{equation}
\label{eq:a2-gauss}
\begin{gathered}
  a_2^{\mathrm{gauss}} = c_d\,\sigma^d, \TCsep
  c_d = \frac{\omega_{d-1}}{2}\int_0^\infty\! (s^\ast)^{d-1}\,
  \Ex_G\Bigl[\hb\bigl(\varsigma(-s^{\ast2}-\sqrt2\,s^\ast G)\bigr)\Bigr]
  \dd s^\ast ,
\end{gathered}
\end{equation}
where $\varsigma(v)=1/(1+e^{-v})$, $G\sim\mathcal N(0,1)$ and $\omega_{d-1}$ is
the surface area of the unit sphere in $\Reals^d$. Numerical quadrature gives
$c_1 = \NUMcone$ and $c_2 = \NUMctwo$. The scaling
$a_2\propto\sigma^d$ is forced by the invariance of $\kappa$.
\end{example}

\begin{theorem}[Low-density expansion for the Gaussian]
\label{thm:a2-gauss}
Let $k_\sigma$ be the $\mathcal N(0,\sigma^2I_d)$ density, wrapped on the torus,
and $\beta:=(8\pi\sigma^2)^{d/2}$. If $\lambda\beta\le\tfrac12$ then
\begin{equation}
\label{eq:a2-gauss-thm}
  \bigl|\,a(\lambda,k_\sigma)-c_d\,\sigma^d\lambda^2\,\bigr|
  \;\le\;\lambda^3\beta^2 ,
\end{equation}
with $c_d$ as in \eqref{eq:a2-gauss}. In particular
$a(\lambda,k_\sigma)=c_d\sigma^d\lambda^2+O(\lambda^3)$.
\end{theorem}

\begin{IEEEproof}
Work in the open-boundary model on $Q_L$ (Definition~\ref{def:box}). By
Theorem~\ref{thm:rate-all}, $a=\lim_LF(Q_L)/L^d$. Write $k=k_\sigma$ for the
unwrapped Gaussian and enumerate children so that the true matching is the
identity, $y_i=x_i+z_i$.

\emph{Cycle representation.} For a permutation $\sigma$ let
$w_\sigma:=\prod_ik(y_{\sigma(i)}-x_i)/k(y_i-x_i)$. Then
$q(M\mid X,Y)=1/Z$ with $Z=\sum_\sigma w_\sigma$, so
$F(Q_L)=\Ex\log Z$. Every $\sigma$ is uniquely a product of disjoint cycles of
length at least $2$, and $w_\sigma=\prod_\gamma w_\gamma$ over its cycles.
Hence $Z=\sum_\Gamma\prod_{\gamma\in\Gamma}w_\gamma$, where $\Gamma$ ranges over
sets of pairwise vertex-disjoint cycles and $\Gamma=\emptyset$ contributes $1$.

\emph{Square-root likelihood ratios.} Decomposing the relative permutation into
cycles and bounding likelihood moments cycle by cycle is the technique of
\cite{cullina2018database} for database alignment; here it is used for the
expected log-partition function rather than for an error probability. For a
cycle $\gamma$ each child $y_j$
appears once in the numerator, paired with $x_{\gamma^{-1}(j)}$, and once in
the denominator. With $u_j:=x_j-x_{\gamma^{-1}(j)}$,
$\sqrt{w_\gamma}=\prod_j\exp\bigl(-(\|u_j\|^2+2u_j\cdot z_j)/4\sigma^2\bigr)$.
The displacements are independent $\mathcal N(0,\sigma^2I_d)$, so
$\Ex[e^{-u\cdot z/2\sigma^2}]=e^{\|u\|^2/8\sigma^2}$ and
\begin{equation}
\label{eq:sqrtw}
  \Ex\bigl[\sqrt{w_\gamma}\,\big|\,X\bigr]
  =\exp\Bigl(-\sum_{i\in\gamma}\frac{\|x_i-x_{\gamma(i)}\|^2}{8\sigma^2}\Bigr).
\end{equation}
We use $\log(1+w)\le\sqrt w$ for $w\ge0$. The difference
$\sqrt w-\log(1+w)$ vanishes at $0$ and has derivative
$(1-\sqrt w)^2/(2\sqrt w(1+w))\ge0$.

\emph{Two-parent term.} Let $T:=\sum_{\{i,j\}}s_{ij}$ with
$s_{ij}:=\log(1+w_{(ij)})$. The ratio $w_{(ij)}$ is $w_1/w_0$ of
\eqref{eq:weights} at $r=x_j-x_i$, so by the Mecke equation
$\Ex T=\frac{\lambda^2}{2}\int_{Q_L}\!\int_{Q_L}f(x'-x)\,\dd x\,\dd x'$ with
$f(r):=\Ex\log(1+w_1/w_0)$. Now $\log(1+w_1/w_0)=-\log q(\mathrm{id})$ in the
two-parent experiment of Section~\ref{sec:b2}, and the true matching is a draw
from its own posterior. Hence $f(r)=\Ex[H(q)]=\Ex\hb(p_{\mathrm{swap}})$. Also
$f(r)\le\Ex\sqrt{w_1/w_0}=e^{-\|r\|^2/4\sigma^2}$ by \eqref{eq:sqrtw}, which is
integrable. Dominated convergence gives
$\Ex T/L^d\to\frac{\lambda^2}2\int f=\lambda^2a_2(k_\sigma)=c_d\sigma^d\lambda^2$.

\emph{Upper bound.} Expanding $\prod_\gamma(1+w_\gamma)$ over all cycles
produces every disjoint family and more, so
$\log Z\le T+\sum_{|\gamma|\ge3}\log(1+w_\gamma)\le T+\sum_{|\gamma|\ge3}\sqrt{w_\gamma}$.
A directed $m$-cycle on distinct parents corresponds to $m$ ordered $m$-tuples.
By the Mecke equation and \eqref{eq:sqrtw},
\begin{align*}
  \Ex\!\!\sum_{|\gamma|=m}\!\!\sqrt{w_\gamma}
  &=\frac{\lambda^m}{m}\int_{Q_L^m}\prod_{i=1}^m
   e^{-\|x_i-x_{i+1}\|^2/8\sigma^2}\dd x \TCbr
  \le\frac{\lambda^m}{m}\,L^d\beta^{m-1},
\end{align*}
with $x_{m+1}:=x_1$. The inequality bounds the factor that closes the cycle by
$1$ and integrates the remaining path one point at a time, each step
contributing $\int e^{-\|u\|^2/8\sigma^2}\dd u=\beta$. For $\lambda\beta\le\frac12$
the sum over $m\ge3$ is at most $\frac{\lambda^3\beta^2}{3}\sum_{j\ge0}2^{-j}$,
which is less than $\lambda^3\beta^2L^d$.

\emph{Lower bound.} Order the transpositions by decreasing $s_e$ and select
greedily a family $D$ of pairwise disjoint ones. Every subfamily of $D$ is a set
of disjoint cycles, so $Z\ge\prod_{e\in D}(1+w_e)$ and
$\log Z\ge T-\sum_{e\notin D}s_e$. A rejected transposition $e$ shares an
endpoint with a selected $f$ with $s_f\ge s_e$, so
$s_e\le\sum_{f\sim e}\min(s_e,s_f)$, the sum running over transpositions $f\ne e$
that share exactly one endpoint with $e$. Such ordered pairs $(e,f)$ are in
bijection with ordered triples $(i,j,l)$ of distinct parents, with
$e=\{i,j\}$ and $f=\{j,l\}$. Moreover
$\min(s_e,s_f)\le(s_es_f)^{1/2}\le(w_ew_f)^{1/4}$, and by Cauchy--Schwarz and
\eqref{eq:sqrtw},
$\Ex[(w_ew_f)^{1/4}\mid X]\le e^{-\|x_i-x_j\|^2/8\sigma^2}
e^{-\|x_j-x_l\|^2/8\sigma^2}$. The Mecke equation bounds the expected loss by
$\lambda^3L^d\beta^2$.

\emph{Conclusion.} Dividing $\Ex T-\lambda^3\beta^2L^d\le F(Q_L)\le
\Ex T+\lambda^3\beta^2L^d$ by $L^d$ and letting $L\to\infty$ gives
\eqref{eq:a2-gauss-thm}.
\end{IEEEproof}

The full-support obstruction of Remark~\ref{rem:full-support} is therefore not
an obstruction to the rate. It concerns $\Ssea=\log N!$, which is
superextensive, whereas $\Hcorr$ is not. The proof never gates the likelihood:
long or improbable matchings enter through $\Ex\sqrt{w_\gamma}$, which decays
like a Gaussian in the total cycle length.

\begin{corollary}[$\kappa$ does not determine the correspondence entropy rate]
\label{cor:kappa-insufficient}
Fix $d=1$, $\lambda$, and $L>0$. Let
\begin{equation}
\label{eq:two-supports}
\begin{gathered}
  S_1 = \Bigl[-\tfrac L2,\ \tfrac L2\Bigr], \TCsep
  S_2 = \Bigl[-c-\tfrac L4,\ -c+\tfrac L4\Bigr]
        \cup \Bigl[c-\tfrac L4,\ c+\tfrac L4\Bigr],
        \qquad c>\tfrac L2 ,
\end{gathered}
\end{equation}
and let $k_i=\1_{S_i}/L$, both uniform on their support with
$|S_1|=|S_2|=L$. Then $h(k_1)=h(k_2)=\log L$, so both kernels have the same
crowding number $\kappa$ and, by Proposition~\ref{prop:kappa}, exactly the same
$\Jpair/(\lambda V)$; both satisfy Assumption~\ref{as:finite-range}, so
Theorem~\ref{thm:a2} applies to both; and their second-order coefficients are
\begin{equation}
\label{eq:matched-ratio}
\begin{gathered}
  a_2(k_1) = \frac{L}{3}\log 2 ,
  \qquad
  a_2(k_2) = \frac{L}{4}\log 2 , \TCsep
  \frac{a_2(k_2)}{a_2(k_1)} = \frac34 \;\neq\; 1 .
\end{gathered}
\end{equation}
Hence $\kappa$ determines $\Jpair/(\lambda V)$ exactly but does not determine
$a(\lambda,k)$, and consequently determines neither $\Hcorr$ nor $\Icfg$.
\end{corollary}

\begin{IEEEproof}
Both kernels are constant on a symmetric compact support of measure $L$, so
Example~\ref{ex:a2-flat} applies and it suffices to compute
$\int g_i^2$ for the covariogram \eqref{eq:autocorr} of each support.

For $S_1$, $g_1(r)=(L-|r|)_+$ and
$\int g_1^2 = 2\int_0^{L}(L-r)^2\dd r = \tfrac23 L^3$, so by
\eqref{eq:a2-flat} $a_2(k_1) = \frac{\log2}{2L^2}\cdot\frac23L^3
=\frac L3\log2$.

For $S_2$, write $\1_{S_2}=\1_A+\1_B$ with $A,B$ intervals of length
$\ell:=L/2$ centred at $-c$ and $+c$. The covariogram is
$g_2 = g_{AA}+g_{BB}+g_{AB}+g_{BA}$, where $g_{AA}=g_{BB}=(\ell-|r|)_+$ is
supported in $|r|\le\ell$ and $g_{AB},g_{BA}=(\ell-|r\mp2c|)_+$ are supported in
$|r\mp2c|\le\ell$. The hypothesis $c>L/2=\ell$ gives $2c>2\ell$, so these three
lobes have pairwise disjoint supports and
\begin{align*}
  \int g_2^2
  &= \int\bigl[2(\ell-|r|)_+\bigr]^2\dd r
   + 2\int\bigl[(\ell-|r|)_+\bigr]^2\dd r \TCbr
  = \tfrac83\ell^3 + \tfrac43\ell^3
   = 4\ell^3 .
\end{align*}
With $\ell=L/2$ this is $L^3/2$, so
$a_2(k_2)=\frac{\log2}{2L^2}\cdot\frac{L^3}{2}=\frac L4\log 2$. Dividing gives
\eqref{eq:matched-ratio}.
\end{IEEEproof}

\begin{remark}[Why this pair]
\label{rem:why-split}
The proof is exact and elementary because both kernels are flat on their
support, which forces $p_{\mathrm{swap}}\in\{0,\frac12\}$ and reduces
\eqref{eq:a2} to the $L^2$ norm of an indicator covariogram. The
comparison is then purely geometric: splitting the support into two distant
pieces of the same total length leaves $h(k)$, hence $\kappa$ and hence
$\Jpair$, untouched while reducing the overlap $g$, and therefore the
opportunity for a two-parent conflict, by a factor $3/4$. Section~
\ref{sec:num-sparse}
verifies \eqref{eq:matched-ratio} numerically, but the corollary does not depend
on that.
\end{remark}

\begin{remark}[The Gaussian comparison]
\label{rem:gauss-not-corollary}
The same comparison between a Gaussian and a uniform kernel is now also a
theorem. At equal $h(k)$ the leading coefficients are
$c_1\sigma=\NUMcone\,\sigma$ for the Gaussian and
$\tfrac{\sqrt{2\pi e}}{3}(\log2)\,\sigma$ for the uniform kernel, a ratio of
$\NUMmatchedratio$. Theorem~\ref{thm:a2-gauss} gives the Gaussian
coefficient and Theorem~\ref{thm:a2} the uniform one. What remains a prediction
for the Gaussian is the error coefficient $b_2$
(Remark~\ref{rem:b2-gauss-scope}). The tent kernel of
Example~\ref{ex:a2-tent} gives a second compact-support instance of
Corollary~\ref{cor:kappa-insufficient}.
\end{remark}

\subsubsection{The Bayes error at low density}
\label{sec:b2}
The same component expansion that produced $a_2$ produces the identity error of
the \emph{optimal} estimator, and comparing the two explains a relation observed
in Section~\ref{sec:num-centerpiece} that we could not otherwise account for.
For a two-parent component the posterior is
$\mathrm{Bernoulli}(p_{\mathrm{swap}})$ on two matchings; the Bayes and MAP
rules both select the more likely one, they err with conditional probability
$\min(p_{\mathrm{swap}},1-p_{\mathrm{swap}})$, and when they err \emph{both}
points of the component are misassigned. Define, with the same factor
$\tfrac12$ for unordered pairs as in \eqref{eq:a2},
\begin{equation}
\label{eq:b2}
\begin{split}
  b_2(k) &:= \frac12\int_{\Reals^d}
  \Ex\bigl[\,2\min\bigl(p_{\mathrm{swap}},\,1-p_{\mathrm{swap}}\bigr)\bigr]
  \,\dd r \TCbr
  \;=\; \int_{\Reals^d}\Bigl[\Prb(w_1>w_0)+\tfrac12\,\Prb(w_1=w_0>0)\Bigr]
  \dd r ,
\end{split}
\end{equation}
with $w_0,w_1,p_{\mathrm{swap}}$ as in \eqref{eq:weights}--\eqref{eq:pswap}. The second form holds because, under the true law, the posterior
error probability $\min(p_{\mathrm{swap}},1-p_{\mathrm{swap}})$ averages to
$\Prb(w_1>w_0)$ on $\{w_0\ne w_1\}$ and equals $\tfrac12$ on a tie. The tie
term is not optional. For a kernel constant on its support the swapped weight
is either $0$ or equal to $w_0$, so $\Prb(w_1>w_0)=0$ and dropping the tie
term would give $b_2=0$; but an observer facing a tie sees the posterior
$(\tfrac12,\tfrac12)$ and loses both points with probability $\tfrac12$
whichever matching it picks. Only a simulator that knows the truth can break
ties in its favour. For $k$ uniform on $[-\alpha,\alpha]$, as in
Example~\ref{ex:a2-box},
\begin{equation}
\label{eq:b2-box}
  b_2^{\mathrm{unif}}
  = \frac12\int_{-2\alpha}^{2\alpha}
    \Bigl(\frac{2\alpha-|r|}{2\alpha}\Bigr)^{2}\dd r
  = \frac{2\alpha}{3} ,
\end{equation}
so $a_2^{\mathrm{unif}}/b_2^{\mathrm{unif}}=\log2$ by \eqref{eq:a2-box}. Whenever
$\Prb(w_1=w_0>0)=0$ for almost every $r$, \eqref{eq:b2} reduces to
$\int\Prb(w_1>w_0)\dd r$. Positivity of the density on its support does not
suffice for this: the uniform kernel just treated has a positive density on its
support and ties of positive probability. For the Gaussian the condition holds,
because for $r\ne0$ the log-ratio $\log(w_1/w_0)$ is a nondegenerate normal
variable (Corollary~\ref{cor:b2-gauss}).

\begin{theorem}[Low-density expansion of the optimal identity error]
\label{thm:b2}
Under Assumptions~\ref{as:channel} and \ref{as:finite-range} with
$\lambda<\lambda_c^{\mathrm{Gil}}(2r_0)$, let $R$ be the number of misassigned
parents under the Bayes rule for Hamming loss. Then, as $\lambda\downarrow0$,
\begin{equation}
\label{eq:b2-thm}
\begin{gathered}
  \frac{\Ex[R]}{V} \;=\; b_2(k)\,\lambda^2 \;+\; O(\lambda^3),
  \qquad\text{equivalently} \TCsep
  \frac{\Ex[R]}{\Ex[N]} \;=\; b_2(k)\,\lambda \;+\; O(\lambda^2),
\end{gathered}
\end{equation}
and the same holds for the MAP rule. In particular the optimal number of identity
errors \emph{per expected point} is, to leading order, independent of the volume.
\end{theorem}

\begin{IEEEproof}
Identical in structure to Theorem~\ref{thm:a2}, with
$\hb(p_{\mathrm{swap}})$ replaced by the conditional Bayes error count
$2\min(p_{\mathrm{swap}},1-p_{\mathrm{swap}})$ and $\Theta$ by
$R_{C}/|C\cap X|$. Components with one parent contribute no error; a two-parent
component has a $\mathrm{Bernoulli}(p_{\mathrm{swap}})$ posterior on two
matchings by \eqref{eq:gibbs-posterior}, so the Bayes rule errs with conditional
probability $\min(p_{\mathrm{swap}},1-p_{\mathrm{swap}})$ and then misassigns
both of its points. One application of the Mecke equation to the position of the
second parent turns the corresponding term into
$\lambda\,b_2(k)+O(\lambda^2)$ with $b_2$ as in \eqref{eq:b2}, whose prefactor
$\tfrac12$ is the unordered-pair factor. Components with $m\ge3$ parents contribute at
most $m$ errors, so the bound \eqref{eq:app-comp-prob} gives $O(\lambda^2)$ for
their total as in the proof of Theorem~\ref{thm:a2}. Multiplying by the outer $\lambda$ of
\eqref{eq:rate} gives \eqref{eq:b2-thm}; dividing by $\Ex[N]/V=\lambda$ gives the
per-point form. Volume-independence is immediate because no term in
\eqref{eq:b2-thm} depends on $V$.
\end{IEEEproof}

\begin{remark}[Errors per expected point versus \texorpdfstring{$\Ex[d_H]$}{E[dH]}]
\label{rem:per-point}
The quantity in \eqref{eq:b2-thm} is $\Ex[R]/\Ex[N]$, whereas the normalized
Hamming distortion of Section~\ref{sec:recovery} is $\Ex[d_H]$ with $d_H=R/N$
on $\{N\ge1\}$ and $d_H=0$ on $\{N=0\}$. The two differ at finite volume, but by
at most $(\lambda V)^{-1/2}$. Put $\mu=\lambda V$. Since $R=d_HN$ and
$0\le d_H\le1$,
\begin{equation}
\label{eq:per-point}
  \Bigl|\Ex[d_H]-\frac{\Ex[R]}{\mu}\Bigr|
  =\Bigl|\Ex\Bigl[d_H\Bigl(1-\frac N\mu\Bigr)\Bigr]\Bigr|
  \le\frac{\sqrt{\Var N}}{\mu}=\frac{1}{\sqrt{\lambda V}} .
\end{equation}
Hence \eqref{eq:b2-thm} also gives
$\lim_{V\to\infty}\Ex[d_H]=b_2(k)\lambda+O(\lambda^2)$, with no concentration
or uniform-integrability argument needed. The comparisons with measured Hamming
distortion in Section~\ref{sec:num-centerpiece} are at fixed cardinality, where
the two normalizations coincide by definition.
\end{remark}

\begin{corollary}[Closed form of the coefficient for the Gaussian]
\label{cor:b2-gauss}
For $Z\sim\mathcal N(0,\sigma^2I_d)$,
$\Prb(w_1>w_0)=\Phi\bigl(-\|r\|/(\sigma\sqrt2)\bigr)$ and therefore
$b_2 = c'_d\,\sigma^d$ with
\begin{equation}
\label{eq:cprime}
\begin{gathered}
  c'_d \;=\; \frac{2^{d}\,\pi^{(d-1)/2}\,\Gamma\bigl(\tfrac{d+1}2\bigr)}
                   {d\,\Gamma\bigl(\tfrac d2\bigr)} , \TCsep
  c'_1 = \frac{2}{\sqrt\pi},
  \qquad c'_2 = \pi,
  \qquad c'_3 = \frac{16\sqrt\pi}{3}.
\end{gathered}
\end{equation}
Written in the crowding parameter $\eta=\lambda\sigma^d$ this reads
$b_2\lambda = c'_d\,\eta$, so the leading coefficient depends on $(\lambda,\sigma)$
only through $\eta$.
\end{corollary}

\begin{IEEEproof}
By \eqref{eq:weights},
$\log(w_1/w_0)=-[\|r\|^2+r\cdot(z_2-z_1)]/\sigma^2$, which for $r\ne0$ is a
nondegenerate normal variable, so $\Prb(w_0=w_1)=0$ for almost every $r$ and
\eqref{eq:b2} reduces to $\int\Prb(w_1>w_0)\dd r$. With $s=\|r\|/\sigma$ and
$G\sim\mathcal N(0,1)$ the event $w_1>w_0$ is $\{s^2+\sqrt2\,sG<0\}$, of
probability $\Phi(-s/\sqrt2)$. Hence
$b_2 = \omega_{d-1}\sigma^d\int_0^\infty s^{d-1}\Phi(-s/\sqrt2)\dd s$, and
substituting $u=s/\sqrt2$ and
$\int_0^\infty u^{d-1}\Phi(-u)\dd u = \tfrac1d\Ex[(G^+)^d]
= \tfrac{2^{d/2-1}}{d\sqrt\pi}\Gamma(\tfrac{d+1}2)$ with
$\omega_{d-1}=2\pi^{d/2}/\Gamma(d/2)$ gives \eqref{eq:cprime}.
\end{IEEEproof}

\begin{remark}[The Gaussian is outside the scope of Theorem~\ref{thm:b2}]
\label{rem:b2-gauss-scope}
Corollary~\ref{cor:b2-gauss} evaluates the \emph{integral} \eqref{eq:b2}, which
converges for the Gaussian. It does not assert
$\Ex[R]/\Ex[N]=b_2\lambda+O(\lambda^2)$ for the Gaussian. Theorem~\ref{thm:b2}
needs compact support so that the Bayes rule acts componentwise. The cycle
argument of Theorem~\ref{thm:a2-gauss} controls $\log Z$, which is an entropy,
but not the Hamming error of the Bayes rule, which depends on posterior
marginals. For the Gaussian, \eqref{eq:cprime} is a prediction, and
Section~\ref{sec:num-tracking} finds it accurate. A positive error floor at
\emph{every} fixed density holds for compact-support kernels by
Theorem~\ref{thm:local-floor} and for the Gaussian by
Corollary~\ref{cor:gauss-floor}.
\end{remark}

\begin{example}[Why $\Hcorr/\log n!$ is the wrong normalization]
\label{ex:wrong-normalization-note}
Suppose the feasibility graph consists of $n/2$ disjoint two-parent components,
each an exact coin flip. Then $\Hcorr=\tfrac n2\log2=\Theta(n)$ and the Bayes
rule misassigns both points of a component with probability $\tfrac12$, so half
of all identities are lost. Yet
$\Hcorr/\log n! = (\log2)/(2\log n)\cdot(1+o(1))\to0$, because
$\log n!=n\log n-n+o(n)$ counts \emph{global} permutation ambiguity while local
conflicts make $\Hcorr$ only $\Theta(n)$: almost all of the $n!$ permutations are
not geometric competitors. The per-point normalization
$\Hcorr/\Ex[N]$, which by Theorem~\ref{thm:rate} converges to
$a(\lambda,k)/\lambda$, is the one that reflects the error.
\end{example}

\begin{remark}[Why the entropy tracks the error]
\label{rem:a2b2}
Theorems~\ref{thm:a2} and \ref{thm:b2} give the two quantities compared in
Section~\ref{sec:num-centerpiece} the same $\lambda^2$ order, so within the scope
of those theorems their ratio has a limit,
\begin{equation}
\label{eq:a2b2}
  \lim_{\lambda\downarrow0}\ \frac{\Hcorr/\Ex[N]}{\Ex[R]/\Ex[N]}
  \;=\; \frac{a_2(k)}{b_2(k)} .
\end{equation}
For a kernel constant on its support the ratio is exact and universal: by
Example~\ref{ex:a2-flat} both integrands are supported on the event that the
swap is feasible, contributing $\log 2$ to $a_2$ and $1$ to $b_2$ there, so
\begin{equation}
\label{eq:a2b2-flat}
  \frac{a_2(k)}{b_2(k)} \;=\; \log 2
  \qquad\text{whenever } k=\1_S/|S| .
\end{equation}
This is the rigorous content of the proportionality: the specific correspondence
entropy and the optimal error count are of the same order at low density, with a
constant of order one that is computable from the kernel and is \emph{not} $1$.
For the Gaussian the same two integrals give $c_d/c'_d = \NUMratioone$,
$\NUMratiotwo$, $\NUMratiothree$ for $d=1,2,3$, which is the value the
measurements of Section~\ref{sec:num-centerpiece} approach; consistently with
Remarks~\ref{rem:gauss-not-corollary} and \ref{rem:b2-gauss-scope}, that is a
prediction rather than a consequence of Theorems~\ref{thm:a2} and
\ref{thm:b2}, neither of which covers a full-support kernel. Finally, the
proportionality is a statement about $\Hcorr/\Ex[N]$ and not about
$\Hcorr/\log n!$; Example~\ref{ex:wrong-normalization-note} explains why the
latter normalization would be misleading.
\end{remark}

\subsubsection{Cycles and higher orders}
Two matchings differ by a permutation, which decomposes into disjoint cycles;
$m$-cycles are the natural higher-order correspondence excitations. Iterating the
component expansion of Theorem~\ref{thm:a2} suggests a virial-type series
\begin{equation}
\label{eq:virial}
  a(\lambda,k) \;\sim\; a_2\lambda^2 + a_3\lambda^3 + a_4\lambda^4+\cdots,
\end{equation}
with $a_m$ collecting connected $m$-parent correspondence ambiguity. We do
\emph{not} assert \eqref{eq:virial} as a convergent expansion: the component
formula \eqref{eq:mecke} makes each coefficient well defined, but summability
requires control of the component-size generating function up to the
percolation threshold. Theorem~\ref{thm:a2} is the rigorous $m=2$ statement,
and Section~\ref{sec:numerics} reports the measured cycle spectrum.

\section{Geometry as an Identity Channel}
\label{sec:recovery}

So far the correspondence entropy has been a bookkeeping quantity: the term that
reconciles a signed functional with a genuine mutual information. This section
gives it a concrete meaning. We show that the geometry of the two point
patterns is literally a channel that conveys identity, that the hole information
of Section~\ref{sec:vacuum} is its mutual information, and that the correspondence
entropy controls how well any algorithm whatsoever can recover the
correspondence.

\subsection{The scrambling model}
\begin{definition}[Identity channel]
\label{def:idchannel}
Fix $n$ and condition on $|X|=|Y|=n$. Let $x_1,\dots,x_n$ be the parents in
their natural enumeration, let $y'_i = x_i+Z_i$ be the children, and let
$\Pi$ be uniform on $\Sym_n$ and independent of everything else. The
\emph{observation} is the pair of ordered lists
\begin{equation}
\label{eq:obs}
  \mathcal O \;:=\; \bigl(x_1,\dots,x_n;\; y_1,\dots,y_n\bigr),
  \qquad y_j := y'_{\Pi^{-1}(j)} ,
\end{equation}
i.e.\ the children are presented in an order scrambled by $\Pi$. The receiver
sees $\mathcal O$ and must infer $\Pi$. Define the \emph{identity information}
\begin{equation}
\label{eq:iid}
  I_{\mathrm{id}} \;:=\; I(\Pi;\mathcal O)
  \;=\; \log n! - H(\Pi\mid\mathcal O).
\end{equation}
\end{definition}

The second equality in \eqref{eq:iid} is just $I=H(\Pi)-H(\Pi\mid\mathcal O)$
with $H(\Pi)=\log n!$. The point is what $H(\Pi\mid\mathcal O)$ is.

\begin{proposition}[Identity information is permutation asymmetry]
\label{prop:three-readings}
In the setting of Definition~\ref{def:idchannel}, for \emph{any} displacement
density $k$,
\begin{equation}
\label{eq:iid-asym}
  I_{\mathrm{id}}
  \;=\; \log n! - \Ex\bigl[H(q)\bigr]
  \;=\; \Ex\Bigl[A_{\Sym_n}\bigl(q(\cdot\mid X,Y)\bigr)\Bigr] ,
\end{equation}
where $q$ is the posterior of Theorem~\ref{thm:posterior}. If in addition $k$
has full support then $\Ssea=\log n!$ and
\begin{equation}
\label{eq:iid-three}
  I_{\mathrm{id}} \;=\; \Ex\bigl[\Chole\bigr]
  \;=\; \Ex\bigl[A_{\Sym_n}(q)\bigr] .
\end{equation}
One quantity then admits three readings: a relative entropy from the
permutation-symmetric reference state; the reduction in uncertainty about the
hidden correspondence; and the number of nats of identity information that
spatial geometry conveys.
\end{proposition}

\begin{IEEEproof}
Conditionally on $\mathcal O$, the posterior law of $\Pi$ is exactly
$q(\cdot\mid X,Y)$ of \eqref{eq:gibbs-posterior}: the prior on $\Pi$ is uniform,
hence proportional to counting measure, so the posterior is proportional to the
likelihood $\prod_i k(y_{\sigma(i)}-x_i)$. Therefore
$H(\Pi\mid\mathcal O)=\Ex[H(q)]$, which with \eqref{eq:iid} gives the first
equality in \eqref{eq:iid-asym}. The second holds because the left action of
$\Sym_n$ on itself is transitive, so $A_{\Sym_n}(q)=\log n!-H(q)$ for every $q$
by Corollary~\ref{cor:transitive}; no support assumption is needed.
Under full support $\Match=\Sym_n$, so $\Ssea=\log n!$ and
$\Chole=\log n!-H(q)$ by Theorem~\ref{thm:hole}, giving \eqref{eq:iid-three}.
\end{IEEEproof}

\begin{remark}[Which reference state the channel sees]
It is $A_{\Sym_n}$, not $\Chole$, that the identity channel measures: the
receiver's prior is uniform on all of $\Sym_n$, because it does not know the
geometry before seeing it. For a compact-support kernel the two differ by
$\log n!-\Ex[\Ssea]\ge0$, which by Theorem~\ref{thm:hole} is the identity
information carried by \emph{feasibility alone}, by the mere fact that most
pairings are geometrically impossible, as opposed to by the relative
likelihood of the feasible ones. Both are real, and
Section~\ref{sec:vacuum} keeps them apart.
\end{remark}

\subsection{Exact recovery is the wrong criterion}
\begin{proposition}[Fano bound for exact matching]
\label{prop:fano}
Let $\widehat\Pi$ be any estimator measurable with respect to $\mathcal O$ and
let $P_e := \Prb(\widehat\Pi \ne \Pi)$. Then
\begin{equation}
\label{eq:fano}
  P_e \;\ge\; \frac{H(\Pi\mid\mathcal O) - \log 2}{\log n!}
  \;=\; 1 - \frac{I_{\mathrm{id}} + \log 2}{\log n!} .
\end{equation}
In particular, exact recovery with vanishing error probability requires
$I_{\mathrm{id}} = \log n! - o(\log n!)$: almost all of the alignment entropy
must be delivered by the geometry.
\end{proposition}

\begin{IEEEproof}
Fano's inequality \cite[Thm.~2.10.1]{cover2006elements} for the discrete
variable $\Pi$ on $\Sym_n$ gives
$H(\Pi\mid\mathcal O)\le \hb(P_e) + P_e\log(n!-1) \le \log2 + P_e \log n!$.
Rearranging and substituting \eqref{eq:iid} gives \eqref{eq:fano}.
\end{IEEEproof}

Exact recovery is a harsh criterion: a single transposition among $n$ points
counts as total failure, so \eqref{eq:fano} becomes uninformative as soon as
$H(\Pi\mid\mathcal O)$ is a constant number of nats. The scalable formulation
uses normalized Hamming distortion
\begin{equation}
\label{eq:hamming}
  d_H\bigl(\Pi,\widehat\Pi\bigr)
  \;:=\; \frac1n\,\bigl|\{\,i : \widehat\Pi(i)\ne\Pi(i)\,\}\bigr| ,
\end{equation}
which is the fraction of points whose identity is misassigned.

\begin{theorem}[Distortion converse, fixed cardinality]
\label{thm:distortion}
Write $\varphi_n(D) := n\bigl[\hb(D) + D\log(n-1)\bigr]$. Let $\widehat\Pi$ be
any estimator measurable with respect to $\mathcal O$. Then
\begin{equation}
\label{eq:distortion}
  H\bigl(\Pi\mid\mathcal O\bigr)
  \;\le\; \varphi_n\bigl(\Ex[d_H(\Pi,\widehat\Pi)]\bigr) ,
\end{equation}
equivalently $I_{\mathrm{id}}\ge\log n!-\varphi_n(\Ex[d_H])$. Moreover
$\varphi_n$ is strictly increasing on $[0,1-\tfrac1n]$ with
$\varphi_n(1-\tfrac1n)=n\log n\ge\log n!$, so
\begin{equation}
\label{eq:Dstar}
  D^\ast \;:=\; \varphi_n^{-1}\bigl(H(\Pi\mid\mathcal O)\bigr)
  \;\in\; \bigl[0,\,1-\tfrac1n\bigr]
\end{equation}
is well defined, and every estimator satisfies $\Ex[d_H]\ge D^\ast$.
\end{theorem}

\begin{IEEEproof}
Put $p_i := \Prb(\widehat\Pi(i)\ne\Pi(i))$ and $\bar p := \frac1n\sum_i p_i
= \Ex[d_H]$. By subadditivity of entropy and because conditioning on more can
only reduce entropy,
\begin{equation*}
  H(\Pi\mid\mathcal O) \;\le\; \sum_{i=1}^n H\bigl(\Pi(i)\mid\mathcal O\bigr)
  \;\le\; \sum_{i=1}^n H\bigl(\Pi(i)\mid\widehat\Pi(i)\bigr),
\end{equation*}
the second step using that $\widehat\Pi(i)$ is a function of $\mathcal O$.
Each $\Pi(i)$ takes $n$ values, so Fano's inequality gives
$H(\Pi(i)\mid\widehat\Pi(i))\le \hb(p_i)+p_i\log(n-1)$. Summing and using
concavity of $\hb$ gives $\sum_i\hb(p_i)\le n\hb(\bar p)$, whence
$H(\Pi\mid\mathcal O)\le\varphi_n(\bar p)$, which is \eqref{eq:distortion}.

For the range, $\varphi_n'(D)=n\log\bigl((1-D)(n-1)/D\bigr)$, which is positive
exactly for $D<1-\frac1n$ and vanishes at $D=1-\frac1n$; so $\varphi_n$ is
strictly increasing on $[0,1-\frac1n]$ and attains its maximum there. At that
point Fano is tight for a uniform variable on $n$ symbols,
$\hb(\tfrac1n)+(1-\tfrac1n)\log(n-1)=\log n$, so
$\varphi_n(1-\frac1n)=n\log n\ge\log n!\ge H(\Pi\mid\mathcal O)$ and
\eqref{eq:Dstar} is well posed. If $\Ex[d_H]\ge1-\frac1n$ then $\Ex[d_H]\ge D^\ast$ holds trivially, since
$D^\ast\le1-\frac1n$; and if $\Ex[d_H]<1-\frac1n$ then, $\varphi_n$ being
strictly increasing on that range, \eqref{eq:distortion} and the definition
\eqref{eq:Dstar} give $\varphi_n(\Ex[d_H])\ge\varphi_n(D^\ast)$ and hence
$\Ex[d_H]\ge D^\ast$.
\end{IEEEproof}

\begin{remark}[The range matters]
Restricting $D$ to $[0,\frac12]$, as one might expect from the usual form of
Fano's inequality, is not enough: near complete mixing
$H(\Pi\mid\mathcal O)=\log n!$ exceeds $\varphi_n(\frac12)$ once $n\gtrsim 30$,
and $D^\ast$ would fail to exist. The correct end point is $1-\frac1n$, the
distortion of a blind guess.
\end{remark}

\subsection{From the entropy rate to a distortion floor}
Theorem~\ref{thm:distortion} is a fixed-$n$ statement, whereas
Theorem~\ref{thm:rate} concerns the grand-canonical ensemble in which $N$ is
Poisson. Passing between them is not automatic, so we prove the converse
directly in the grand-canonical ensemble rather than assuming an equivalence of
ensembles. Let $R$ denote the number of misassigned parents, so that
$d_H = R/N$, and write $\bar R := \Ex[R]$ for the expected number of identity
errors and $\bar r := \bar R/(\lambda V)$ for the error rate per expected point.

\begin{theorem}[Grand-canonical distortion floor]
\label{cor:distortion-rate}
Consider the displacement channel on $W_L$ with $N\sim\mathrm{Poisson}(\lambda
V)$, the alignment $\Pi$ uniform on $\Sym_N$ given $N$, and any estimator
$\widehat\Pi$ measurable with respect to the observation. Then
\begin{equation}
\label{eq:gc-converse}
  \frac{\Hcorr}{\lambda V}
  \;\le\; \hb(\bar r) \;+\; \bar r\,\log\bigl(2\lambda V\bigr)
  \;+\; \varepsilon_V ,
\end{equation}
where $\Hcorr=H(M\mid X,Y)$ and $\varepsilon_V\to0$ exponentially fast in
$\lambda V$. Consequently, for every kernel and every $\lambda>0$ covered by
Theorem~\ref{thm:rate-all}, so that $\Hcorr/V\to a(\lambda,k)$,
\begin{equation}
\label{eq:distortion-rate}
  \liminf_{V\to\infty}\ \bar r \,\log(\lambda V) \;\ge\;
  \frac{a(\lambda,k)}{\lambda} .
\end{equation}
\end{theorem}

\begin{IEEEproof}
On $\{N=0\}$ there is nothing to match and on $\{N=1\}$ the correspondence is
determined, so $H(\Pi\mid\mathcal O,N)=0$ and $R=0$ there; we adopt the
convention $N D_N\log(N-1):=0$ for $N\in\{0,1\}$, consistent with those events
contributing nothing to either side. For $n\ge2$ let
$D_n := \Ex[d_H\mid N=n]$, so $\Ex[R\mid N]=N D_N$. Applying
\eqref{eq:distortion} conditionally and averaging,
\begin{equation}
\label{eq:gc-step}
  \Hcorr \;=\; H(\Pi\mid\mathcal O)
  \;\le\; \Ex\bigl[N\,\hb(D_N)\bigr]
       + \Ex\bigl[N D_N \log(N-1)\bigr] .
\end{equation}
For the first term, $(n,r)\mapsto n\,\hb(r/n)$ is the perspective function of
the concave $\hb$, hence jointly concave, so Jensen applied to the pair
$(N,\Ex[R\mid N])$ gives
$\Ex[N\hb(D_N)]\le \lambda V\,\hb\bigl(\bar R/(\lambda V)\bigr)
= \lambda V\,\hb(\bar r)$.
For the second, $\Ex[N D_N\log(N-1)] = \Ex[R\log(N-1)]$; split on
$\{N\le 2\lambda V\}$ and its complement. On the first event
$\log(N-1)\le\log(2\lambda V)$, contributing at most
$\bar R\log(2\lambda V)$. On the second, $R\le N$ and a Chernoff bound for the
Poisson law gives
$\Ex[N\log N;\,N>2\lambda V]\le C\lambda V\log(\lambda V)e^{-c\lambda V}$.
Dividing \eqref{eq:gc-step} by $\lambda V$ yields \eqref{eq:gc-converse} with
$\varepsilon_V = C\log(\lambda V)e^{-c\lambda V}$.

For \eqref{eq:distortion-rate}, write $m:=\lambda V$ and
$\alpha := \Hcorr/m$, so $\alpha\to a(\lambda,k)/\lambda$ by
Theorem~\ref{thm:rate-all}. Let $\ell:=\liminf_{V\to\infty}\bar r\log m$. If
$\ell=\infty$ there is nothing to prove. Otherwise choose a subsequence along
which $\bar r\log m\to\ell$. Along it $\bar r\to0$, hence $\hb(\bar r)\to0$ and
$\bar r\log(2m)=\bar r\log m+\bar r\log2\to\ell$. Substituting in
\eqref{eq:gc-converse} gives $\alpha\le\hb(\bar r)+\bar r\log(2m)+\varepsilon_V
\to\ell$, so $a(\lambda,k)/\lambda\le\ell$, which is
\eqref{eq:distortion-rate}.
\end{IEEEproof}

Theorem~\ref{cor:distortion-rate} is the payoff of the asymptotic analysis of
Section~\ref{sec:rate}, and it is stated in the same ensemble as
Theorem~\ref{thm:rate} precisely so that no equivalence-of-ensembles step is
needed. A positive correspondence entropy rate is not merely a correction term in
an identity: it is a hard floor, of order $a/(\lambda\log \lambda V)$, on the
fraction of points whose identity \emph{no} algorithm can recover. Combined with
Theorem~\ref{thm:a2} the floor is explicit at low density,
$a\approx a_2(k)\lambda^2$, and by
Corollary~\ref{cor:kappa-insufficient} it is not determined by the crowding
number $\kappa$ alone; the shape of the displacement law matters, as
Section~\ref{sec:num-sparse} confirms.

The floor \eqref{eq:distortion-rate} decays like $1/\log V$. The decay is an
artefact of allowing each parent $N-1$ wrong answers in Fano's inequality. Under
finite range a parent has only $D_x$ candidates, and $D_x$ is observed.

\begin{theorem}[Volume-free distortion floor]
\label{thm:local-floor}
Under Assumptions~\ref{as:channel} and \ref{as:finite-range}, for every
$\lambda>0$, every $V$ and every estimator,
\begin{equation}
\label{eq:local-floor}
\begin{gathered}
  \frac{\Hcorr}{\lambda V}\;\le\;\hb(\bar r)+\sqrt{\bar r\,\delta_\lambda},
  \TCsep
  \delta_\lambda:=\Ex\bigl[\log^2\bigl(1+\mathrm{Poisson}(\lambda s)\bigr)\bigr].
\end{gathered}
\end{equation}
Consequently, with $\varphi(u):=\hb(u)+\sqrt{u\,\delta_\lambda}$ increasing on
$[0,\frac12]$,
\begin{equation}
\label{eq:local-floor-lim}
  \liminf_{V\to\infty}\ \bar r\;\ge\;\varphi^{-1}\bigl(\min\{a(\lambda,k)/\lambda,\varphi(\tfrac12)\}\bigr)\;>\;0 .
\end{equation}
So every estimator misassigns a positive fraction of the points at every
density.
\end{theorem}

\begin{IEEEproof}
Let $\mathcal O$ be the observation, $p_i:=\Prb(\widehat\Pi(i)\ne M(i)\mid\mathcal O)$
and $D_i$ the number of children in $x_i+S_0$. The true child of $x_i$ is one of
these $D_i$, and $D_i$ is a function of $\mathcal O$, so Fano's inequality
conditionally on $\mathcal O$ gives $H(M(i)\mid\mathcal O)\le\hb(p_i)+p_i\log D_i$.
This holds also when $\widehat\Pi(i)$ lies outside the candidate set, since then
$p_i=1$. Subadditivity gives
$\Hcorr\le\Ex\sum_i[\hb(p_i)+p_i\log D_i]$. For the first sum, concavity gives
$\sum_i\hb(p_i)\le N\hb(\sum_ip_i/N)$, and joint concavity of the perspective
of $\hb$, as in the proof of Theorem~\ref{cor:distortion-rate}, bounds its
expectation by $\lambda V\hb(\bar r)$. For the second sum, $p_i\le1$ and
Cauchy--Schwarz give
$\Ex\sum_ip_i\log D_i\le(\Ex\sum_ip_i)^{1/2}(\Ex\sum_i\log^2D_i)^{1/2}$. Here
$\Ex\sum_ip_i=\Ex R=\lambda V\bar r$, and
$\Ex\sum_i\log^2D_i=\lambda V\delta_\lambda$ by the Mecke equation and
\eqref{eq:Dx}. Dividing by $\lambda V$ gives \eqref{eq:local-floor}.
Theorem~\ref{thm:rate-all} gives $\Hcorr/(\lambda V)\to a/\lambda>0$, and
$\varphi$ is continuous and increasing with $\varphi(0)=0$, which gives
\eqref{eq:local-floor-lim}.
\end{IEEEproof}

\begin{corollary}[Positive error floor for the Gaussian]
\label{cor:gauss-floor}
For the wrapped Gaussian displacement law $\mathcal N(0,\sigma^2I_d)$, every
$\lambda>0$ and every $\ell>0$, every estimator satisfies
\begin{equation}
\label{eq:gauss-floor}
  \liminf_{V\to\infty}\frac{\Ex[R]}{\lambda V}\;\ge\;
  \lambda\ell^d e^{-\lambda\ell^d}\,
  \Phi\Bigl(-\frac{\sqrt d\,\ell}{\sqrt2\,\sigma}\Bigr)\;>\;0 ,
\end{equation}
where $\Phi$ is the standard normal distribution function.
\end{corollary}

\begin{IEEEproof}
Consider the $\lfloor L/\ell\rfloor^d$ disjoint cubes of side $\ell$ that fit in
$W_L$. Give the observer, in addition to $(X,Y)$, the unwrapped position of every
child, the cube containing each child's parent, and the true matching of every
parent not in a cube with exactly two parents. Additional information cannot
increase the minimum expected number of misassigned parents. In the aided problem
the cubes are independent, and in a cube with exactly two parents at distance $r$
the observer knows which two unwrapped children are theirs. The optimal decision
between the two matchings errs with probability $\Phi(-r/(\sqrt2\sigma))$, by the
computation in the proof of Corollary~\ref{cor:b2-gauss}, and then misassigns
both points. Since $r\le\sqrt d\,\ell$ inside a cube, each such cube contributes
at least $2\Phi(-\sqrt d\,\ell/(\sqrt2\sigma))$ expected errors. The expected number
of cubes with exactly two parents is
$\lfloor L/\ell\rfloor^d e^{-\lambda\ell^d}(\lambda\ell^d)^2/2$. Dividing by
$\lambda V=\lambda L^d$ and letting $L\to\infty$ gives \eqref{eq:gauss-floor}.
\end{IEEEproof}

Theorem~\ref{thm:local-floor} answers a different question from
Theorem~\ref{thm:b2}. It says that the error rate cannot vanish at any fixed
density, however large the volume. Theorem~\ref{thm:b2} gives the exact error
constant at low density. The constant implied by \eqref{eq:local-floor-lim} is
not sharp.

\begin{proposition}[Equivalence of ensembles]
\label{prop:ensembles}
Let $h_{n,V}:=H(\Pi\mid\mathcal O,N=n)$ be the fixed-cardinality correspondence
entropy on $\Torus_V^d$. For every kernel and $\lambda$ covered by
Theorem~\ref{thm:rate-all}, and every sequence with $n_V/V\to\lambda$,
\begin{equation}
\label{eq:ensembles}
  \frac{h_{n_V,V}}{n_V}\;\longrightarrow\;\frac{a(\lambda,k)}{\lambda}.
\end{equation}
\end{proposition}

\begin{IEEEproof}
\emph{Adding parents.} Add $r$ parents to an $n$-parent configuration and tell
the observer which $r$ parents were added. Their identity is independent of
everything else, so this costs nothing. Then disclose the set of their $r$
children, which costs at most $\log\binom{n+r}{r}$. The problem then splits into
independent $n$- and $r$-parent problems. Hence
\begin{equation}
\label{eq:hn-batch}
  h_{n,V}+h_{r,V}\;\le\;h_{n+r,V}\;\le\;h_{n,V}+h_{r,V}+\log\tbinom{n+r}{r}.
\end{equation}
With $r=1$ this gives $0\le h_{n+1,V}-h_{n,V}\le\log(n+1)$.

\emph{Poisson average.} $N$ is observed, so the Poisson correspondence entropy is
$\Ex h_{N,V}$. With $m:=\lfloor\lambda V\rfloor$,
$|h_{N,V}-h_{m,V}|\le|N-m|\log(N+m+1)$, and Cauchy--Schwarz gives
$|\Ex h_{N,V}-h_{m,V}|=O(\sqrt{\lambda V}\log(\lambda V))=o(V)$. Hence
$h_{m,V}/V\to a$.

\emph{General sequences.} The unit-cell coding in the proof of
Theorem~\ref{thm:rate-all}, applied on the torus with cells of side
$L/\lceil L\rceil$, gives $h_{r,V}\le C\,r\,(1+\log(1+r/V))$ with $C$
depending only on $k$ and $d$. For $r:=|n_V-m|=o(V)$, \eqref{eq:hn-batch} then
gives $|h_{n_V,V}-h_{m,V}|\le Cr(1+\log(1+r/V))+r\log(e(n_V+m)/r)=o(V)$.
\end{IEEEproof}

Proposition~\ref{prop:ensembles} lets Theorem~\ref{thm:distortion} be applied
directly at fixed $n$ with $H(\Pi\mid\mathcal O)=n\,a(\lambda,k)/\lambda+o(n)$.
It also justifies comparing the fixed-$n$ simulations of
Section~\ref{sec:numerics} with the Poisson rate.

\subsection{What a hypothesis list must cost}
\label{sec:listsize}
Multiple-hypothesis trackers do not commit to one correspondence; they carry a
list. The correspondence entropy rate turns out to be exactly the exponential
rate at which that list must grow, which is a more direct reading
than either converse above.

\begin{definition}[$\epsilon$-list size]
\label{def:listsize}
For $\epsilon\in(0,1)$ let
\begin{equation}
\label{eq:listsize}
  L_\epsilon(X,Y) \;:=\; \min\Bigl\{\,|\mathcal L| \;:\;
  \Prb\bigl(M\in\mathcal L \,\big|\, X,Y\bigr) \ge 1-\epsilon \,\Bigr\},
\end{equation}
the shortest list of correspondences that captures all but $\epsilon$ of the
posterior mass.
\end{definition}

The rate theorem identifies the mean of the information density
$-\log q(M\mid X,Y)$; the list size depends on its typical value. The next lemma
shows that the two coincide.

\begin{lemma}[Concentration of the correspondence information density]
\label{lem:smb}
Under Assumptions~\ref{as:channel} and \ref{as:finite-range} with
$\lambda<\lambda_c^{\mathrm{Gil}}(2r_0)$,
\begin{equation}
\label{eq:smb}
  -\frac1V\log q\bigl(M \mid X,Y\bigr)
  \;\xrightarrow[\;V\to\infty\;]{\ \Prb\ }\; a(\lambda,k) .
\end{equation}
More precisely, with $F:=H(q(\cdot\mid X,Y))$ and
$S:=-\log q(M\mid X,Y)$, there is $K<\infty$ depending only on
$\lambda,d,S_0$ such that, for all $L>3r_0$,
\begin{equation}
\label{eq:smb-var}
  \Var(F)\le K\lambda V,\qquad
  \Ex\bigl[\Var(S\mid X,Y)\bigr]\le K\lambda V .
\end{equation}
\end{lemma}

\begin{IEEEproof}
Write $m_C:=|C\cap X|$ for the number of parents of a component and
$\ell_C:=\log|\Match(C\cap X,C\cap Y)|\le\log(m_C!)$. Let $\widetilde C_L(0)$ be
the component of the origin in the association graph of the Palm
configuration on $W_L$, and set
$K_p:=\sup_{L>3r_0}\Ex^0\bigl[(\log(|\widetilde C_L(0)|!)+1)^p\bigr]$, which is
finite for every $p$ by Lemma~\ref{lem:comp-tail}(iii).

\emph{Variance of $F$.} $F$ is a function of the paired process $\Psi$, a
Poisson process on $W_L\times\Reals^d$ with intensity
$\lambda\,\dd x\,k(z)\dd z$, and $F\le\log N!$ is square integrable. The
Poincar\'e inequality for Poisson functionals
\cite[Thm.~18.7]{last2018lectures} gives
$\Var(F)\le\lambda\int_{W_L}\!\int\Ex\bigl[(D_{(x,z)}F)^2\bigr]k(z)\dd z\,\dd x$,
where $D_{(x,z)}F$ is the change in $F$ when the pair $(x,x+z)$ is added. By
Lemma~\ref{lem:factorize} the addition affects only the components that the new
pair joins; if they are $C_1,\dots,C_j$ and the merged component is $C'$, then
$D_{(x,z)}F=H(q_{C'})-\sum_i H(q_{C_i})$. Both terms lie in
$[0,\log(m_{C'}!)]$, the second because
$\sum_i\log(m_{C_i}!)\le\log(m_{C'}!)$, so
$|D_{(x,z)}F|\le\log(m_{C'}!)$. By the Mecke equation the augmented
configuration is the Palm configuration of Theorem~\ref{thm:mecke}, $C'$ is
$C(0)$, and its parents lie in $\widetilde C_L(0)$ by
Definition~\ref{def:percolation}. Hence $\Var(F)\le K_2\lambda V$.

\emph{Conditional variance of $S$.} Given $(X,Y)$ the matching $M$ has law
$q=\bigotimes_C q_C$ by Lemma~\ref{lem:factorize}, so its restrictions $M_C$ are
conditionally independent, $S=\sum_C S_C$ with $S_C:=-\log q_C(M_C)$, and
$\Ex[S\mid X,Y]=F$. For each component and $t\ge0$, the matchings with
$q_C(\sigma)<e^{-t}/|\Match_C|$ carry total mass less than $e^{-t}$, so
$\Prb(S_C>\ell_C+t\mid X,Y)\le e^{-t}$ and
$\Ex[S_C^2\mid X,Y]\le(\ell_C+1)^2+1$. Therefore
$\Var(S\mid X,Y)=\sum_C\Var(S_C\mid X,Y)\le\sum_C[(\ell_C+1)^2+1]$. Every
component contains at least one parent by Lemma~\ref{lem:balanced}, so the sum
is at most $\sum_{x\in X}[(\log(m_{C(x)}!)+1)^2+1]$, whose expectation is at
most $\lambda V(K_2+1)$ by the Mecke equation as in the proof of
Theorem~\ref{thm:mecke}. This proves \eqref{eq:smb-var} with $K=K_2+1$.

\emph{Convergence.} $\Ex[F]/V=a_L\to a$ by Theorem~\ref{thm:rate}, and
$\Var(F/V)\le K\lambda/V\to0$, so $F/V\to a$ in $L^2$. By the conditional
Chebyshev inequality,
$\Prb(|S-F|>\delta V)\le\Ex[\Var(S\mid X,Y)]/(\delta V)^2\le K\lambda/(\delta^2V)$
for every $\delta>0$. Together these give \eqref{eq:smb}.
\end{IEEEproof}

\begin{theorem}[List-size rate]
\label{thm:listsize}
Under Assumptions~\ref{as:channel} and \ref{as:finite-range} with
$\lambda<\lambda_c^{\mathrm{Gil}}(2r_0)$, for every $\epsilon\in(0,1)$
\begin{equation}
\label{eq:listsize-rate}
  \frac{1}{V}\,\log L_\epsilon(X,Y)
  \;\xrightarrow[\;V\to\infty\;]{\ \Prb\ }\; a(\lambda,k) ,
\end{equation}
and the limit does not depend on $\epsilon$.
\end{theorem}

\begin{IEEEproof}
Fix $\delta>0$ and let
$\mathcal T_V := \{\sigma : e^{-(a+\delta)V}\le q(\sigma\mid X,Y)\le
e^{-(a-\delta)V}\}$. By Lemma~\ref{lem:smb},
$\Prb(M\notin\mathcal T_V)\to0$, and since
$\Prb(M\notin\mathcal T_V)=\Ex[\Prb(M\notin\mathcal T_V\mid X,Y)]$, the
conditional mass $\Prb(M\notin\mathcal T_V\mid X,Y)$ tends to $0$ in
probability.

\emph{Upper bound.} Each element of $\mathcal T_V$ has mass at least
$e^{-(a+\delta)V}$, so $|\mathcal T_V|\le e^{(a+\delta)V}$; on the event that
$\mathcal T_V$ carries conditional mass at least $1-\epsilon$, whose
probability tends to $1$, taking $\mathcal L=\mathcal T_V$ gives
$L_\epsilon\le e^{(a+\delta)V}$.

\emph{Lower bound.} Let $\mathcal L$ be any list with
$|\mathcal L|\le e^{(a-2\delta)V}$. On $\mathcal T_V$ every element has mass at
most $e^{-(a-\delta)V}$, so
$\Prb(M\in\mathcal L\cap\mathcal T_V\mid X,Y)
\le e^{(a-2\delta)V}e^{-(a-\delta)V}=e^{-\delta V}$, and therefore
$\Prb(M\in\mathcal L\mid X,Y)\le e^{-\delta V}+\Prb(M\notin\mathcal T_V\mid X,Y)$
uniformly over such lists. The right side tends to $0$ in probability, so with
probability tending to $1$ no such list reaches mass $1-\epsilon$, and
$L_\epsilon > e^{(a-2\delta)V}$. The two margins must differ: a list of size
$e^{(a-\delta)V}$ would only be bounded by
$e^{(a-\delta)V}e^{-(a-\delta)V}=1$, which says nothing.

Letting $\delta\downarrow0$ gives \eqref{eq:listsize-rate}.
\end{IEEEproof}

\begin{remark}[What the proof uses]
\label{rem:smb}
Lemma~\ref{lem:smb} needs only two facts beyond Theorem~\ref{thm:rate}. Given
the geometry, the information density is a sum of conditionally independent
component terms, each with an exponential upper tail above $\log$ of its number
of feasible matchings; this is a property of any posterior on a finite set and
uses nothing about $k$. Across geometries, the posterior entropy is a Poisson
functional whose add-one cost is bounded by the size of one subcritical
cluster, which is what the Poincar\'e inequality turns into a variance of order
$V$. Both steps use subcriticality only through Lemma~\ref{lem:comp-tail}, so
the theorem extends to whatever range of $\lambda$ that lemma is proved for
(Open Problem~\ref{op:rate}). For the Gaussian kernel neither step is available,
because the feasibility graph is connected.
\end{remark}

So a multiple-hypothesis scheme that keeps
$1-\epsilon$ of the posterior mass must carry $e^{a(\lambda,k)V(1+o(1))}$
hypotheses, whatever $\epsilon$ is: the correspondence entropy rate is the
exponent of the unavoidable hypothesis-list growth. This is the statement we
would offer a tracking practitioner in place of the distortion bound, since it
prices the standard remedy for ambiguity rather than bounding the error of a
single guess.

\begin{remark}[$N_{\mathrm{eff}}$ is not the list size]
\label{rem:neff}
It is tempting to read $N_{\mathrm{eff}}=e^{H(q)}$ of Theorem~\ref{thm:hole} as
``the number of hypotheses to keep''. That is not right at fixed $n$: perplexity
is an effective support size and does not in general equal
$L_\epsilon$ for any particular $\epsilon$; the two can differ by a factor
that depends on the shape of the posterior, not only on its entropy.
Theorem~\ref{thm:listsize} is the correct version of the intuition, and it holds
only in the volume limit and only exponentially.
\end{remark}

\begin{remark}[Achievability]
We prove only converses. The natural companion is a rate--distortion
achievability statement for the Bayes-optimal matching estimator, which for
Hamming distortion is the assignment maximizing the sum of posterior marginals
$\sum_i \Prb(\sigma(i)=\widehat\Pi(i)\mid\mathcal O)$ and is computable by
linear assignment. Section~\ref{sec:num-recovery} measures what that estimator
achieves and finds it within a small constant factor of \eqref{eq:distortion};
closing that gap analytically, in the spirit of the permutation-channel
converses of \cite{makur2020permutation}, is left open
(Open Problem~\ref{op:achievability}).
\end{remark}

\section{Numerical Verification}
\label{sec:numerics}

The role of this section is to verify identities and to compute the quantities
that are not in closed form, not to substitute for proofs. Simulations are on the
unit torus ($L=1$, $V=1$). Where a Gaussian kernel is used the likelihood is the
true wrapped density and $h(k)$ is obtained by quadrature, never from the
unwrapped formula (Remark~\ref{rem:wrapping}).

We are explicit about what is exact. For \emph{compact-support} kernels every
enumerated component is computed exactly: the feasibility graph is the exact
support of the likelihood, permanents and matching entropies are computed by explicit
enumeration of $\Sym_n$ or by Ryser's formula \cite{ryser1963combinatorial} in
the log domain, and no permanent approximation is used, which matters because
computing permanents is \#P-hard in general \cite{valiant1979permanent}. For the
Gaussian, which has full support, finite components require discarding matchings
that use an edge longer than $8\sigma$; the often-quoted $e^{-32}$ is the
\emph{pointwise} likelihood ratio at the gate and is \emph{not} a bound on the
posterior mass of the discarded matchings, of which there may be $n!$. We
therefore label those numbers gated, not exact, and draw no theorem-level
conclusion from them. Finally, components with more than $\mathrm{cap}=10$
parents cannot be enumerated; since $H(q_C)\le\log(|C|!)$ by
Lemma~\ref{lem:balanced}, we accumulate
$\varepsilon_{\mathrm{trunc}}=\sum_{\text{skipped}}\log(|C|!)$ as a genuine
upper bound on the resulting downward bias, and report it. A row with
$\varepsilon_{\mathrm{trunc}}>0$, such as the uniform row at $\lambda=800$ in
Table~\ref{tab:e4}, is therefore exact on its enumerated components and carries
a truncation error of at most $\varepsilon_{\mathrm{trunc}}$ overall. The fraction of
affected points is \emph{not} such a bound and we do not use it as one.

\subsection{Exact identities}
\label{sec:num-exact}
Theorems~\ref{thm:posterior} and \ref{thm:logperm} imply the
per-realization identity
\begin{equation}
\label{eq:num-identity}
  H\bigl(q(\cdot\mid X,Y)\bigr)
  = \Ex_q\Bigl[-\textstyle\sum_i \log k\bigl(y_{\sigma(i)}-x_i\bigr)\Bigr]
  + \log\per(K),
\end{equation}
which holds for every configuration, not merely in expectation.
Table~\ref{tab:e1} reports its maximum residual over \NUMeone{} ungated
realizations, the agreement of Ryser's formula with brute-force enumeration, the
Monte-Carlo check that the energy term averages to $h(k)$ per point, the step
where the channel structure enters the proof of Theorem~\ref{thm:logperm}, and
the complete-mixing consistency check of Example~\ref{ex:mixing}, which is
sensitive to every factorial factor in Definition~\ref{def:refmeas} and would
fail by $\log n!$ terms if \eqref{eq:pushed} were wrong. All residuals are at
double-precision round-off. The last row checks the fluctuation identity
\eqref{eq:dC} against a numerical derivative.

\begin{table}[t]
\centering
\caption{Exact identity checks, all ungated. Residuals are maxima over
realizations except where stated.}
\label{tab:e1}
\begin{tabular}{@{}lr@{}}
\toprule
Quantity & Value \\
\midrule
identity \eqref{eq:num-identity}, max residual & $\NUMeoneident$ \\
Ryser vs.\ enumeration of $\log\per(K)$, max gap
  & $\NUMeoneryser$ \\[1pt]
$\Ex[\text{energy}]/\Ex[N]$, measured
  & $\NUMeoneenergy$ \\
\quad predicted value $h(k)$ & $\NUMeonehk$ \\
complete mixing, $|\Icfg - H(N)|$ & $\NUMetwogap$ \\
fluctuation identity \eqref{eq:dC}, max rel.\ dev.
  & $\NUMefivedev$ \\
\bottomrule
\end{tabular}
\end{table}

\subsection{The three information quantities across the sign change}
\label{sec:num-centerpiece}
\begin{figure}[!t]
\centering
\includegraphics[width=\figw]{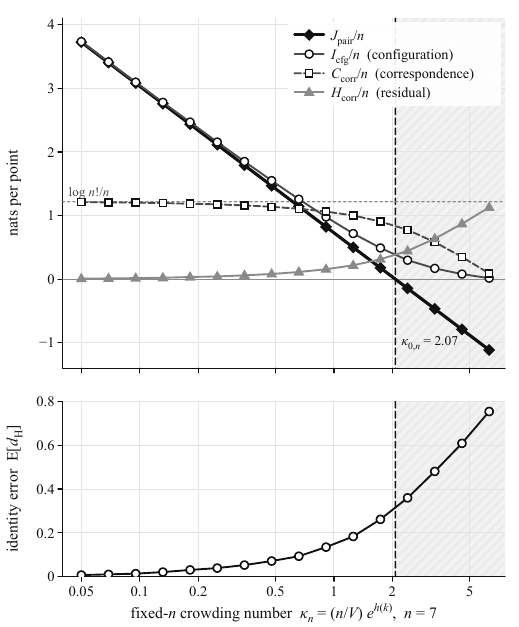}
\caption{Exact computation at fixed $n=\NUMtenn$, $d=2$, against the
fixed-cardinality crowding number $\kappa_n$. \emph{Upper:} structural
information $\Icfg^{(n)}/n$, correspondence information
$\Ccorr^{(n)}/n=\log n!/n-\Hcorr^{(n)}/n$, residual $\Hcorr^{(n)}/n$, and
$\Jpair^{(n)}/n$ from \eqref{eq:Jn}; the dotted line is $\log n!/n$.
\emph{Lower:} identity error of the Bayes-optimal assignment. The shaded region
is $\kappa_n>\kappa_{0,n}=n/(n!)^{1/n}=\NUMtenkzero$, where $\Jpair^{(n)}<0$;
$\Icfg^{(n)}$ remains strictly positive there.}
\label{fig:centerpiece}
\end{figure}

Figure~\ref{fig:centerpiece} fixes $n=\NUMtenn$ points in $d=2$ and sweeps the
crowding number $\kappa_n=(n/V)e^{h(k)}$, with $h(k)$ the entropy of the wrapped
kernel actually simulated, from $\NUMtenkmin$ to $\NUMtenkmax$, computing
$\Hcorr^{(n)}$ and the identity error exactly by enumerating
$\Sym_{\NUMtenn}$ over $\NUMtenconf$ configurations per point. Because the
cardinality is fixed, the signed functional is the fixed-$n$ quantity
$\Jpair^{(n)}$ of \eqref{eq:Jn}, not the Poisson law \eqref{eq:kappa-law}; at
$n=\NUMtenn$ the latter would overstate $\Jpair^{(n)}/n$ by $\NUMtenpoisoff$
nats per point at every $\kappa_n$, and its zero would sit at $e$ instead of
$\kappa_{0,n}=\NUMtenkzero$. The upper panel shows, per point,
$\Icfg^{(n)}=\Jpair^{(n)}+\Hcorr^{(n)}$, the correspondence entropy
$\Hcorr^{(n)}$, and $\Jpair^{(n)}$; the lower panel the identity error achieved
by the Bayes-optimal assignment on the same realizations. Since $\Icfg^{(n)}$ is
assembled from $\Jpair^{(n)}$ and $\Hcorr^{(n)}$, the upper panel is a
computation of $\Hcorr^{(n)}$ placed against the closed form \eqref{eq:Jn}, not
an independent check of the decomposition; that check is Table~\ref{tab:e1}.

Three things are visible. $\Icfg^{(n)}/n$ falls monotonically from $\NUMtenIlo$
to $\NUMtenIhi$ while $\Hcorr^{(n)}/n$ rises, so structure and correspondence
are traded against one another rather than acquired together. $\Jpair^{(n)}$
changes sign at $\kappa_{0,n}=\NUMtenkzero$, between the samples
$\kappa_n=\NUMtenlastpos$ and $\NUMtenfirstneg$, where the optimal estimator
misassigns a fraction $\NUMtenerrpos$ and $\NUMtenerrneg$ of all points; the
sign change is therefore not tied to any particular error level, and we do not
read it as one. And the specific entropy tracks the error: the ratio
$(\Hcorr^{(n)}/n)/\Ex[d_H]$ lies in $\NUMordratlo$--$\NUMordrathi$ for
$\kappa_n<3$, against the low-density prediction $a_2/b_2=\NUMratiotwo$ of
Remark~\ref{rem:a2b2}. Negative signed information means that the residual
correspondence entropy exceeds the configuration information, not that $X$ and
$Y$ are negatively dependent: $\Icfg^{(n)}$ stays positive throughout.

\subsection{Sparse scaling and the second-order constant}
\label{sec:num-sparse}
\begin{figure}[!t]
\centering
\includegraphics[width=\figw]{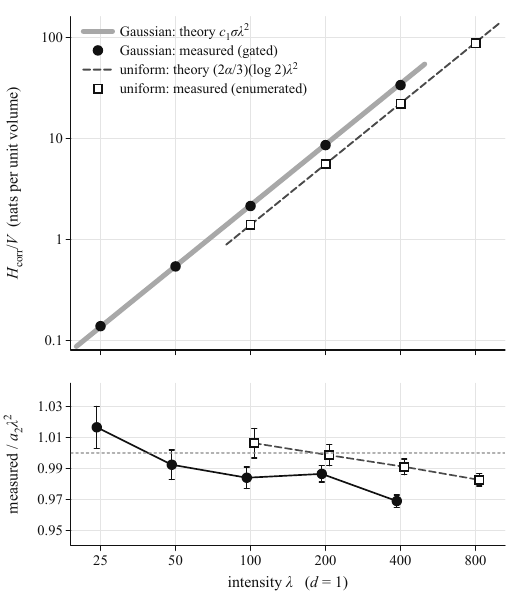}
\caption{Correspondence entropy rate versus intensity, log-log axes, $d=1$.
Lines are the parameter-free predictions $a_2\lambda^2$ of
Theorem~\ref{thm:a2}; the uniform kernel is exact up to the truncation bound of
Table~\ref{tab:e4}, the Gaussian gated. Lower
panel: ratio to prediction. Error bars are one standard error.}
\label{fig:sparse}
\end{figure}

Figure~\ref{fig:sparse} and Table~\ref{tab:e4} test Theorem~\ref{thm:a2}. For a
compact-support uniform kernel the prediction $a_2\lambda^2$ is the closed form
\eqref{eq:a2-box} and the measurement is exact up to
$\varepsilon_{\mathrm{trunc}}$; for a gated Gaussian the
prediction uses $c_1$ from \eqref{eq:a2-gauss}. No fitting is involved. The
measured log-log slope over the three smallest intensities is \NUMslope{} against
the predicted $2$; those rows have $\varepsilon_{\mathrm{trunc}}=0$, so no
component exceeded the enumeration cap. At $\lambda=400$ the truncation bound
reaches $\NUMregimeworstbias$ of the measured value, so that row is reported but
excluded from the fit. The ratio of measurement to prediction approaches $1$
from below, the $\lambda^3$ correction being negative, plausibly because for a
cluster of three or more parents the true correspondence entropy is smaller than the
sum of pairwise binary entropies that \eqref{eq:a2} accounts for, though we have
not proved the sign.

\begin{table}[t]
\centering
\caption{Sparse-regime scaling, $d=1$: measured $\Hcorr/V$ divided by
$a_2\lambda^2$, and the truncation bound $\varepsilon_{\mathrm{trunc}}$ as a
fraction of the measured value. The measured values are plotted in
Fig.~\ref{fig:sparse}.}
\label{tab:e4}
\begin{tabular}{@{}lr r r@{}}
\toprule
kernel & $\lambda$ & ratio & $\varepsilon_{\mathrm{trunc}}$ \\
\midrule
\NUMefourROWS
\bottomrule
\end{tabular}
\end{table}

\begin{table*}[t]
\centering
\caption{Recovery converse versus achievable distortion.
$H(\Pi\mid\mathcal O)$ and the posterior marginals are exact; $d_H$ is a
Monte-Carlo mean over \NUMeeightconf{} configurations per row.}
\label{tab:e8}
\begin{tabular}{rrrrrrr}
\toprule
$n$ & $\kappa$ & $H(\Pi\mid\mathcal O)$ & $I_{\mathrm{id}}$
  & $D^\ast$ (floor) & $d_H^{\mathrm{Bayes}}$ & factor \\
\midrule
\NUMeeightROWS
\bottomrule
\end{tabular}
\end{table*}

\subsection{The recovery converse against what is achievable}
\label{sec:num-recovery}
Theorem~\ref{thm:distortion} is a converse, so the test is whether it is
respected and how much room it leaves. At $n\in\{5,6\}$ in $d=2$ we compute
exactly the conditional correspondence entropy, the resulting distortion floor
$D^\ast$, and the Hamming error achieved by the Bayes-optimal estimator, which
maximizes the sum of posterior marginals and is obtained by linear assignment.
The converse holds in all \NUMeeightrows{} configurations, and the achieved
distortion exceeds the floor by a factor between \NUMeeightratiomin{} and
\NUMeeightratiomax. That the gap is a modest constant is the informative part:
the coordinatewise Fano bound captures the right dependence on the entropy even
though, as Remark~\ref{rem:a2b2} shows, the sharp low-density constant comes
instead from the component expansion. At these cardinalities the Bayes and MAP
estimators are statistically indistinguishable, the largest difference being
\NUMeeightbayesmapz{} standard errors, so the comparison does not depend on which
is used.

\begin{figure}[!t]
\centering
\includegraphics[width=\figw]{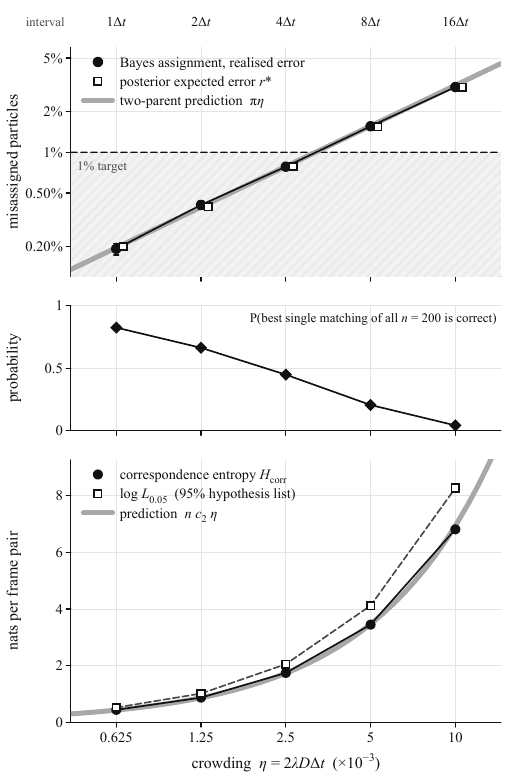}
\caption{How long may the frame interval be? Two-frame linking of
$n=\NUMtrkn$ Brownian particles in $d=2$, with the interval doubled from
$\Delta t$ to $16\Delta t$. \emph{Upper:} fraction of misassigned particles
under the Bayes assignment (95\% intervals), its posterior expectation $r^\ast$,
and the two-parent prediction $\pi\eta$. The hatched band is below a 1\%
tolerance. \emph{Middle:} probability that the most likely matching of all
particles is entirely correct. \emph{Lower:} correspondence entropy and the log
size of the smallest hypothesis list with 95\% posterior mass, with the
prediction $n\,c_2\eta$ of Theorem~\ref{thm:a2-gauss}.}
\label{fig:tracking}
\end{figure}

\subsection{Application: how long may the frame interval be?}
\label{sec:num-tracking}
In video microscopy of dilute colloids or fluorescent beads, particle centres are
detected in each frame and then linked between frames to form trajectories
\cite{crocker1996methods, chenouard2014objective}. The linking step is exactly
the problem of this paper: two frames give point sets $(X,Y)$, and the unknown is
which point is the same particle. For two-dimensional Brownian motion with
diffusion coefficient $D$ the displacement is Gaussian with per-coordinate
variance $\sigma^2=2D\,\Delta t$, so at particle density $\lambda$
\begin{equation}
\label{eq:eta-dt}
  \eta=\lambda\sigma^2=2\lambda D\,\Delta t .
\end{equation}
The frame interval is the variable the experimenter controls, and doubling it
doubles $\eta$. The posterior marginals $P_{ij}=\Prb(M(i)=j\mid X,Y)$ give, for
each frame pair, the expected error of the best assignment,
$r^\ast(X,Y)=1-\frac1n\max_\pi\sum_iP_{i,\pi(i)}$. The two-parent constant of
Corollary~\ref{cor:b2-gauss} predicts a per-particle error $c'_2\eta=\pi\eta$
at low density. Remark~\ref{rem:b2-gauss-scope} explains why this is a
prediction and not a theorem.

Figure~\ref{fig:tracking} simulates this setting: $n=\NUMtrkn$ particles on the
unit torus, $\NUMtrkframes$ frame pairs per interval, and intervals
$\Delta t,2\Delta t,\dots,16\Delta t$, which is $\eta$ from $\NUMtrketalo$ to
$\NUMtrketahi\times10^{-3}$. Posteriors are computed exactly on the components of
the feasibility graph gated at $\NUMtrkgate\sigma$, where the pointwise
likelihood ratio is $\NUMtrkgateratio$. True positions are used, so detection
errors are excluded and only linking errors are measured. Three findings follow.

\emph{The error follows $\pi\eta$.} The realized error of the Bayes assignment
divided by $\pi\eta$ lies in $\NUMtrkratlo$--$\NUMtrkrathi$ at every interval, and
the fitted log-log slope is $\NUMtrkslope$. The posterior expected error $r^\ast$
agrees with the realized error to within $\NUMtrkrstarmax$ standard errors, so an
experimenter can read the error rate off the data, without ground truth. With a
1\% tolerance, the interval can be stretched to $\NUMtrkbestmult\Delta t$, with
error $\NUMtrkbesterr$, but not to $\NUMtrknextmult\Delta t$, with error
$\NUMtrknexterr$.

\emph{A small error rate does not mean a correct trajectory set.} At
$\NUMtrkbestmult\Delta t$, where fewer than 1\% of particles are misassigned, the
single most likely matching of all $\NUMtrkn$ particles is correct in only
$\NUMtrkbestmap$ of frame pairs. At $16\Delta t$ the figures are
$\NUMtrkhierr$ and $\NUMtrkhimap$. The simplest instance makes the reason
plain. Suppose 98 of 100 particles are unambiguous and one close pair is an exact
coin flip. The optimal error rate is 1\%, the best single trajectory set is
correct half the time, and a list of two hypotheses holds all of the
uncertainty. A mean error rate cannot tell these situations apart.

\emph{The correspondence entropy sizes the hypothesis list.} The lower panel
shows $\Hcorr$ per frame pair and the logarithm of the smallest list of
whole-frame matchings holding 95\% of the posterior mass. Both grow linearly in
$\eta$, as $n\,a/\lambda\approx n\,c_2\eta$ predicts by
Theorem~\ref{thm:a2-gauss} and Proposition~\ref{prop:ensembles}: at
$16\Delta t$, $\Hcorr=\NUMtrkhiH$ nats against a prediction of
$\NUMtrkhipredH$. At $\NUMtrkbestmult\Delta t$ the 95\% list has geometric mean
size $\NUMtrkbestL$. At these finite sizes $\log L_{0.05}$ exceeds $\Hcorr$ by
a margin that grows with $\eta$, from the fluctuations of the information
density. Theorem~\ref{thm:listsize} says the two agree to first order in the
volume. That theorem is proved for compact-support kernels, so for the Gaussian
it is a prediction (Open Problem~\ref{op:gauss}). A tracker can store
alternatives per ambiguous cluster rather than per whole frame, so $L_{0.05}$
counts hypotheses, not memory.

At $16\Delta t$, $\NUMtrkcapped$ frame pairs reached the list cap of $2\times10^6$,
so their $\log L_{0.05}$ is a lower bound. One frame pair had a component with
more than $2\times10^5$ feasible matchings, and that component was skipped. The
natural next test uses detected rather than true positions, for instance on the
synthetic Brownian sequences of \cite{chenouard2014objective}, with the kernel
estimated from separate frames and the evaluation restricted to particles
present in both frames.

\FloatBarrier

\section{Discussion and Open Problems}
\label{sec:conc}

The negativity of the classical displacement functional is neither a paradox nor
an error: it is the exact signature of unresolved correspondence. Making the
correspondence an explicit information variable converts
\eqref{eq:signed-rate} into \eqref{eq:decomp-intro}, the configuration-level
mutual information into a quenched log-permanent, and, for compact-support
kernels and for the Gaussian, the correspondence entropy into a
quantity with a genuine spatial rate at every density and an explicit
low-density expansion. The same component
factorization that produces that rate produces the exact leading behaviour of the
optimal identity error, so the entropy is not merely a bookkeeping term but the
obstruction to recovery, with the two tied together by the computable constant
$a_2/b_2$ of Remark~\ref{rem:a2b2}.

\subsection{What is not a phase transition}
The zero crossing $\kappa=e$ of \eqref{eq:kappa-law} is an exact property of an
analytic function of $\kappa$ and is not a phase transition: a sign change of an
order-zero quantity carries no singularity. A genuine transition would require
nonanalyticity of a limiting rate, loss of uniqueness of an infinite-volume Gibbs
measure on correspondences, or an order parameter such as the onset of
macroscopic permutation cycles. The rate exists at every density
(Theorem~\ref{thm:rate-all}). Its local Palm form, its exponential convergence
and the list-size theorem are proved in the subcritical range
\eqref{eq:subcrit}, and we stress that the threshold appearing there is the
critical intensity of the Gilbert graph that \emph{dominates} the association
graph, so it is sufficient for our proofs and presumably not sharp
(Remark~\ref{rem:threshold}); whether it is where anything actually happens is
open. The spatial-random-permutation literature
\cite{betz2009spatial, armendariz2019gibbs} is suggestive but is built on a
single point configuration rather than two coupled ones, so its
thermodynamic-limit and cycle-structure theorems do not transfer directly.

\subsection{Extensions}
\label{sec:ext}
Three extensions look routine in form and are not. Allowing missed detections
and clutter makes the correspondence a partial injective assignment and the
normalizer a monomer--dimer matching polynomial rather than a permanent;
\eqref{eq:decomp-intro} survives in form, but only after the paired object and a
reference measure on partial assignments are redefined so that the analogue of
Lemma~\ref{lem:refmeas} holds, which we have not done. For an inhomogeneous
parent intensity $\lambda(\cdot)$ the output is again Poisson with intensity
$\mu=\lambda*k$ and the factor $\prod_i\lambda(x_i)$ cancels against the
$X$-marginal, giving $\Icfg = H(Y)+\Ex\log\per(K)$ with
$H(Y)=\int\mu(1-\log\mu)$, which reduces to \eqref{eq:IV} when $\lambda$ is
constant. Finally, Theorem~\ref{thm:decomp} is not Poisson-specific but it is not
free either: it needs both inclusions of \eqref{eq:sigma-eq} and a compatible
reference measure, and discreteness of the correspondence alone is insufficient
(Remarks~\ref{rem:both-inclusions} and \ref{rem:no-factorial}).

One further direction deserves mention because it is the largest question the
framework raises and we have deliberately excluded it here. The crowding number
satisfies $\kappa=(2\pi e)^{d/2}\lambda\sigma^d$ for the Gaussian, so it is a
constant multiple of the geometric ratio $(\sigma/\ell_\lambda)^d$ that governs
recovery thresholds in the geometric planted matching problem. In fixed
dimension the number of mistakes is $\Theta(n^2\sigma^d\wedge n)$
\cite{schwengber2026geometric}, with the strong-recovery regime delimited in
\cite{kunisky2022strong}; in the high-dimensional Gaussian regime
$d=\omega(\log n)$ with $\sigma^2=d/(b\log n)$, the threshold $b=2$ for almost
exact recovery is all-or-nothing, no estimator recovering a positive fraction
below it \cite{wee2026highdim}. Past such a threshold correspondence ceases to
be recoverable while permutation-invariant functionals of the same data, such as
the intensity and the pair correlation, remain estimable and improve as points are
added. Making that separation precise, and
asking whether the crossover is best described as a change in which
representation is information-theoretically cheaper, requires machinery
orthogonal to everything above and belongs in a separate paper.

\subsection{Open problems}
\begin{openproblem}[Recovery for full-support kernels]
\label{op:gauss}
For the Gaussian the correspondence entropy rate exists and its leading
coefficient is known (Theorem~\ref{thm:a2-gauss}), and Fig.~\ref{fig:tracking}
shows the optimal error following $c'_d\eta$ and the hypothesis list following
$n\,c_2\eta$. A positive error floor holds (Corollary~\ref{cor:gauss-floor}), but its
constant is not sharp. Does $\Ex[R]/\Ex[N]=c'_d\,\eta+O(\eta^2)$ hold, and does
the list-size theorem hold? The cycle bounds control $\log Z$ but not the
posterior marginals that the Bayes rule uses.
\end{openproblem}

\begin{openproblem}[Further questions]
\label{op:rate}
\label{op:achievability}
\label{op:virial}
(a) Do the Palm formula \eqref{eq:rate}, Lemma~\ref{lem:smb} and the list-size
theorem extend beyond the Gilbert threshold, and is $\lambda\mapsto a(\lambda,k)$
analytic or singular at the percolation threshold? (b) Is the floor
\eqref{eq:local-floor-lim} tight in order outside the dilute regime, and does the
$\lambda^3$ correction to \eqref{eq:b2-thm} have a definite sign? (c) Are the
higher cluster coefficients $a_m$, $b_m$ finite, and does either series converge
below \eqref{eq:subcrit}?
\end{openproblem}

\section*{Acknowledgment}
The author thanks Fran\c{c}ois Baccelli for the collaboration
\cite{baccelli2016entropy} from which the questions in this paper arose.

\bibliographystyle{IEEEtran}
\bibliography{main_arxiv}

\end{document}